\PassOptionsToPackage{
    linktocpage,
    pagebackref
}{hyperref}

\documentclass[a4paper,11pt]{article}

\usepackage{jheppub}

\usepackage[utf8]{inputenc}  

\usepackage{amsfonts}

\usepackage{amsmath,amssymb}

\usepackage{mathtools}

\usepackage{multirow}

\usepackage{graphicx} 
\usepackage[space]{grffile}

\usepackage{simplewick}

\usepackage{array}

\usepackage{color}

\usepackage{placeins}
\usepackage{subcaption}

\usepackage{longtable}

\usepackage{dsdshorthand}
\usepackage{soul}

\usepackage{xurl}

\usepackage{tikz}
\usepackage{float}
\usepackage{subcaption}

\usetikzlibrary{trees}
\usetikzlibrary{decorations.pathmorphing}
\usetikzlibrary{decorations.markings}
\usetikzlibrary{shapes.misc}

\renewcommand*{\backref}[1]{}
\renewcommand*{\backrefalt}[4]{%
  \ifcase #1 %
  \or
    {\scriptsize\,[p.~#2]}%
  \else
    {\scriptsize\,[pp.~#2]}%
  \fi
}

\usepackage{dsfont}

\newcommand{\mm}{\text{\bf m}}

\newcommand{\mgap}{\mathfrak{M}_\text{gap}}

\graphicspath{
	{}
}

\title{

\boldmath 

Scattering of Massless Scalar Particles:\\
from weak to finite coupling
}
\author[a]{Sebastiano Bocchia,}
\author[a]{Andrea Guerrieri,}
\author[b]{Kelian H\"aring,}
\author[c]{and Denis Karateev}

\affiliation[a]{Department of Mathematics, City St. George’s, University of London,\\ Northampton Square, EC1V 0HB, London, UK}

\affiliation[b]{Institute for Theoretical Physics, University of Amsterdam,\\
1090 GL Amsterdam, The Netherlands}

\affiliation[c]{D\'epartment de Physique Th\'eorique, Universit\'e de Gen\`eve,\\
24 quai Ernest-Ansermet, 1211 Gen\`eve, Switzerland}

\abstract{
We study two-to-two scattering amplitudes of massless neutral scalar identical particles in theories with non-perturbative  UV completions and in theories whose UV completions admit a weak coupling expansion. We use a framework in which we treat both situations on the same footing.

We then review and extend existing numerical $S$-matrix bootstrap results in the non-perturbative and weakly coupled settings. We show numerically that the region allowed by the weakly coupled bootstrap lies within the region allowed by the non-perturbative bootstrap. We also show that, in appropriate weak-coupling limits, the amplitudes saturating the non-perturbative bounds match those saturating the weakly coupled bounds.

We focus on the Regge trajectories of the amplitudes saturating the bounds in both settings. In the non-perturbative setting, we follow the leading and subleading trajectories as we move along the boundary towards a weak-coupling limit. In this limit, the leading trajectory matches the one obtained in the weakly coupled setting, while the subleading trajectories decouple.

}

\begin{document}
\maketitle

\section{Introduction}
\label{sec:introduction}

Massless particles mediate long-range forces: the spin-one photon mediates electromagnetism, while the spin-two graviton mediates gravity. Massless scalars also arise as Goldstone bosons of spontaneously broken symmetries.\footnote{The photon can itself be viewed as the Goldstone boson of a spontaneously broken one-form symmetry~\cite{Gaiotto:2014kfa,Lake:2018dqm,Hofman:2018lfz,Berean-Dutcher:2025ohp}.} The pions of QCD in the chiral limit provide a standard example~\cite{Nambu:1960xd,Weinberg:1966kf,Gasser:1983yg}.

In this paper, we are concerned with the situation when massless particles arise as Goldstone bosons of a global symmetry $G$ spontaneously broken to a subgroup $H$. Their low-energy dynamics is described by scalar fields $\phi^a(x)$, on which the broken symmetry is realised non-linearly. Here the index $a$ labels the Goldstone bosons. We then focus on their two-to-two scattering amplitudes, which vanish at zero energy in accordance with Adler's soft theorem~\cite{Adler:1964um}.

Bootstrap studies of such scattering amplitudes of massless particles were primarily done in two settings:
\begin{itemize}
	\item \emph{Non-perturbative bootstrap (NPB):} derives bounds on amplitudes with a generic UV completion, which may be strongly coupled, as in massless pion scattering in QCD with $N_f=2$ flavours and $N_c=3$ colours.
	
	\item \emph{Leading weakly coupled bootstrap (LWCB):} derives bounds on amplitudes whose UV completion has a small parameter controlling the strength of scattering. An example is massless pion scattering in QCD with $N_f=2$ in the 't~Hooft limit $N_c\to\infty$, where $1/N_c$ plays the role of the weak coupling. The LWCB is applied at leading order in this expansion.
\end{itemize}
The former builds on the modern $S$-matrix bootstrap method~\cite{Paulos:2017fhb} and its extension to massless particles~\cite{Guerrieri:2020bto}. The latter uses dispersion relations supplemented by positivity constraints on absorptive parts~\cite{Bellazzini:2020cot,Caron-Huot:2020cmc,Tolley:2020gtv}.

In this paper in practice, we focus on the simplest case of a global $U(1)$ symmetry spontaneously broken at some scale. This breaking gives rise to a single neutral massless scalar field $\phi(x)$ at low energy, whose action is invariant under the shift $\phi(x)\to\phi(x)+c$, where $c$ is an arbitrary real constant. This provides a simple proxy for studying massless pion scattering, photons or gravitons in higher dimensions. We will use a more refined description of its low-energy behaviour, the \emph{universal soft expansion}, which follows from this shift symmetry.

Our goal is to develop a unified framework for both bootstrap settings, the NPB and the LWCB. We will show explicitly how the results of the LWCB connect to those of the NPB. In doing so, we will also clarify existing results and derive new ones in both settings.

\paragraph{Review of the literature}
The modern non-perturbative bootstrap programme builds on the early study of the $S$-matrix~\cite{Eden:1966dnq,Martin:102663}, including bounds on pion scattering~\cite{Lopez:1975ca,Lopez:1976zs}.

Modern non-perturbative methods fall into two classes: \emph{primal} methods, which construct amplitudes compatible with the assumed $S$-matrix axioms, and \emph{dual} methods, which exclude amplitudes incompatible with these axioms. Examples of primal methods include of~\cite{Paulos:2016but,Paulos:2017fhb,deRham:2025vaq} and examples of the dual methods include~\cite{Guerrieri:2020kcs,Guerrieri:2021tak,He:2021eqn}. 

Non-perturbative bootstrap methods have been applied to a range of scattering problems. Bounds on massive scalars in several spacetime dimensions have been obtained in \cite{Paulos:2016but,Chen:2022nym,Gumus:2025hwq} and for massive fermions in $d=4$~\cite{Hebbar:2020ukp}. Applications to QCD include bounds on $N_f=2$ massive pions \cite{Guerrieri:2018uew}, reconstruction of pion amplitudes from experimental data~\cite{Guerrieri:2024jkn}, bounds on glueball couplings~\cite{Guerrieri:2023qbg}, and approaches combining scattering amplitudes, form factors and QCD sum rules~\cite{He:2023lyy,He:2024nwd,He:2025gws}.

The dispersive methods based on positivity, analogous to \cite{Bellazzini:2020cot,Caron-Huot:2020cmc,Tolley:2020gtv}, can also be used for massive particles \cite{deRham:2017avq,deRham:2017zjm}. For even earlier works on the subject in the context of pion scattering see \cite{Pennington:1994kc,Ananthanarayan:1994hf,Manohar:2008tc}. In the case of massive particles these methods are fully non-perturbative and fall into the class of dual methods. The dispersive methods encode, however, only positivity of the imaginary part of the scattering amplitude, instead of the non-linear unitarity as in the full non-perturbative bootstrap. The two sets of non-perturbative bounds on massive particles using positivity and non-linear unitarity have been constructed and compared for identical scalars in \cite{Chen:2022nym,EliasMiro:2022xaa} and for non-identical scalars in \cite{Ferretti:2026iij}. 
Applications include bounds on glueballs in the planar limit~\cite{Bocchia:2026lty}, massive Galileons~\cite{deRham:2017imi}, massive spin-two theories~\cite{Cheung:2016yqr,Bonifacio:2016wcb,Bellazzini:2017fep,deRham:2018qqo,Bellazzini:2023nqj}, massive vectors~\cite{Bonifacio:2016wcb,Bertucci:2024qzt} and massive spin-$3/2$ particles~\cite{Melville:2019tdc,Bellazzini:2025shd}.

Massless particles provide a range of settings for the non-perturbative $S$-matrix bootstrap. Applications include massless pion scattering~\cite{Guerrieri:2020bto}, dilaton probes of the $a$-anomaly in 4d~\cite{Karateev:2022jdb}\footnote{One could also use graviton-like particles to probe the $c$-anomaly in 4d, see \cite{Karateev:2023mrb,Karateev:2024skm}.}, neutral Goldstone scattering~\cite{Acanfora:2023axz}, and photon scattering~\cite{Haring:2022sdp}. The non-perturbative bootstrap has also been applied to graviton scattering with maximal supersymmetry in $d=9,10,11$ spacetime dimensions in~\cite{Guerrieri:2021ivu,Guerrieri:2022sod}. 
In $d=2$ the massless non-perturbative bootstrap has been used for studying long confining flux tubes \cite{EliasMiro:2019kyf,EliasMiro:2021nul,Gaikwad:2023hof}. In this setting, the bootstrap has also been extended to higher-point amplitudes~\cite{Guerrieri:2024ckc}.

Let us now discuss the leading weakly coupled bootstrap. The systematic dispersive methods developed in~\cite{Bellazzini:2020cot,Caron-Huot:2020cmc,Tolley:2020gtv,Arkani-Hamed:2020blm} build on earlier positivity constraints~\cite{Pham:1985cr,Adams:2006sv}. Applications of the LWCB include bounds on massless scalar scattering~\cite{Caron-Huot:2020cmc,McPeak:2023wmq,Berman:2024eid}, photon scattering~\cite{Henriksson:2021ymi} and on gravitational effective field theories~\cite{Caron-Huot:2021rmr,Bern:2021ppb,Henriksson:2022oeu,Caron-Huot:2022ugt}. 
These methods have also been used to constrain gravitational anomalies~\cite{Dong:2024omo,Dong:2025dpy}.
The leading weakly coupled bootstrap was applied to large $N_c$ QCD in \cite{Albert:2022oes,Fernandez:2022kzi,Li:2023qzs,Bocchia:2026kew}. The method was also extended to include chiral anomalies \cite{Albert:2023jtd,Ma:2023vgc} and form factors \cite{Albert:2026xyz}.

One can numerically extract scattering amplitudes saturating the boundaries of the allowed regions both in NPB and LWCB. These reconstructed amplitudes often contain resonances which can be organised into Regge trajectories. In the NPB setting Regge trajectories for boundary amplitudes have  been extracted  in \cite{Correia:2025uvc,EliasMiro:2026utl} for the scattering of massive particles and in \cite{Acanfora:2023axz} for the scattering of massless particles.  In the LWCB setting Regge trajectories were extracted in \cite{Albert:2023seb,Berman:2024eid,Albert:2024yap} for massless extremal meson, scalar and supergravity amplitudes, and in~\cite{Huang:2025icl} under stronger high-energy assumptions.

At weak coupling, meromorphic amplitudes with prescribed Regge trajectories were studied in~\cite{Haring:2023zwu,Eckner:2024ggx,Eckner:2025kve,Bocchia:2026kew}. The number of Regge trajectories compatible with crossing symmetry and unitarity was constrained in~\cite{Caron-Huot:2016icg,Eckner:2024pqt,Eckner:2025kve}.

\paragraph{The framework of the paper}
The main player of this paper is a one-parameter family of amplitudes denoted by
\begin{equation}
	\label{eq:intro_one_parameter_family_amplitude}
	T(s,t,u;\alpha),
\end{equation}
where $T$ denotes the interacting part of the scattering amplitude, $s$, $t$, and $u$ are the Mandelstam variables, and $\alpha\in[0,1]$ parametrises the coupling. At every nonzero coupling, we impose crossing symmetry, analyticity, hermitian analyticity, non-linear partial-wave unitarity~\eqref{eq:unitarity_intro}, the Froissart--Martin bound, and the universal soft expansion~\eqref{eq:intro_universal_soft_expansion}. We assume that the family admits an expansion around the free limit $\alpha=0$. The choice $\alpha=2/N_c$ in QCD provides a familiar illustration, with the 't~Hooft limit corresponding to $\alpha\to0$. We develop this framework in section~\ref{sec:framework}.

The leading weakly coupled amplitude is defined at fixed kinematics by
\begin{equation}
	T^{(0)}(s,t,u)
	\equiv
	\lim_{\alpha\to0}\alpha^{-1}T(s,t,u;\alpha).
\end{equation}
At leading order, unitarity reduces to positivity of the imaginary part of the partial amplitudes, and the massless logarithms disappear from the universal soft expansion \eqref{eq:intro_universal_soft_expansion}. We also assume a positive mass gap for $M_\text{gap}>0$, which corresponds to the first singularity of the family of amplitudes \eqref{eq:intro_one_parameter_family_amplitude} in the $\alpha\to 0$ limit. These properties, discussed in section~\ref{eq:leading_weakly_coupled_amplitude} and associated appendices, underline the leading weakly coupled bootstrap. 

The two bootstrap problems (NPB and LWCB) are defined in section~\ref{sec:bootstrap_types}. 

\paragraph{Summary of the main results}
The main new results of this paper are given in sections \ref{sec:leading_weakly_coupled_S-matrix_bootstrap}  and \ref{sec:S-matrix_bootstrap}. We briefly summarise them below.

We first study the leading weakly coupled bound obtained in~\cite{Caron-Huot:2020cmc} and the amplitudes saturating its four boundary regions, I--IV; see section~\ref{sec:leading_weakly_coupled_S-matrix_bootstrap} and figure~\ref{fig:LWC_intro}. We identify a kink in the derivative of the boundary between regions III and IV, at a point previously highlighted in~\cite{Berman:2024eid}, see figure \ref{fig:kink}. We pay particular attention to region III, where we numerically extract a spectrum of even-spin poles. Their masses trace a common Regge trajectory throughout this region, shown in figure~\ref{fig:leading_weakly_coupled_regge_trajectory}.

We then connect these results to the non-perturbative bound obtained in~\cite{Acanfora:2023axz}, shown in figure~\ref{fig:intro_bound}. In order to compare the two bounds in figures \ref{fig:LWC_intro} and \ref{fig:intro_bound} we first need to convert them to common variables. We perform the comparison in section \ref{sec:comparing_the_bounds}, see figure~\ref{fig:LWC_comparison_intro}. We find the expected containment of the leading weakly coupled bounds within the corresponding non-perturbative region.

The connection between the LWCB and the NPB also holds at the level of the boundary amplitudes. In section~\ref{sec:boundary_amplitudes_NPB}, we treat the right and left non-perturbative boundaries as one-parameter families. We define their weakly coupled limits as points on the boundary at infinities. Their leading weakly coupled limits agree numerically with the scalar-exchange amplitude of region I and the higher-spin amplitude of region III, respectively, see equations~\eqref{eq:equality_right_I} and~\eqref{eq:equality_left_III}. The correspondence is visible in the absorptive partial amplitudes, which develop narrow peaks at the expected pole positions; see figures~\ref{fig:ImT_row_pos} and~\ref{fig:ImT_row_neg}.

Finally, we follow the leading and subleading Regge trajectories of the left-boundary amplitudes by tracking zeros of their partial amplitudes; see section~\ref{sec:summary_first_set_results}. Towards weak coupling, the leading trajectory approaches a fixed curve, while the subleading trajectory moves to infinity in the same rescaled energy variable. These behaviours are shown in figures~\ref{fig:leading_Regge_generic_problem} and~\ref{fig:subleading_Regge_generic_problem}. The limiting leading trajectory closely matches the pole trajectory extracted from region III, as demonstrated in figure~\ref{fig:Regge_together_intro}. This connects the resonance spectrum at finite coupling to the spectrum obtained from the leading weakly coupled bootstrap. 

The above situation provides an example where the higher-order Regge trajectories are present at non-zero coupling, but disappear in the weakly coupled limit. This gives a possible resolution to a puzzle in the LWCB literature: boundary amplitudes of the LWCB often contain a single Regge trajectory~\cite{Albert:2023seb,Albert:2024yap,Berman:2024eid,Huang:2025icl}, while amplitudes with a single or finitely many Regge trajectories are incompatible with crossing and polynomial boundedness~\cite{Eckner:2024pqt,Eckner:2025kve}.

\paragraph{Organisation of the paper}
Section~\ref{sec:framework} introduces the framework for massless scattering. Section~\ref{sec:leading_weakly_coupled_S-matrix_bootstrap} presents the leading weakly coupled bootstrap results. Section~\ref{sec:S-matrix_bootstrap} discusses the non-perturbative results and shows how the leading weakly coupled results emerge in appropriate limits. We conclude in section~\ref{sec:discussion}, where we discuss open problems and possible extensions.

Appendix~\ref{app:massless_limit} introduces our conventions for partial amplitudes.
Appendix~\ref{sec:axioms} explains the axioms used throughout the paper. 

Appendix~\ref{sec:analytic_structure} discusses the asymptotic states and their contributions to the imaginary part of the two-to-two amplitude through the optical theorem. This analysis provides the basis for describing the analytic structure of the massless scattering amplitude. Particular attention is given to the weak-coupling limit $\alpha\to0$ and the definition of the mass gap $M_{\text{gap}}$ for leading weakly coupled amplitudes. In appendix \ref{app:disp_relations} we use this analytic structure to derive dispersion relations.

Appendix~\ref{sec:universal_soft_expansion} derives the universal soft expansion~\eqref{eq:intro_universal_soft_expansion} in two different ways: by performing a one loop computation and by using the optical theorem together with dispersion relations.

In appendix \ref{app:sum-rules} we derive sum-rules for the universal soft expansion coefficients. Appendix~\ref{sec:unitarity_weakly_cpoupled_tail} examines non-linear unitarity in the weakly coupled regime.

Appendix~\ref{sec:resonances} reviews zeros of partial amplitudes and their relation to resonances. It introduces Regge trajectories as families of zeros and explains how zeros approaching the positive real axis become poles of the leading weakly coupled amplitude in the $\alpha \to 0$ limit.

Appendix \ref{app:kink_from_spectrum} provides further discussion of the left boundary in the LWCB. Appendix~\ref{app:corner} performs an analytic bootstrap of the consistent solutions on the left boundary close to the upper-left kink in the LWCB. In appendix \ref{app:numerical_extraction_of_the_Spectra} we provide details on the spectrum extraction in both LWCB and NPB. 

Finally, in appendix~\ref{app:spurious_poles} we discuss a simple mechanism for the emergence of unphysical (spurious) poles in the LWCB in the extremal solutions due to the truncated crossing.

\section{Framework}
\label{sec:framework}

We start in this subsection by introducing the framework of this paper which allows us to treat massless particles. 

In subsection \ref{sec:basics} we introduce the basics of massless particle scattering. In subsection \ref{sec:observables} we define dimensionless observables that can be bounded using $S$-matrix bootstrap techniques. In subsection \ref{sec:rescaling_symmetry} we explain a subtle rescaling symmetry in the description of any massless amplitudes.

In subsection \ref{sec:one_parameter_family} we introduce the notion of a \emph{one-parameter family of amplitudes}. We call this parameter the coupling. We assume in this work that the amplitudes in this one parameter family obey all the axioms of this paper for any value of the coupling, Such a one parameter family in general interpolates between the weak and strong coupling. One can expand such a one parameter family around the zero value of the coupling. We call the leading amplitude in this expansion the \emph{leading weakly coupled amplitude}. It has special properties, we discuss them carefully in subsection \ref{eq:leading_weakly_coupled_amplitude}.

We conclude this section by defining several types of $S$-matrix bootstrap problems in subsection \ref{sec:bootstrap_types}.

\subsection{Basics of scattering of massless particles}
\label{sec:basics}

In this paper we work in $d=4$ space-time dimensions with the mostly plus metric $\eta^{\mu\nu} = \{-,+,+,+\}$. We assume that at low energies the theory contains a single neutral massless scalar particle, created from the vacuum by a real scalar operator $\phi(x)$. We will study the two-to-two scattering process, schematically denoted by
\begin{equation}
	\label{eq:two-to-two_scattering}
	\phi(p_1)\,\phi(p_2)
	\;\longrightarrow\;
	\phi(p_3)\,\phi(p_4),
\end{equation}
where momentum conservation requires $p_1+p_2=p_3+p_4$ and all the external particles are on shell and massless, namely $p_i^2=0$. 

We describe the scattering process \eqref{eq:two-to-two_scattering} by the interacting part of such two-to-two scattering amplitude denoted by 
\begin{equation}
	\label{eq:intro_T}
	T(s,t,u).
\end{equation}
Here $s$, $t$ and $u$ are the standard Mandelstam variables defined as
\begin{equation}
	\label{eq:pion_mandelstam_def}
	s \equiv -(p_1+p_2)^2,
	\qquad
	t \equiv -(p_1-p_3)^2,
	\qquad
	u \equiv -(p_1-p_4)^2.
\end{equation}
Due to momentum conservation and the on-shell condition they satisfy
\begin{equation}
	\label{eq:constraint_stu}
	s+t+u=0.
\end{equation}

The Mandelstam variables $s$, $t$ and $u$ can in general be complex numbers as long as they satisfy the constraint \eqref{eq:constraint_stu}. Then, the amplitude \eqref{eq:intro_T} is a function of three complex variables. The physical range of the Mandelstam variables for $s$-channel scattering is given by
\begin{equation}
	\label{eq:physical_range}
	s\geq 0,\qquad
	t \in [-s, 0],\qquad
	u \in [-s, 0].
\end{equation} 
The amplitude \eqref{eq:intro_T} has a branch cut in this range, and the physical amplitude is obtained by taking its boundary value from above, with the standard $i0$ prescription,
\begin{equation}
	\label{eq:physical_amplitude}
	T_\text{phys}(s,t)\equiv T(s+i0,t,-s-t-i0),\qquad s>0,\qquad t \in[-s,0].
\end{equation}

It is also convenient to introduce the scattering angle $\theta\in[0,\pi]$ between $\vec p_1$ and $\vec p_3$ in the centre-of-mass frame, in terms of which
\begin{equation}
	\label{eq:tu_expressions}
	t = -\frac{s}{2}\,(1-x),\quad
	u = -\frac{s}{2}\,(1+x),
\end{equation}
where $x\equiv \cos\theta$. This parametrization automatically satisfies the constraint \eqref{eq:constraint_stu}. The physical range of the cosine of the scattering angle is $-1\leq x\leq +1$. Applying this range to \eqref{eq:tu_expressions} we immediately recover the physical ranges for the $t$ and $u$ variables stated in \eqref{eq:physical_range}.
Using the scattering angle we can define the interacting part of the partial amplitude as
\begin{equation}
	\label{eq:partial_amplitude_definition}
	T_\ell(s) \equiv \frac{1}{32\pi} \int_{-1}^{+1} dx \,P_\ell(x)\, T(s,t(s,x),u(s,x)),
\end{equation}
where $P_\ell(x)$ are the Legendre polynomials and $s$ can be complex. Using orthogonality of the Legendre polynomials, the above relation can be inverted,
\begin{equation}
	\label{eq:partial_amplitude_inverted}
	T(s,t(s,x),u(s,x)) = 	16\pi \sum_{\ell=0,2,4,\ldots}
	(2\ell+1) P_\ell(x)\,
	T_\ell(s).
\end{equation}
The sum runs over even values of $\ell$ only: for identical scalar particles, Bose symmetry forces the odd partial amplitudes to vanish. 

The full partial amplitude is defined as
\begin{equation}
	\label{eq:partial_waves}
	S_\ell(s) \equiv 1+i\,\rho(s)\,T_\ell(s),
	\qquad
	\rho(s)\equiv
	\begin{cases}
		+1, & \Im s>0,\\[2pt]
		-1, & \Im s<0.
	\end{cases}
\end{equation}
The sign function $\rho(s)$ is the massless limit of the massive two-particle phase-space factor, see appendix~\ref{app:massless_limit} for our conventions and the discussion of alternative conventions. Its only role is to make $S_\ell(s)$ hermitian analytic, see appendix~\ref{sec:axioms}.

\paragraph{Axioms for scattering of massless particles.}
In this work we assume that the scattering amplitude \eqref{eq:intro_T} obeys the following axioms: crossing, analyticity, hermitian analyticity, unitarity, polynomial boundedness / Froissart-Martin bound and the shift symmetry (appearing due to some spontaneous symmetry breaking). In the massive case they were recently reviewed in \cite{Correia:2020xtr}. Here we extend the discussion to the massless case. We explain all these axioms in detail in appendix \ref{sec:axioms}.

Let us write explicitly the unitarity condition, which expresses probability conservation in each channel of fixed energy $\sqrt{s}$ and angular momentum $\ell$, see appendix~\ref{sec:axioms}. In terms of the full partial amplitude it reads as
\begin{equation}
	\left| S_\ell(s+i0)\right| \leq 1,\qquad s>0,\qquad \ell = 0,2,4,\ldots
\end{equation}
By using \eqref{eq:partial_waves} we can also rewrite this condition as
\begin{equation}
	\label{eq:unitarity_intro}
	2\Im T_\ell(s+i0)\geq |T_\ell(s+i0)|^2,\qquad
	s>0,\qquad \ell=0,2,4,\ldots\,.
\end{equation}

In appendix \ref{sec:analytic_structure} we carefully discuss the analytic structure and the origin of the cuts on the real axis in the $s$ complex plane.

In appendix \ref{sec:axioms} we write an IR effective action as a consequence of the shift symmetry. Using this action we can derive the universal soft expansion of the scattering amplitude. We do this carefully in appendix \ref{sec:universal_soft_expansion}. Here we only present the universal soft expansion in the final form.

\paragraph{Universal soft expansion.}
Consider the low energy/soft regime. It is defined by the following limit
\begin{equation}
	\label{eq:soft_point}
	\text{soft point:}\qquad s,t,u\to0
	\qquad
	\text{with fixed ratios}.
\end{equation}
This limit is equivalent to taking \(s\to0\) at fixed scattering angle. Due to the presence of shift symmetry the amplitude must vanish in this limit. This is known as the soft theorem, or Adler zero \cite{Adler:1964um}.

One can refine this statement and obtain the following expansion
\begin{equation}
	\label{eq:intro_universal_soft_expansion}
	T(s,t,u)
	=
	g_2 (s^2+t^2+u^2)
	+
	g_3 s t u
	+
	G_4(\mu) (s^2+t^2+u^2)^2
	-
	\frac{g_2^2}{480\pi^2}h\left(\mu^2;s,t,u\right)
	+
	O(s^5),
\end{equation}
where the function $h(\mu^2;s,t,u)$ is defined as
\begin{multline}
	\label{eq:intro_function_h}
	h(\mu^2;s,t,u)
	\equiv
	s^2(41s^2+t^2+u^2)\log\left(-s/\mu^2\right)
	\\
	+
	t^2(41t^2+s^2+u^2)\log\left(-t/\mu^2\right)
	+
	u^2(41u^2+t^2+s^2)\log\left(-u/\mu^2\right).
\end{multline}
Here $\mu$ is some universal scale and the coefficients $g_2$, $g_3$, and $G_4(\mu)$ are dimensionful real parameters. We will carefully discuss these objects in the next subsection.

We carefully derive the expression \eqref{eq:intro_universal_soft_expansion} in appendix \ref{sec:universal_soft_expansion}.
The expansion \eqref{eq:intro_universal_soft_expansion} is a local expansion around the soft point \eqref{eq:soft_point}. The symbol \(O(s^5)\) also includes possible nonanalytic terms of this order, such as powers of logarithms.  We call the expansion \eqref{eq:intro_universal_soft_expansion} the \emph{universal soft expansion}. The word ``soft'' refers to the expansion around zero energy $s=0$. The word ``universal'' means that its form is independent of a particular UV model within the class of theories considered here. 

For each $z\in\{s,t,u\}$, the $\log\left(-z/\mu^2\right)$ terms in \eqref{eq:intro_universal_soft_expansion} are defined using the principal branch of the logarithm. As a function of $z$, it therefore has a branch cut along the positive real
axis. Its boundary value on the upper edge of this cut is
\begin{equation}
	\log\left[-(z+i0)/\mu^2\right]
	=
	\log\left(z/\mu^2\right)-i\pi,
	\qquad z>0.
\end{equation}

Combining the definition of the physical amplitude \eqref{eq:physical_amplitude} with the universal soft expansion \eqref{eq:intro_universal_soft_expansion} one concludes that
\begin{equation}
	\label{eq:USE_imaginary_part}
	\Im T_\text{phys}(s,t) = \frac{g_2^2}{480\pi}\times s^2(41s^2+t^2+u^2)+O(s^5),
\end{equation}
where $u=-s-t$.

\subsection{Observables}
\label{sec:observables}
Suppose we have performed a scattering experiment and obtained some experimental data for the two-to-two scattering amplitude of massless particles. At low energy this experimental data can be fit by expression \eqref{eq:intro_universal_soft_expansion}. Notice that the expression \eqref{eq:intro_universal_soft_expansion} is independent of $\mu$ overall, namely $\mu \frac{d}{d\mu} T(s,t,u)=0$. As a result we are free to choose any scale $\mu$ to describe this experimental data. The freedom in choosing the value of $\mu$ is related to the freedom of choosing our renormalisation scheme.

In order to see this, notice that the function $h$ defined in \eqref{eq:intro_function_h} obeys the following relation
\begin{equation}
	\label{eq:propery_function_h}
	h(\mu_1^2;s,t,u) = h(\mu_2^2;s,t,u)+42 \log\left(\frac{\mu_2}{\mu_1}\right) \times (s^2+t^2+u^2)^2.
\end{equation}
Now suppose we perform a fit with the following choice of scale $\mu=\mu_1$ and the coefficient $G_4(\mu_1)$. This fit will be identical to the one performed by using the scale $\mu=\mu_2$ in \eqref{eq:intro_universal_soft_expansion} if we require that
\begin{equation}
	G_4(\mu_2) = G_4(\mu_1) + 42 \log\left(\frac{\mu_2}{\mu_1}\right) \times\left(-
	\frac{g_2^2}{480\pi^2}\right).
\end{equation}
This relation simply absorbs the second term in \eqref{eq:propery_function_h}. Thus, changing the value of $\mu$ simply amounts to redefining the coefficient $G_4$.  This means that in practice we can fix the value of $\mu$ to any convenient scale. For some problems a particularly convenient choice is
to set $\mu^2=1/\sqrt{g_2}$, we define
\begin{equation}
	\label{eq:definition_g4}
	g_4 \equiv G_4 \left(g_2^{-1/4}\right).
\end{equation}

Analogously, we can take into account higher order terms in the universal soft expansion \eqref{eq:intro_universal_soft_expansion}. They will contain higher order coefficients $g_n$.
We use the coefficients $g_n$ to characterize the space of scattering amplitudes. 

Due to the presence of logs, the amplitude is not analytic at the soft point, and \eqref{eq:intro_universal_soft_expansion} is an asymptotic expansion as $s\to0$. For completeness we derive sum-rules for the coefficients $g_2$, $g_3$ and $g_4$ in appendix \ref{app:generic_sum-rules}. From those relations one immediately obtains the well-known result $g_2>0$ \cite{Adams:2006sv}.

The universal soft expansion coefficients $g_n$ are dimensionful. A convenient set of dimensionless observables is given by the following dimensionless parameters
\begin{equation}
	\label{eq:barred_observables}
	\boxed{
		\bar g_n \equiv \frac{g_n}{g_2^{n/2}},\quad n\geq 3.
	}
\end{equation}
We can also introduce the following dimensionless Mandelstam variables as
\begin{equation}
	\label{eq:mandelstam_barre}
	\bar s \equiv s\sqrt{g_2},\qquad
	\bar t \equiv t\sqrt{g_2},\qquad
	\bar u \equiv u\sqrt{g_2}.
\end{equation}
Using \eqref{eq:barred_observables} and \eqref{eq:mandelstam_barre} we can bring the universal soft expansion \eqref{eq:intro_universal_soft_expansion} in the form that depends only on the dimensionless Mandelstam variables \eqref{eq:mandelstam_barre} and dimensionless observables $\bar g_n$ with $n\geq 3$.

We can also introduce some additional universal scale $M$ for all the theories. For example we could choose $M=100$ GeV throughout the paper. Using this scale we can define dimensionless universal soft expansion coefficients
\begin{equation}
	\label{eq:gothic_observables}
	\mathfrak{g}_n \equiv g_n M^{2n}.
\end{equation}
Using the same scale $M$ we can also define another set of dimensionless Mandelstam variables
\begin{equation}
	\label{eq:mandelstam_tildd}
	\mathfrak s \equiv \frac{s}{M^2}=\frac{\bar s}{\sqrt{\mathfrak{g}_2}},\qquad
	\mathfrak t \equiv \frac{t}{M^2}=\frac{\bar t}{\sqrt{\mathfrak{g}_2}},\qquad
	\mathfrak u \equiv \frac{u}{M^2}=\frac{\bar u}{\sqrt{\mathfrak{g}_2}}.
\end{equation}
Using \eqref{eq:gothic_observables} and \eqref{eq:mandelstam_tildd} we can bring the universal soft expansion \eqref{eq:intro_universal_soft_expansion} in the form that depends only on the dimensionless Mandelstam variables \eqref{eq:mandelstam_tildd} and dimensionless observables $\mathfrak{g}_n$ with $n\geq 2$. 

For future purposes it is also important to introduce another set of dimensionless observables
\begin{equation}
	\label{eq:definition_tilded_observables}
	\boxed{
		\tilde g_n \equiv \frac{\mathfrak{g}_n}{\mathfrak{g}_2} = \frac{g_n}{g_2} M^{2n-4},\qquad n\geq 3.
	}
\end{equation}
The observables \eqref{eq:definition_tilded_observables} will be useful for discussing weakly coupled theories.
We can simply relate these observables to the barred observables defined in \eqref{eq:barred_observables} as
\begin{equation}
	\label{eq:relation_bar_tilde}
	\tilde g_3 = \bar g_3\; \sqrt{\mathfrak{g}_2},\qquad
	\tilde g_4 = \bar g_4\; \mathfrak{g}_2.
\end{equation}
From this relation we immediately observe that the following equality holds
\begin{equation}
	\label{eq:equality_ratios}
	\frac{\tilde g_4}{\tilde g_3^2}=
	\frac{\bar g_4}{\bar g_3^2}.
\end{equation}

The two sets of observables correspond to two choices of units familiar from string theory: $g_2^{-1/4}$ and $M$ play the roles of the Planck and string scales, and $\mathfrak g_2=g_2M^4$ that of the string coupling $g_s^2$. By \eqref{eq:relation_bar_tilde}, observables that stay finite in string units, $\tilde g_n$, diverge in Planck units, $\bar g_n$, as $\mathfrak g_2\to0$.

\subsection{Rescaling symmetry in the description of amplitudes}
\label{sec:rescaling_symmetry}
Now recall that the scattering amplitudes in $d=4$ are dimensionless. Thus, they must be functions of dimensionless variables and parameters only. We can choose either $(\bar s, \bar t, \bar u; \bar g_n)$ or $(\mathfrak s, \mathfrak t, \mathfrak u; \mathfrak{g}_2, \tilde g_n)$, with $n\geq3$, to describe them.

Let us now rescale the additional universal scale as
\begin{equation}
	\label{eq:rescaling}
	M \to \lambda M,
\end{equation}
where $\lambda >0$ is a real positive parameter. Under this rescaling the barred variables remain obviously invariant, since they do not depend on $M$. The other dimensionless variables which contain $M$ transform instead as
\begin{equation}
	\label{eq:rescaling_tilded_variables}
	\mathfrak s\to \lambda^{-2} \mathfrak s,\qquad
	\mathfrak t\to \lambda^{-2} \mathfrak t,\qquad
	\mathfrak u\to \lambda^{-2} \mathfrak u,\qquad
	\mathfrak g_2\to\lambda^4\mathfrak g_2,\qquad
	\tilde g_n \to \lambda^{2n-4} \tilde g_n.
\end{equation}
We observe that the following quantity 
\begin{equation}
	\label{eq:invariant_combination}
	\tilde g_3\, \mathfrak s = \bar g_3 \bar s=\frac{g_3}{g_2}\,s,
\end{equation}
remains invariant under the rescaling \eqref{eq:rescaling}. It measures the energy in units of the scale $|g_2/g_3|^{1/2}$, which is set by the amplitude itself and does not involve $M$.

The rescaling \eqref{eq:rescaling} is a symmetry of the description of the amplitude: it changes the arbitrary reference scale $M$ while leaving the physical amplitude unchanged. Indeed, the amplitude can be expressed entirely in terms of barred variables and parameters, which do not depend on $M$. In the fraktur description, the variables and parameters must therefore combine into an expression invariant under \eqref{eq:rescaling}. One such invariant combination is shown explicitly in equation \eqref{eq:invariant_combination}.

\subsection{A one-parameter family of amplitudes}
\label{sec:one_parameter_family}

Let us now assume that there is a UV complete theory which defines a one parameter family of amplitudes
\begin{equation}
	\label{eq:intro_one_parameter_family}
	T(s,t,u;\alpha),
\end{equation}
where $\alpha\in [0,1]$ is dimensionless. Let us assume that for every fixed value of $\alpha$, the amplitude \eqref{eq:intro_one_parameter_family} obeys all the axioms of appendix \ref{sec:axioms}. In addition, we assume that the amplitude is a smooth function in $\alpha$ and it vanishes in the $\alpha\to0$ limit. \emph{In this paper we refer to the parameter $\alpha$ as the coupling.} 
We refer to the regime $\alpha\sim 1$ as the \emph{finite coupling regime}. We refer to the regime $\alpha\ll 1$ as the \emph{weak coupling regime}. In these terms, the family of amplitudes \eqref{eq:intro_one_parameter_family} interpolates between the weak and finite coupling $\alpha$. 

A typical example of a one-parameter family of amplitudes \eqref{eq:intro_one_parameter_family} is QCD with $N_c\geq 2$ colours and $N_f\geq 2$ flavours.\footnote{In this paper we work with a single massless scalar particle, thus, the case with $N_f\geq 2$ is not covered by our results. We discuss how one can include flavour in the discussion section.} We can take $N_f\geq 2$ fixed and identify $\alpha$ with $N_c$ as $\alpha=\frac{2}{N_c}$. As $N_c$ ranges over $2,3,4,\ldots$, the parameter $\alpha$ 
takes discrete values in $(0,1]$. It reaches the $\alpha =0$ point only in the 't Hooft limit $N_c\to\infty$. 

The universal soft expansion \eqref{eq:intro_universal_soft_expansion} for the one parameter family of amplitudes \eqref{eq:intro_one_parameter_family} now looks like
\begin{multline}
	\label{eq:intro_universal_soft_expansion_OPF}
	T(s,t,u;\alpha)
	=
	g_2(\alpha) (s^2+t^2+u^2)
	+
	g_3(\alpha) s t u\\
	+
	G_4(\alpha;\mu) (s^2+t^2+u^2)^2
	-
	\frac{g_2(\alpha)^2}{480\pi^2}h\left(\mu^2;s,t,u\right)
	+
	O(s^5)\,.
\end{multline}
As you can see the universal soft expansion coefficients now depend on the parameter $\alpha$.

In the weak coupling regime it is useful to expand the amplitude \eqref{eq:intro_one_parameter_family} around $\alpha=0$. We get then
\begin{equation}
	\label{eq:intro_amplitude_expansion}
	T(s,t,u;\alpha) = \alpha\, T^{(0)}(s,t,u) + \alpha^2\, T^{(1)}(s,t,u) + O\left(\alpha^3\right).
\end{equation}
Analogously, we can expand the universal soft expansion coefficients in \eqref{eq:intro_universal_soft_expansion_OPF}. We can write
\begin{equation}
	\label{eq:expansion_observables_g}
	\begin{aligned}
		g_n(\alpha) &= \alpha\, g_n^{(0)} + \alpha^2\, g_n^{(1)}+O(\alpha^3),\qquad n=2,3,\\
		G_4(\alpha;\mu) &=  \alpha\, G_4^{(0)}(\mu) + \alpha^2\, G_4^{(1)}(\mu)+O(\alpha^3).
	\end{aligned}
\end{equation}
Here $g_n^{(i)}$ and $G_4^{(i)}(\mu) $ are the coefficients of the expansion. Recall our definition of the observable $g_4$ given in \eqref{eq:definition_g4}. For this observable we have the following expansion then
\begin{equation}
	g_4(\alpha)
	=
	\alpha\,g_4^{(0)}
	+
	\frac{7\bigl(g_2^{(0)}\bigr)^2}{320\pi^2}\,
	\alpha^2\log\alpha
	+
	\alpha^2\,g_4^{(1)}
	+
	O\!\left(\alpha^3, \alpha^3 \log\alpha\right),
\end{equation}
where $g_4^{(i)}$ are the coefficients of the expansion. Notice the presence of the log term which contains $g_2^{(0)}$.

A one parameter family \eqref{eq:intro_one_parameter_family} can also come from some Lagrangian description. Then, the expansion \eqref{eq:intro_amplitude_expansion} is nothing but the perturbative expansion: $T^{(0)}(s,t,u)$ is the tree-level amplitude, computed from tree-level Feynman diagrams, $T^{(1)}(s,t,u)$ is the one-loop amplitude, computed from one-loop Feynman diagrams, and so on.

Let us now discuss how the dimensionless observables defined in subsection \ref{sec:observables} behave in the $\alpha \to 0$ limit. The barred dimensionless observables introduced in \eqref{eq:barred_observables} behave as
\begin{align}
	\label{eq:intro_barg3_expansion}
	\bar g_3(\alpha) &\equiv \frac{g_3(\alpha)}{g_2(\alpha)^{3/2}} = 
	\frac{1}{\sqrt\alpha} \left(\bar g_3^{(0)} + O(\alpha) \right),\\
	\label{eq:intro_barg4_expansion}
	\bar g_4(\alpha) &\equiv \frac{g_4(\alpha)}{g_2(\alpha)^2} = 
	\frac{1}{\alpha} \left( \bar g_4^{(0)} + O(\alpha, \alpha \log\alpha)\right),
\end{align}
where we have defined
\begin{equation}
	\bar g_n^{(0)} \equiv g_n^{(0)}\left(g_2^{(0)}\right)^{-n/2},\qquad
	n=3,4.
\end{equation}
The tilded observables introduced in \eqref{eq:definition_tilded_observables} instead behave as
\begin{equation}
	\tilde g_n(\alpha) = \tilde g_n^{(0)} + O(\alpha), \qquad n=3,4,
\end{equation}
where the leading coefficient is defined as
\begin{equation}
	\label{eq:defintion_leading_tilded}
	\tilde g_n^{(0)} \equiv g_n^{(0)} \left(g_2^{(0)}\right)^{-1} M^{2n-4}.
\end{equation}
Here we can see the main benefit of introducing the tilded observables. For the one parameter family they remain finite in the $\alpha \to 0$ limit, whereas the barred observables diverge. Thus, the tilded observables are much more suitable for studying one parameter families in the weakly coupled regime. This is the behaviour anticipated in section~\ref{sec:observables}: since $\mathfrak g_2=\alpha\,\mathfrak g_2^{(0)}+O(\alpha^2)$, $\alpha$ plays the role of the string coupling $g_s^2$, and the tilded and barred observables are measured in string and Planck units respectively.

\subsection{Leading weakly coupled amplitude}
\label{eq:leading_weakly_coupled_amplitude}

Since we assumed that the one-parameter family of amplitudes \eqref{eq:intro_one_parameter_family} obeys all the axioms, 
each amplitude $T^{(k)}(s,t,u)$ in the expansion \eqref{eq:intro_amplitude_expansion} is crossing symmetric and analytic. Unitarity, being non-linear, instead relates different orders in $\alpha$; at leading order it reduces to positivity, see below. 

Let us focus on the leading weakly coupled amplitude in the expansion \eqref{eq:intro_amplitude_expansion}. We can formally define it, at fixed $s,t,u$, as
\begin{equation}
	\label{eq:intro_leading}
	T^{(0)}(s,t,u) \equiv \lim_{\alpha \to 0 } \alpha^{-1} T(s,t,u;\alpha).
\end{equation}
In the $\alpha\to0$ limit the axioms take a simpler form. Let us summarise these simplifications.

First, the analytic structure of the leading amplitude is simpler. We carefully explain this in appendix \ref{app:analytic_structure_leading_weakly_coupled_amplitudes}. The imaginary part vanishes in the following region
\begin{equation}
	\label{eq:leading_amplitude_extra_condition}
	\Im T^{(0)}(s,t,u) = 0,\qquad |s|,|t|,|u| < M_\text{gap}^2,
\end{equation}
where $M_\text{gap}$ is a model dependent quantity. It is defined as the position of the first singularity of the amplitude, which appears due to possible presence of poles or branch points of stable particles. In terms of the universal scale $M$ we can define the dimensionless gap as
\begin{equation}
	\label{eq:definition_dimensionless_gam}
	\mgap\equiv \frac{M_\text{gap}}{M}.
\end{equation}
A priori, we can have models with $\mgap=0$.
Such cases are, however, pathological \cite{Martin:1966zz}: they arise, for example, when the masses of the exchanged states accumulate at zero, see appendix~\ref{app:analytic_structure_leading_weakly_coupled_amplitudes}. We therefore assume $\mgap>0$.

Second, non-linear unitarity reduces to positivity of the imaginary part of the leading amplitude
\begin{equation}
	\label{eq:positivity_leading}
	\Im T^{(0)}_\ell(s+i0) \geq 0,
	\qquad s\geq M_\text{gap}^2,\qquad \ell=0,2,4,\ldots
\end{equation}
Here we projected the amplitude to partial amplitudes with angular momentum $\ell$. See appendix \ref{sec:unitarity_weakly_cpoupled_tail} for details.

Third, the universal soft expansion \eqref{eq:intro_universal_soft_expansion} simplifies. By plugging there \eqref{eq:expansion_observables_g} and taking the $\alpha \to 0$ limit, we immediately get
\begin{equation}
	\label{eq:intro_universal_soft_expansion_leading}
	T^{(0)}(s,t,u)
	=
	g_2^{(0)} (s^2+t^2+u^2)
	+
	g_3^{(0)} s t u
	+
	g_4^{(0)} (s^2+t^2+u^2)^2
	+
	O(s^5).
\end{equation}
All the logarithmic terms vanish in this limit since their contribution at fixed Mandelstam variables behaves as $O(\alpha|\log\alpha|)$ and therefore tends to zero in the $\alpha \to 0$ limit.

\subsection{$S$-matrix bootstrap problems}
\label{sec:bootstrap_types}

In this paper we will focus on the two problems: the non-perturbative $S$-matrix bootstrap and the leading weakly coupled $S$-matrix bootstrap. We will carefully define them below.

\paragraph{Non-perturbative $S$-matrix bootstrap.} The $S$-matrix bootstrap is a set of techniques that allow us to bound the space of scattering amplitudes \eqref{eq:intro_T} satisfying all the axioms summarised above. In practice, these techniques allow us to construct bounds on the dimensionless observables $\bar g_n$ with $n\geq 3$. 

Notice that using the $S$-matrix bootstrap one cannot bound quantities such as $\mathfrak g_2$ and $\tilde g_n$. This is because these involve the additional universal scale \(M\), which is an extrinsic quantity to our problem. We can say this differently. As we explained in subsection \ref{sec:rescaling_symmetry} the amplitudes and physical observables must be invariant under the rescaling $M\to \lambda M$ of our description of amplitudes. The observables $\mathfrak g_2$ and $\tilde g_n$ are not invariant under these rescalings, thus cannot be bounded. We can bound, however, invariant combinations of these observables under rescalings, such as for example $\tilde g_3/\sqrt{ {\tilde g}_4}$.

\paragraph{Leading weakly coupled $S$-matrix bootstrap.}
Let us now consider a one-parameter family of amplitudes $T(s,t,u;\alpha)$. One can ask if there exists a simpler bootstrap problem for this family if $\alpha$ is small, namely when $\alpha\ll 1$.  In the $\alpha \to 0$ limit the answer is affirmative. We refer to this kind of bootstrap problem as the \emph{leading weakly coupled problem}. 

In this case we place bounds on the amplitudes $T^{(0)}(s,t,u)$ defined in \eqref{eq:intro_leading}. This leading amplitude is crossing symmetric, analytic and hermitian analytic, obeys polynomial boundedness with two subtractions, and has the three features of section~\ref{eq:leading_weakly_coupled_amplitude}: the mass gap \eqref{eq:leading_amplitude_extra_condition}, the reduction of unitarity to positivity \eqref{eq:positivity_leading}, and the universal soft expansion \eqref{eq:intro_universal_soft_expansion_leading}.

As we have seen, the barred observables diverge at infinitesimal coupling. Thus, the natural observables we should bound here are $\tilde g_n^{(0)}$ with $n\geq 3$. However, as we already discussed above, these observables are not invariant under the rescaling $M\to \lambda M$. We also notice that under this rescaling the dimensionless mass gap defined in \eqref{eq:definition_dimensionless_gam} transforms as
\begin{equation}
	\mgap \to \lambda^{-1} \mgap.
\end{equation}
Thus the observables invariant under the rescalings that we can bound are
\begin{equation}
	\boxed{
		\mgap^{2n-4} \tilde g_n^{(0)},\qquad n\geq 3.
	}
\end{equation}

\section{Leading weakly coupled $S$-matrix bootstrap}
\label{sec:leading_weakly_coupled_S-matrix_bootstrap}

\begin{figure}[t]
	\centering
	\includegraphics[scale=0.4]{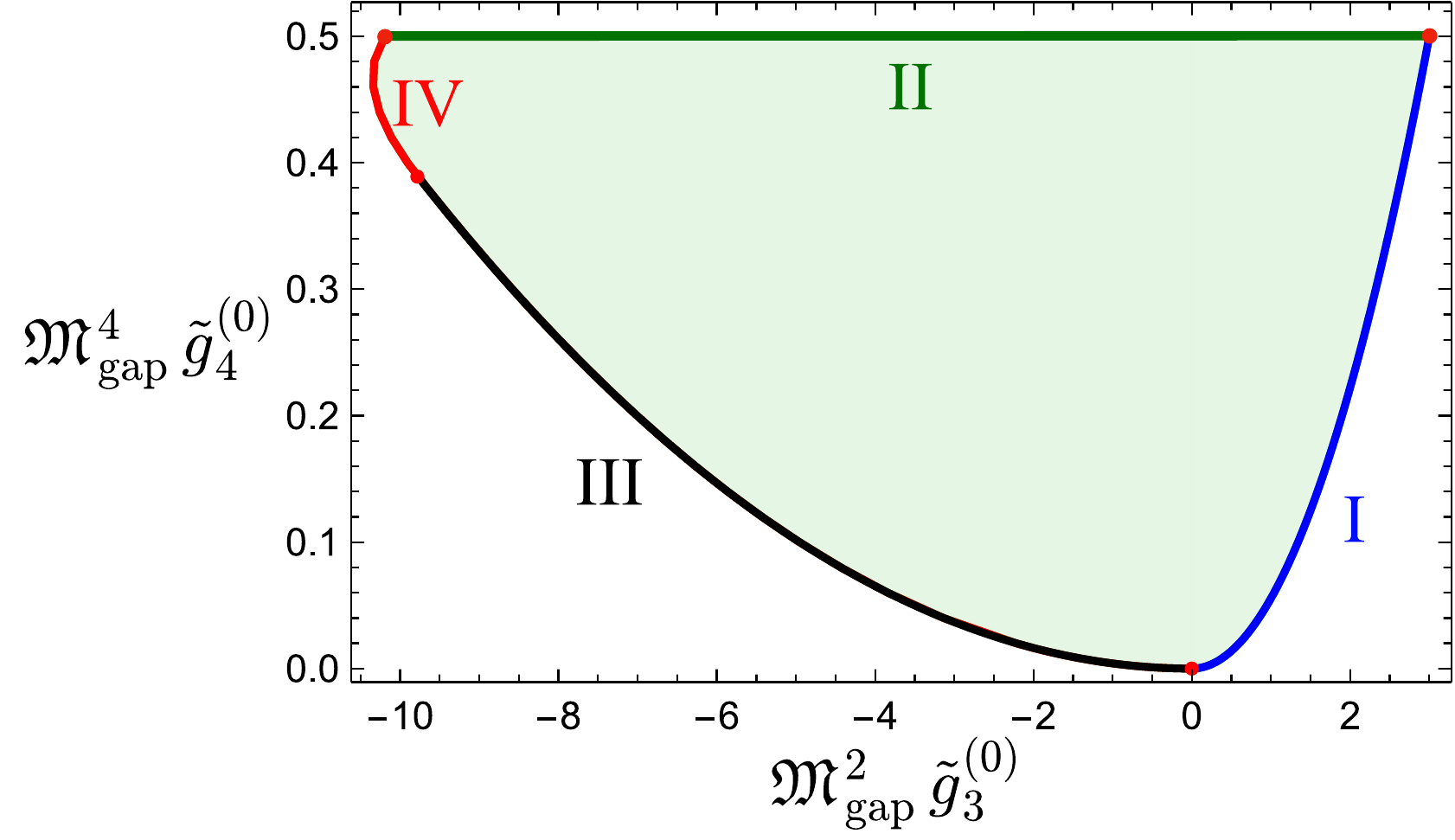}
	\caption{The bound on \(\left(\mgap^2\tilde g_3^{(0)},\mgap^4\tilde g_4^{(0)}\right)\) obtained by solving the leading weakly coupled $S$-matrix bootstrap problem. The allowed region is shaded in green. The boundary of the allowed region consists of four branches: I, II, III and IV.}
	\label{fig:LWC_intro}
\end{figure}

Let us now present the state of the art results for the leading weakly coupled $S$-matrix bootstrap problem, studied in \cite{Bellazzini:2020cot,Caron-Huot:2020cmc,Tolley:2020gtv}. The bound on the coefficients $(\mgap^2\tilde g_3^{(0)}, \mgap^4\tilde g_4^{(0)})$ obtained in \cite{Caron-Huot:2020cmc}  is shown in figure \ref{fig:LWC_intro}. 

In this section we carefully discuss the boundary of figure \ref{fig:LWC_intro} and study the amplitudes saturating the boundary. We start in subsection \ref{sec:kinks} where we discuss the shape of the boundary and its kinks. In subsection \ref{sec:amplitudes_boundary_weakly_coupled} we explain what the amplitudes saturating the boundary look like. 

\subsection{Shape of the boundary and its kinks}
\label{sec:kinks}

The boundary of figure \ref{fig:LWC_intro} has two obvious kinks. The first kink is where regions I and II meet. 
Its position is given by
\begin{equation}
	\left( \mgap^2\tilde g_3^{(0)},  \mgap^4\tilde g_4^{(0)} \right) =(3,\,1/2).
\end{equation}
The second kink is where regions II and IV meet. 
Its position is given by
\begin{equation}
	\left( \mgap^2\tilde g_3^{(0)},  \mgap^4\tilde g_4^{(0)} \right) =(-|v|,\,1/2),
\end{equation}
where the value of $|v|$ reads as \cite{Caron-Huot:2020cmc}
\begin{equation}
	\label{eq:value_v}
	|v| \equiv \frac{6\,(1-2\log2)}{4\log2-3}\approx 10.192\,,
\end{equation}
we will explain its meaning below \eqref{eq:amplitudes_region_II}.
Region II connects the two kinks above, it is simply given by the straight line
\begin{equation}
	\text{Region II:}\qquad
	\mgap^4 \tilde g_4^{(0)} =1/2,\qquad
	-|v| \leq \mgap^2 \tilde g_3^{(0)} \leq 3.
\end{equation}

\begin{figure}[t]
	\centering
	\includegraphics[scale=0.55]{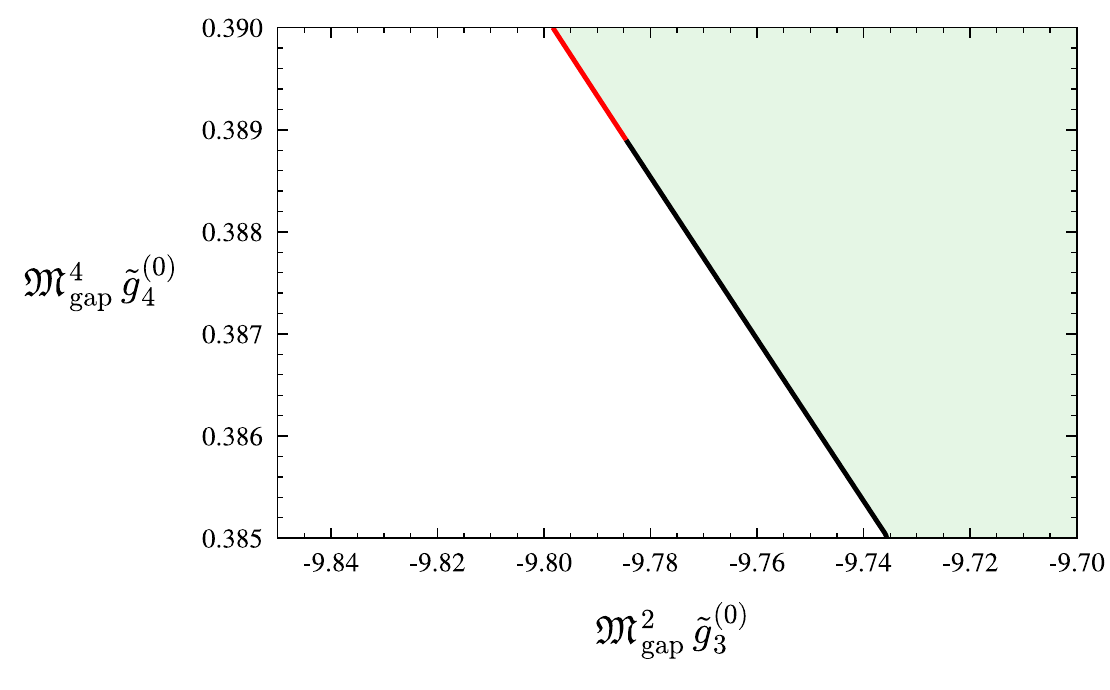}
	\caption{A zoomed version of the bound in figure \ref{fig:LWC_intro} around the point \eqref{eq:derivative_kink}. The boundary itself looks smooth in this region. }
	\label{fig:CH_bounds_zoomed}
	
	\centering
	\includegraphics[width=0.48\textwidth]{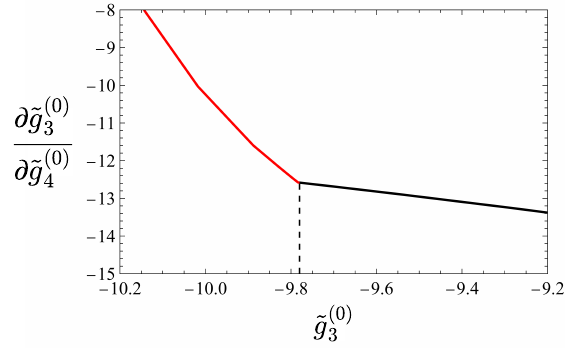}
	\hfill
	\includegraphics[width=0.48\textwidth]{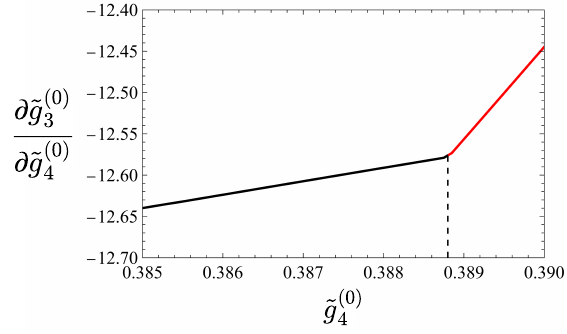}
	\caption{Here we set $\mgap =1$ in order to simplify the labels. On the left figure we plot \(\partial \tilde g_3^{(0)}/\partial \tilde g_4^{(0)}\) as a function of \(\tilde g_3^{(0)}\). We observe a kink at $\tilde g_3^{(0)} \approx -9.77$. Its position is marked by the dashed vertical line. On the right figure we plot \(\partial \tilde g_3^{(0)}/\partial \tilde g_4^{(0)}\) as a function of \(\tilde g_4^{(0)}\). We observe a kink at $\tilde g_4^{(0)} \approx 0.389$. Its position is also marked by the dashed vertical line. } 
	\label{fig:kink}
\end{figure}

There is one more kink at the position where regions III and IV meet. If we zoom in on the boundary in the vicinity of this point we observe that the boundary looks smooth, see figure \ref{fig:CH_bounds_zoomed}. However, if we look at 
the first derivative $\partial\tilde g_3^{(0)}/\partial\tilde g_4^{(0)}$, plotted against either coordinate, we immediately find a kink, see figure \ref{fig:kink}. We call this the derivative kink. Its position is given by\footnote{The error comes from the width of the jump of the second derivative of the boundary, seen as the kink of figure~\ref{fig:kink}, and from the convergence in the truncation $N_{\max}$ of the numerics, see appendix~\ref{app:numerical_extraction_of_the_spectra_in_the_weakly_coupled_problem}. The former dominates for $\tilde g_4^{(0)}$, the latter for $\tilde g_3^{(0)}$.}
\begin{equation}
	\label{eq:derivative_kink}
	\text{derivative kink}:\qquad
	\left(\mgap^2\tilde g_3^{(0)} , \mgap^4\tilde g_4^{(0)}\right) = (-9.77 \pm 0.01, 0.3889 \pm 0.0002).
\end{equation}
The special role of this point was already noticed in \cite{Berman:2024eid}. 

Region I is given by the following parabola
\begin{equation}
	\label{eq:region_I_boundary}
	\text{Region I:}\qquad
	\tilde g_3^{(0)} = 3\sqrt{2}\sqrt{\tilde g_4^{(0)} }.
\end{equation}
Region III is given by another parabola\footnote{The error combines the extrapolation of the boundary points to $N_{\max}\to\infty$ with the error of a constant fit to the ratio $\tilde g_3^{(0)}/\sqrt{\tilde g_4^{(0)}}$.}
\begin{equation}
	\label{eq:region_III_boundary}
	\text{Region III:}\qquad
	\tilde g_3^{(0)} = -(15.65 \pm 0.03)\sqrt{\tilde g_4^{(0)} }.
\end{equation}
Since $\tilde g_3^{(0)}/\sqrt{\tilde g_4^{(0)}}$ is invariant under the rescaling \eqref{eq:rescaling}, these parabolas do not depend on $\mgap$: changing $\mgap$ only moves their end points. Regions II and IV instead depend on $\mgap$.

\begin{figure}[t]
	\centering
	\includegraphics[width=0.67\textwidth]{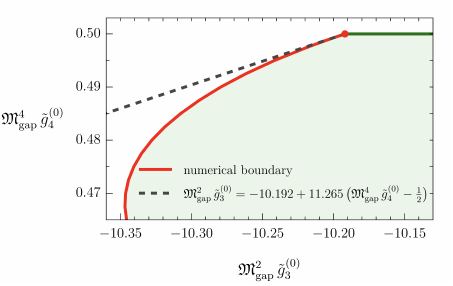}
	\caption{Zoom of figure~\ref{fig:LWC_intro} around the top left kink $(-|v|,1/2)$ (red dot), where region II (green) meets region IV (red). Solid red line: numerical boundary, $N_{\max}=14$. Dashed line: the leading-order result \eqref{eq:corner_tangent} found in appendix~\ref{app:corner}. The boundary leaves the kink tangent to the dashed line.}
	\label{fig:corner_zoom}
\end{figure}

There is no simple analytic expression for the boundary in region IV.
Notice, that the absolute minimum of $\mgap^2\tilde g_3^{(0)}$ value lies in the middle of region IV, not at its endpoints. We can gain some additional understanding of region IV, by performing analytic computations (analytic bootstrap). The details of these computations are given in appendix~\ref{app:corner}. They are based on perturbing the amplitude at the top left kink, which we know exactly, see section~\ref{sec:amplitudes_boundary_weakly_coupled}, at leading order in $(\tfrac12-\mgap^4\tilde g_4^{(0)})$. The constraints of section~\ref{eq:leading_weakly_coupled_amplitude} fix the leading perturbation of this amplitude up to a single parameter. Minimisation of $\tilde g_3^{(0)}$ fixes this parameter and leads to the following boundary shape
\begin{equation}
	\label{eq:corner_tangent}
	\mgap^2\tilde g_3^{(0)}=-|v|+S\,\big(\mgap^4\tilde g_4^{(0)}-\tfrac12\big)+O\Big(\big(\tfrac12-\mgap^4\tilde g_4^{(0)}\big)^2\Big)\,,
\end{equation}
where the coefficient controlling the slope of the boundary is $S\approx11.265$,  its  closed form is given in equation \eqref{eq:corner_slope_exact}. In figure~\ref{fig:corner_zoom}, we show the zoomed in version of figure \ref{fig:LWC_intro} around the top left kink and compare the boundary of region IV with the above analytic prediction.

From figure \ref{fig:LWC_intro} we can also deduce the following universal projective bound
\begin{equation}
	\label{eq:projective_bound_LWC}
	-15.65\lessapprox \left( \frac{\tilde g_3^{(0)}}{\sqrt{\tilde g_4^{(0)}}} \right) \leq 3\sqrt{2}\,.
\end{equation}
The ratio does not depend on $M$ or $\mgap$. The left bound is saturated along region III and the right bound along region I.

\subsection{Amplitudes on the boundary}
\label{sec:amplitudes_boundary_weakly_coupled}

The amplitudes on the boundary of figure \ref{fig:LWC_intro} have been studied in \cite{Caron-Huot:2020cmc,Berman:2024eid}. In this subsection we develop further on their results. In what follows we will write all the amplitudes with a generic value of $\mgap$.

\paragraph{Region I}
The amplitudes in  region I are given by 
\begin{equation}
	\label{eq:amplitudes_region_I}
	T^{(0)}_{I}(s,t,u)
	=
	3\left(\frac{1}{3-\tilde g_3^{(0)}\mathfrak s}
	+
	\frac{1}{3-\tilde g_3^{(0)}\mathfrak t}
	+
	\frac{1}{3-\tilde g_3^{(0)}\mathfrak u}
	-1\right)\,, ~~  0<\tilde g_3^{(0)} \mgap^2 \leq 3.
\end{equation}
This amplitude describes a contribution of a scalar particle with its mass defined by the position of the poles, namely $\mathfrak m^2\equiv m^2/M^2=3/\tilde g_3^{(0)}$. Expanding the amplitude around the soft point we obtain 
\begin{equation}
	\label{eq:coefficients_region_I}
	M^4g_2^{(0)}=\mathfrak{m}^{-4},\qquad
	\tilde g_3^{(0)}=3\mathfrak{m}^{-2},\qquad
	\tilde g_4^{(0)}=\mathfrak m^{-4}/2
\end{equation}
From here we immediately get the parabola \eqref{eq:region_I_boundary}. In region I the inequality $\mathfrak m\geq\mgap$ holds. It is saturated at the position of the top right kink. The joint point between regions I and III is reached as $\mathfrak m\to\infty$, where the scalar massive particle decouples.

The imaginary part of the partial amplitude in region I reads as
\begin{equation}
	\label{eq:amplitude_region_I_imaginary_part}
	\Im T^{(0)}_{I,\ell}(s+i0)=\frac{3}{16}\,\delta\big(\tilde g_3^{(0)}\mathfrak s-3\big)\,\delta_{\ell0}.
\end{equation}

\paragraph{Region II}
The amplitudes in region II are given instead by
\begin{equation}
	\label{eq:amplitudes_region_II}
	T^{(0)}_{II} (s,t,u)
	= \mgap^2\times\frac{\tilde g_3^{(0)}\, \mathfrak s \mathfrak t \mathfrak u-2\, (\mathfrak s \mathfrak t+\mathfrak s \mathfrak u+\mathfrak t \mathfrak u)}
	{\left(\mgap^2-\mathfrak s\right) \left(\mgap^2-\mathfrak t\right) \left(\mgap^2-\mathfrak u\right)}\,, ~~  -|v| \leq \tilde g_3^{(0)} \mgap^2 \leq 3\,.
\end{equation}
They are a combination of two amplitudes
\begin{equation}
	T^{(0)}_{II}(s,t,u)=\big(\mgap^2\tilde g_3^{(0)}-2\big)\,T^{(0)}_{I}(s,t,u)-2\big(\mgap^2\tilde g_3^{(0)}-3\big)\,T^{(0)}_{\text{IST}}(s,t,u),
\end{equation}
where $T^{(0)}_I$ is the amplitude of region I \eqref{eq:amplitudes_region_I} with the mass $\mathfrak{m}$ fixed by the scalar gap, namely $\mathfrak{m}=\mgap$. The infinite spin tower (IST) amplitude is given by
\begin{equation}
	\label{eq:IST}
    T^{(0)}_{\text{IST}}=\frac{\mgap^6}{(\mgap^2-\mathfrak s)(\mgap^2-\mathfrak t)(\mgap^2-\mathfrak u)}-1.
\end{equation}
Moving left from the top right kink turns on the infinite spin tower and subtracts the scalar. The spin-0 residue vanishes at the top left kink, $\mgap^2\tilde g_3^{(0)}=-|v|$, and would become negative beyond it, violating positivity \eqref{eq:positivity_leading}.

\paragraph{Region III}
Let us now discuss  the amplitudes in region III. We extract these amplitudes numerically. The details of this extraction are provided in appendix~\ref{app:numerical_extraction_of_the_spectra_in_the_weakly_coupled_problem}. We observe that the amplitudes in region III have the following form
\begin{equation}
	\label{eq:amplitudes_region_III}
	\begin{split}
	T^{(0)}_{III}(s,t,u) &={}\sum_{J=2,4,\ldots}c_J\,P_J\!\left(1+\frac{2|\tilde g_3^{(0)}|\mathfrak t}{a_J}\right)\left(\frac{1}{a_J-|\tilde g_3^{(0)}|\mathfrak s}+\frac{1}{a_J-|\tilde g_3^{(0)}|\mathfrak u}\right)\\
	&+T_{\rm subtraction}(\mathfrak t)+T_{\rm rest}(s,t,u),
	\end{split}
\end{equation}
where the pole positions are given by
\begin{equation}
	\label{eq:defintion_aJ}
	a_J\equiv\big|\tilde g_3^{(0)}\big|\,\left[\mathfrak m_J\left(\tilde g_3^{(0)}\right)\right]^2,\qquad \mathfrak m_J\equiv\frac{m_J}{M}.
\end{equation}
The first line in \eqref{eq:amplitudes_region_III} represents a contribution of poles due to particles with spin $J$, masses $\mathfrak m_J^2=a_J/|\tilde g_3^{(0)}|$ and residue coefficients $c_J$. The subtraction term depends only on $\mathfrak{t}$. Its explicit expression is completely fixed by the first line in \eqref{eq:amplitudes_region_III} together with the associated dispersion relation  \eqref{eq:fixed_t_DR}. We denote by $T_{\rm rest}(s,t,u)$ the rest of the amplitude. This piece is required at this stage to restore $s-t$ crossing symmetry in the expression \eqref{eq:amplitudes_region_III}. We will discuss this piece in more details below.

The expression \eqref{eq:amplitudes_region_III} is completely independent of the value of the mass gap $\mgap$ and all the poles obey 
\begin{equation}
	\mgap < \mathfrak{m}_J,\qquad J=2,4,\ldots
\end{equation}
The form of equation \eqref{eq:amplitudes_region_III} is constrained by the requirement of invariance under the rescaling symmetry $M \to \lambda M$, hence the appearance of rescaling invariant combinations $|\tilde g_3^{(0)}| \mathfrak{m}_J^2$ and $|\tilde g_3^{(0)}|\mathfrak s$. 

The pole positions $a_J$ defined in \eqref{eq:defintion_aJ} and the residue coefficients $c_J$ must be independent of $\tilde g_3^{(0)}$. In order to see this one can expand the expression \eqref{eq:amplitudes_region_III} around the soft point and compute the values of $\tilde g_3^{(0)}$ and $\tilde g_4^{(0)}$. The two form the parabola boundary of region III given by \eqref{eq:region_III_boundary} only if $a_J$ and $c_J$ are constant.

\begin{figure}
	\centering
	\includegraphics[width=0.85\linewidth]{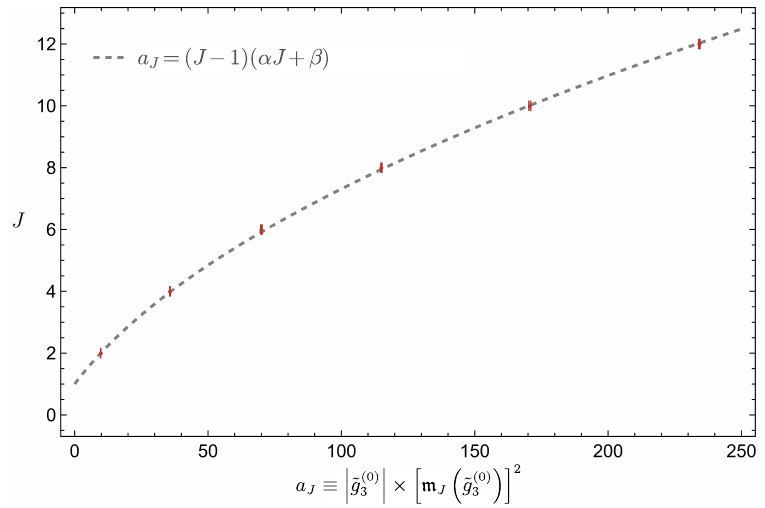}
	\caption{Regge trajectory of the amplitude in region III. In these variables the curve is completely independent of the position on the boundary.}
	\label{fig:leading_weakly_coupled_regge_trajectory}
	
	\vspace{3mm}
	
	\centering
	\includegraphics[width=0.9\linewidth]{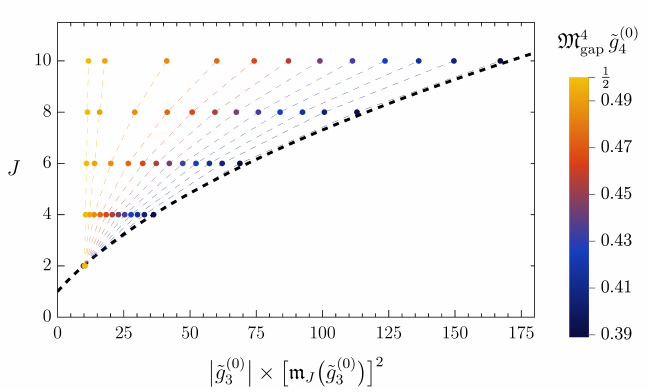}
	\caption{Regge trajectory of the amplitude in region IV. Here the value of $\tilde g_3^{(0)}$ is a function of $\tilde g_4^{(0)}$. The values $\tilde g_4^{(0)}\in[0.389,1/2]$ span region IV. Regge trajectories for different values of $\tilde g_4^{(0)}$ are given by different colours. The Regge trajectory of region III given in figure \ref{fig:leading_weakly_coupled_regge_trajectory} is depicted here by the dashed line.}
	\label{fig:leading_Regge_EFT_problem}
\end{figure}

We have extracted the values of $a_J$ numerically. We plot them against $J$ in figure \ref{fig:leading_weakly_coupled_regge_trajectory}. The curve on this figure is the first Regge trajectory. The red dots are the extracted numerical values and the grey dashed curve is our best fit given by\footnote{The error comes from the error of the fit where the error on the masses was extrapolated as described in appendix~\ref{app:numerical_extraction_of_the_Spectra}.} 
\begin{equation}
	a_J=(J-1)(\alpha J+\beta), \qquad \alpha=1.15 \pm 0.01, \quad \beta=7.46\pm 0.07\text{\footnotemark}.
	\label{eq:traj_EFT_fit}
\end{equation}\footnotetext{In this section $\alpha$ and $\beta$ are the fit parameters, not to be confused with the weak coupling parameters in section~\ref{sec:S-matrix_bootstrap}.}
This fit has intercept one by construction. Leaving the intercept free gives $J(a_J=0)=0.93\pm0.12$, consistent with one, while any value below two is allowed in our setup.
The square-root growth of the fit  has a simple geometric meaning. A resonance of spin $J$ and mass $m_J$ corresponds to the impact parameter
\begin{equation}
	b_J\equiv \frac{2J}{m_J}
	= \frac{2J \sqrt{|g_3^{(0)}|/g_2^{(0)}}}{\sqrt{a_J}}.
\end{equation}
Plugging here the fit \eqref{eq:traj_EFT_fit} and taking $J \gg 1$ we get
\begin{equation}
	b_\star \equiv b_{J \gg 1} =2 \sqrt{|g_3^{(0)}|/\left(\alpha \, g_2^{(0)}\right)} = const
\end{equation}
Since this is constant, the amplitude in region III describes diffraction off a rigid ring of diameter $b_\star$.\footnote{In \cite{Berman:2026jkx}, the authors recently showed that for an ordered
amplitude the trajectory asymptotically grows at least as $J\gtrsim a_J^{1/\nu}$, with
$\nu=\sqrt{2}\log(1+\sqrt{2})\approx 1.25$. If this result extends to fully crossing-symmetric amplitudes, the square-root-like trajectory we find numerically violates it, and its shape has
to change at large spin.}

Using \eqref{eq:amplitudes_region_III}  we can compute the imaginary part of the associated partial amplitudes. They read
\begin{equation}
	\label{eq:amplitude_region_III_imaginary_part}
	\Im T^{(0)}_{III,\ell}(s+i0)=\frac{c_\ell}{16(2\ell+1)}\,\delta\big(|\tilde g_3^{(0)}|\mathfrak s-a_\ell\big)+\Im T_{\rm{rest},\ell}(s+i0),\qquad \ell=2,4,\ldots
\end{equation}

Let us now discuss crossing symmetry of \eqref{eq:amplitudes_region_III}. The first line of \eqref{eq:amplitudes_region_III} is $s-u$ symmetric, however it is not obviously $s-t$ symmetric. The $s-t$ symmetry of the first line requires $t$-channel poles at $|\tilde g_3^{(0)}|\mathfrak t=a_J$ and residues $c_J\,P_J\big(1+2|\tilde g_3^{(0)}|\mathfrak s/a_J\big)$. 
These poles cannot come from the subtraction term, because the residues of these poles depend on $s$, while the subtraction terms only depend on $t$.
We denote by $T_{\rm rest}(s,t,u)$ the part of the amplitude in region III which takes into account the effects of the $t$-channel poles. In what follows we discuss how this part of the amplitude could look like.

The amplitude $T_{\rm rest}(s,t,u)$ cannot be an explicit sum of $t$-channel poles. Residues of such poles behave as $P_J(s)\sim s^J$ at large $s$. For our Regge trajectory fit \eqref{eq:traj_EFT_fit} the amplitude would behave as $e^{\sqrt{s}}$ at large $s$ and fixed $t$. This violates polynomial boundedness.

There is a mechanism which allows to generate $t$-channel poles from an infinite number of Regge trajectories, which are explicitly only $s-u$ symmetric term by term. Amplitudes, which realise this mechanism are called dual resonance amplitudes. If this mechanism were responsible for the generation of $t$-channel poles in \eqref{eq:amplitudes_region_III}, then $T_{\rm rest}(s,t,u)$ would have had an infinite tower of Regge trajectories (second trajectory, third trajectory, etc) \cite{Eckner:2024pqt,Eckner:2025kve}. Within our numerical precision we do not see these additional trajectories in the leading weakly coupled bootstrap, see appendix \ref{app:numerical_extraction_of_the_spectra_in_the_weakly_coupled_problem} for details. These trajectories must show up at high energies $|\tilde g_3^{(0)}|\mathfrak s \gtrsim X$, where $X$ is some large number.
Moreover, in dual resonance models the leading Regge trajectory should grow faster than $J\sim \sqrt s\,\log s$ \cite{Caron-Huot:2016icg}. This behaviour is in tension with our observed best fit \eqref{eq:traj_EFT_fit} where $J\sim \sqrt s$.\footnote{In principle we could have fiddled with our  fit \eqref{eq:traj_EFT_fit} and obtain a faster than $J\sim \sqrt s\,\log s$ behaviour given the small size of the window we fit $J\leq12$. One such fit option could be $J\simeq a\sqrt{s}\log^2(s/s_0)$ with $a$ and $s_0$ being free parameters. Another fit option could be $J\simeq a\,s^{1/2+\epsilon}$ with $a$ and $\epsilon$ being free parameters.} 

In the next section we will discover that the leading weakly coupled amplitudes in region III are obtained as a weakly coupled limit of a certain one-parameter family with coupling $\alpha$. This one-parameter family has indeed multiple Regge trajectories at finite coupling $\alpha$. However, as we take the weakly coupled limit $\alpha \to 0$ all the sub-leading Regge trajectories decouple. In other words we see that  $X \to \infty$ as $\alpha \to 0$. We will discuss this in detail in section ~\ref{sec:summary_first_set_results}.

\paragraph{Region IV}
When we move along region III towards region IV, as $|\tilde g_3^{(0)}|$ grows, the masses of the resonances $\mathfrak m_J^2=a_J/|\tilde g_3^{(0)}|$ decrease. At the derivative kink, where regions III and IV meet, the lightest resonance with $J=2$ reaches the mass gap,
\begin{equation}
	\label{eq:saturation_mass_gap}
	\text{derivative kink:}\qquad
	\mgap = \mathfrak{m}_{J=2}\,.
\end{equation}
Once we move past the derivative kink the mass of the $J=2$ pole would have kept decreasing. However, this is forbidden by the presence of the mass gap: no poles can be below it by definition. Thus, the mass of the $J=2$ pole stays at the mass gap along the whole of region IV. This introduces an explicit dependence on the mass gap of the amplitude in region IV. This dependence generates a drastic change in the behaviour of the boundary.

The amplitude in region IV has the same form as the amplitude in region III given by equation \eqref{eq:amplitudes_region_III} with only one difference that the position of the $J=2$ pole is fixed by the constraint \eqref{eq:saturation_mass_gap}. As a consequence, the coefficient $a_J$, defined in \eqref{eq:defintion_aJ}, and the residue $c_J$ do not stay constant when we move through region IV. Let us visualise it.

We have extracted all the pole positions in region IV. We have plotted them against the angular momentum label $J$ in figure \ref{fig:leading_Regge_EFT_problem}. In order to describe region IV we use the $\tilde g_4^{(0)}$ variable. (Region IV is multivalued in the variable $\tilde g_3^{(0)}$.) As we approach the derivative kink we hit the amplitude of region III, which is depicted by the dashed line there. As $\tilde g_4^{(0)}\to1/2$ we approach the top left kink in figure \ref{fig:LWC_intro}, where all resonances saturate the mass gap, namely $\mgap = \mathfrak{m}_J$ for all $J=2,4,\ldots$. At this kink we reach the amplitude of region II given by \eqref{eq:amplitudes_region_II}. We discuss the vicinity of the top left kink in appendix~\ref{app:corner}, where we perform an analytic bootstrap.

\begin{figure}[t]
	\centering
	\includegraphics[scale=0.9]{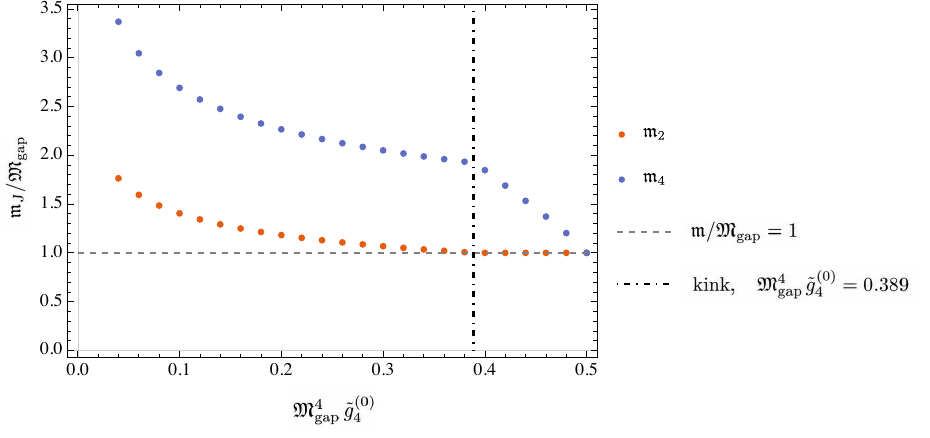}
	\caption{Masses of the $J=2$ and $J=4$ resonances as a function of $\tilde g_4^{(0)}$ along the left boundary of figure~\ref{fig:LWC_intro}. At the derivative kink, the $J=2$ resonance reaches the gap, $\mathfrak m_2=\mgap$, and stays at the gap along region IV. The slope of the $J=4$ resonance mass changes abruptly at the derivative kink.}
	\label{fig:m2m4vsg4weak}
\end{figure}

Let us now connect our results with \cite{Berman:2024eid}. In \cite{Berman:2024eid} the authors studied the amplitudes in region IV assuming that there is a $J=2$ pole at the mass gap $\mathfrak{m}_2 = \mgap$. Denoting the position of the next singularity (due to a pole or a branch cut) by $\mathfrak m^2$, they assumed that $\mathfrak m^2\geq\mu_c\mgap^2$. They conjectured that region IV is spanned by an amplitude that maximises the $J=2$ residue at fixed $\mu_c$. Our results support this conjecture. In figure \ref{fig:m2m4vsg4weak} we plot the masses of $J=2$ and $J=4$ resonances extracted in regions III and IV. These are the lightest resonances. The $J=2$ mass starts saturating the mass gap exactly at the derivative kink position. In region IV the mass of the $J=4$ resonance stays between $\mathfrak{m}_4/\mgap\in [1,\,1.93]$. In region IV we can then identify $\mu_c$ with $\mathfrak{m}_4^2/\mgap^2$, namely $\mu_c=\mathfrak m_4^2/\mgap^2$. Thus, we find $\mu_c \in [1,\, 3.71]$, where the value $\mu_c=1$ describes the amplitude at the top left kink and the value $\mu_c \approx 3.71$ describes the amplitude at the derivative kink.

\paragraph{Mass gap (in)dependence}
We conclude this section by stressing that all the amplitudes written above are invariant under the rescaling $M \to \lambda M$ as long as we let $\mgap$ also transform. Things change, however, if we set $\mgap$ to some finite value, for example to $\mgap=1$. In this case the amplitudes need not remain invariant under the rescaling $M \to \lambda M$. Indeed, as we see from equation \eqref{eq:amplitudes_region_II}, amplitudes in regions II and IV depend explicitly on $\mgap$. Fixing its value breaks the rescaling symmetry. Interestingly, the amplitudes in regions I and III do not depend explicitly on $\mgap$ at all, only on $\tilde g_3^{(0)}\mathfrak s$. Only the range of these regions depends on $\mgap$. Thus, setting $\mgap=1$ does not affect these amplitudes. They remain completely invariant under the rescaling $M\to \lambda M$ even when we set $\mgap=1$.

\section{Non-perturbative S-matrix bootstrap}
\label{sec:S-matrix_bootstrap}

\begin{figure}[tbhp]
	\centering
	\includegraphics[width=0.6\textwidth]{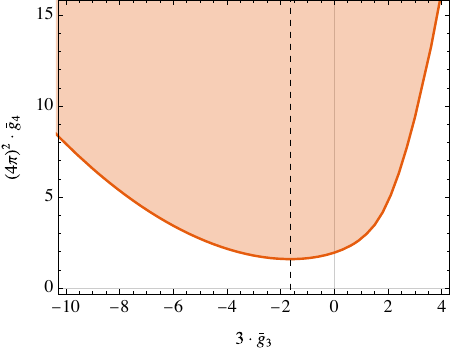}
	\caption{Numerical bound on the \((\bar g_3,\bar g_4)\) plane obtained by solving the $S$-matrix bootstrap problem. The allowed region is shaded in orange.}
	\label{fig:intro_bound}
\end{figure}

In \cite{Acanfora:2023axz} the authors constructed non-perturbative bounds on the space of \((\bar g_3,\bar g_4)\) observables. The result is given in figure \ref{fig:intro_bound}. The allowed region of parameters is shaded in orange. The boundary of the allowed region is given by dark colours. From this boundary we can also extract the asymptotic behaviour\footnote{The error combines two contributions: the model error in the $|\bar g_3| \to \infty$ limit and the error from the $n_\text{max} \to \infty$ extrapolation. Since we do not have the data to extract the latter directly at every point, we estimate it from the $n_\text{max} \to \infty$ extrapolation error of $\min \bar g_4$ obtained in \cite{Acanfora:2023axz}.}
\begin{equation}
	\label{eq:intro_boundary_asymptocis}
	|\bar g_3|\gg 1:\qquad
	\begin{aligned}
		\text{left side:}\qquad &\bar g_3 = -(15.3 \pm 0.4)\sqrt{\bar g_4},\\
		\text{right side:}\qquad &\bar g_3 = +(4.2\pm 0.2)\sqrt{\bar g_4}.
	\end{aligned}
\end{equation}

\subsection{Comparing bounds from the two bootstraps}
\label{sec:comparing_the_bounds}

The leading weakly coupled $S$-matrix bootstrap problem is a special limit of the non-perturbative $S$-matrix bootstrap problem. This means that the bound of figure \ref{fig:LWC_intro} obtained using the leading weakly coupled $S$-matrix bootstrap problem should be within the bound of figure \ref{fig:intro_bound} obtained using the non-perturbative $S$-matrix bootstrap. In this subsection we will show that this is indeed the case. 

The two bounds are expressed in different observables. For a fixed value of $\mgap$, the bound in figure \ref{fig:LWC_intro} constrains $(\tilde g_3^{(0)},\tilde g_4^{(0)})$, whereas the bound in figure \ref{fig:intro_bound} constrains $(\bar g_3,\bar g_4)$. We first express the latter bound in variables suitable for this comparison.

\begin{figure}[t]
	\centering
	\includegraphics[scale=1.27]{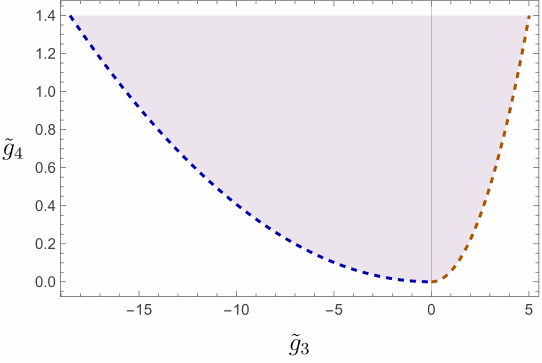}
	\caption{The projective bound on the $(\tilde g_3,\tilde g_4)$ observables of the full amplitude. The region allowed by \eqref{eq:projective_bound} is shaded in purple. The dashed boundaries are given by \eqref{eq:boundary_asymptocis_tilded_intro}.}
	\label{fig:bound_tilded_observables}
	
	\vspace{15mm}
	
	\centering
	\includegraphics[scale=0.7]{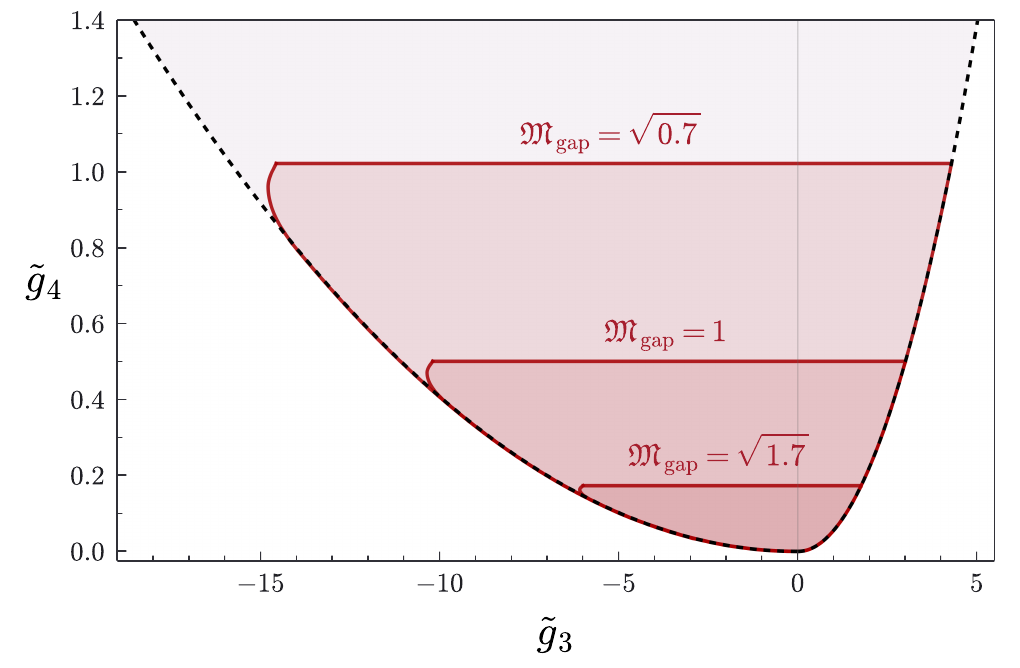}
	\caption{Comparison of the non-perturbative projective bound in figure \ref{fig:bound_tilded_observables} (purple region, dashed boundary) with the leading weakly coupled bounds for three values of $\mgap$ (red regions). The axes denote $(\tilde g_3,\tilde g_4)$ for the non-perturbative problem and $(\tilde g_3^{(0)},\tilde g_4^{(0)})$ for the leading weakly coupled problem.}
	\label{fig:LWC_comparison_intro}
\end{figure}

The non-perturbative $S$-matrix bootstrap does not provide separate bounds on the magnitudes of $\tilde g_3$ and $\tilde g_4$, since they involve the external reference scale $M$. However, by \eqref{eq:equality_ratios}, the ratio $\tilde g_3/\sqrt{\tilde g_4}$ is independent of $M$. Throughout the allowed region in figure \ref{fig:intro_bound}, this ratio obeys the projective bound
\begin{equation}
	\label{eq:projective_bound}
	-15.3\lessapprox \left( \frac{\bar g_3}{\sqrt{\bar g_4}} = \frac{\tilde g_3}{\sqrt{\tilde g_4}} \right) \lessapprox 4.2.
\end{equation}
The limiting values are approached in the asymptotic regimes \eqref{eq:intro_boundary_asymptocis}. The corresponding projective boundaries in tilded variables are
\begin{equation}
	\label{eq:boundary_asymptocis_tilded_intro}
	\begin{aligned}
		{\color{blue}\text{left projective boundary:}}\qquad &\tilde g_3 = -15.3\sqrt{\tilde g_4},\\
		{\color{purple}\text{right projective boundary:}}\qquad &\tilde g_3 = +4.2\sqrt{\tilde g_4}\,.
	\end{aligned}
\end{equation}
We present the bound \eqref{eq:projective_bound} in figure \ref{fig:bound_tilded_observables}. The region allowed by the projective inequality is shaded in purple, and the dashed boundaries are given by \eqref{eq:boundary_asymptocis_tilded_intro}.

Under the rescaling $M\to\lambda M$, points on either parabolic boundary move along that same boundary. Interior points also move, but remain inside the allowed region. Thus, the region and its boundaries are invariant as sets, although individual points are not.

Now consider a one-parameter family of amplitudes with observables $\tilde g_n(\alpha)$. These observables must satisfy the projective bound for every nonzero $\alpha$. The same is therefore true of their finite limits $\tilde g_n^{(0)}=\lim_{\alpha\to0}\tilde g_n(\alpha)$. This allows us to compare the leading weakly coupled bound with the non-perturbative projective bound in a common coordinate plane.

Figure \ref{fig:LWC_comparison_intro} superimposes the bound of figure \ref{fig:bound_tilded_observables} and the bound of figure \ref{fig:LWC_intro} for three values of $\mgap= \left\{\sqrt{1.7},\,1,\,\sqrt{0.7}\right\}$, using the same reference scale $M$. Within numerical uncertainty, each leading weakly coupled region lies inside the non-perturbative projective region.

An interesting feature is that the boundaries agree over extended portions of regions I and III. On the right, they agree up to the right kink; on the left, they agree up to the derivative kink. This agreement is not implied by containment argument alone.

As $\mgap\to0^+$ at fixed $M$, the leading weakly coupled bound becomes weaker and approaches the non-perturbative projective bound within numerical uncertainty. The weakening is expected: imposing a positive lower gap adds a restriction to the bootstrap problem, and taking $\mgap\to0^+$ removes it. The agreement of the limiting bounds is an additional numerical result.

\subsection{Boundary amplitudes as one-parameter families} 
\label{sec:boundary_amplitudes_NPB}

The allowed region of figure \ref{fig:intro_bound} contains models compatible with the axioms of our paper. In particular, it could contain various one-parameter or multi-parameter families of amplitudes coming from UV complete QFTs. 

In this paper we will carefully study the boundary of the allowed region in figure \ref{fig:intro_bound}. The $S$-matrix bootstrap method that we are using allows to extract numerically the amplitudes saturating this boundary. 
In order to proceed let us manually split the boundary of figure \ref{fig:intro_bound} into two parts: 
\begin{align}
	\text{right boundary:}\qquad &\bar g_3 \geq 0,\\
	\text{left boundary:}\qquad &\bar g_3 \leq 0.
\end{align}
In what follows we will discuss separately these boundaries and amplitudes saturating them.

\subsubsection{Right boundary}
\label{sec:right_boundary}

We use the parameter $\alpha$ to describe the position on the right boundary of figure \ref{fig:intro_bound}. The values of the barred observables then become functions of this parameter
\begin{equation}
\label{eq:observables}
\bar g_n = \bar g_n(\alpha).
\end{equation}
Here $0<\alpha\leq 1$, with $\alpha=0$ understood as a limit. We choose the following boundary conditions
\begin{equation}
	\bar g_3(\alpha=1) = 0,\qquad
	\bar g_4(\alpha=1) \approx 0.012,\qquad
	\bar g_3(\alpha=0) = +\infty.
\end{equation}
In order to obey the asymptotic behaviour \eqref{eq:intro_boundary_asymptocis} we have to require
\begin{equation}
	\label{eq:limit_right}
	\lim_{\alpha \to 0} \frac{\bar g_3(\alpha)}{\sqrt{\bar g_4(\alpha)}} \approx +4.2
\end{equation}
The following fit describes the right boundary rather well
\begin{equation}
	\begin{aligned}
		\bar g_3(\alpha)&=\frac{1-\alpha}{\sqrt{\alpha}},\\
		\bar g_4(\alpha)&\approx
		\frac{\bar g_3(\alpha)^2}{4.17^2}
		+\frac{0.01236+0.0045\,\bar g_3(\alpha)}
		{1+7.5\,\bar g_3(\alpha)^3}.
	\end{aligned}
\end{equation}

The amplitudes on the right boundary form a one-parameter family
\begin{equation}
	\label{eq:one-parameter_family_right}
	T_\text{right}(s,t,u;\alpha).
\end{equation}
This family of amplitudes is described by the family of observables \eqref{eq:observables}. We can expand these observables around $\alpha=0$. Combining this expansion with the condition \eqref{eq:limit_right} and using conventions of section \ref{sec:one_parameter_family}, we can write
\begin{equation}
	\label{eq:limit_right_rewritten}
	\lim_{\alpha \to 0} \frac{\bar g_3(\alpha)}{\sqrt{\bar g_4(\alpha)}} =
	 \frac{\bar g_3^{(0)}}{\sqrt{\bar g_4^{(0)}}} =
	 \frac{\tilde g_3^{(0)}}{\sqrt{\tilde g_4^{(0)}}} \approx +4.2.
\end{equation}
Thus, at the level of $\bar g_3(\alpha)$ and $\bar g_4(\alpha)$ observables, the $\alpha \to 0$ limit corresponds to the weak coupling expansion in the conventions of section \ref{sec:one_parameter_family}. This strongly suggests that this property also holds at level of the entire amplitude. In other words
\begin{equation}
	\label{eq:leading_right}
	T^{(0)}_\text{right}(s,t,u) \equiv \lim_{\alpha \to 0} \alpha^{-1} T_\text{right}(s,t,u;\alpha),
\end{equation}
where the left-hand side obeys all the properties of the leading weakly coupled amplitude discussed in section \ref{eq:leading_weakly_coupled_amplitude}. 

The leading weakly coupled amplitude \eqref{eq:leading_right} is described by the ratio of observables \eqref{eq:limit_right_rewritten}. This ratio agrees with the one of region I of figure \ref{fig:LWC_intro}. Recall that this region is described by \eqref{eq:region_I_boundary}. As a result we expect the following to hold
\begin{equation}
	\label{eq:equality_right_I}
	\boxed{
	T^{(0)}_\text{right}(s,t,u) = T^{(0)}_I(s,t,u),
}
\end{equation}
where the amplitude in region I of figure \ref{fig:LWC_intro} was given by equation \eqref{eq:amplitudes_region_I}.
In what follows we will verify the relation \eqref{eq:equality_right_I} numerically.

Let us consider now the following object
\begin{equation}
	\label{eq:object_right}
	\rho_\text{right}(s;\alpha)\equiv \frac{\bar g_3(\alpha)\Im T_\text{right}(s,0,-s;\alpha)}{s\sqrt{g_2(\alpha)}}.
\end{equation}
We can take the $\alpha\to 0$ limit of this object. Expanding $g_2(\alpha)$ and $\bar g_3(\alpha)$ around $\alpha=0$ by using the results of section \ref{sec:one_parameter_family} we can write
\begin{equation}
	\lim_{\alpha\to 0}\rho_\text{right}(s;\alpha) = g_3^{(0)} \left(g_2^{(0)}\right)^{-2} \lim_{\alpha\to 0} \frac{\Im T_\text{right}(s,0,-s;\alpha)}{\alpha\, s}.
\end{equation}
Using now \eqref{eq:leading_right} and \eqref{eq:equality_right_I} we get then
\begin{equation}
	\label{eq:beahviour_right}
	\begin{aligned}
		\lim_{\alpha\to 0}\rho_\text{right}(s;\alpha)
		&= g_3^{(0)} \left(g_2^{(0)}\right)^{-2} \frac{\Im T_I^{(0)}(s,0,-s)}{s}\\
		&= M^{-2}g_3^{(0)} \left(g_2^{(0)}\right)^{-2} \frac{3\pi\,\delta\big(\tilde g_3^{(0)}\mathfrak s-3\big)}{\mathfrak s}\\
		&= \pi M^{-4}\left(\tilde g_3^{(0)}\right)^2 \left(g_2^{(0)}\right)^{-1} \delta\big(\tilde g_3^{(0)}\mathfrak s-3\big)\\
		&= 9\pi\,\delta\big(\tilde g_3^{(0)}\mathfrak s-3\big).
	\end{aligned}
\end{equation}
Here in the second line we have used $s=M^2\mathfrak s$ and equations \eqref{eq:partial_amplitude_inverted} and \eqref{eq:amplitude_region_I_imaginary_part}. In the third equality we have used $\mathfrak s=3/\tilde g_3^{(0)}$ on the support of the delta and the definition of the $\tilde g_3^{(0)}$. The last equality follows from equation \eqref{eq:coefficients_region_I}.

\begin{figure}
	\centering
	\includegraphics[width=1\linewidth]{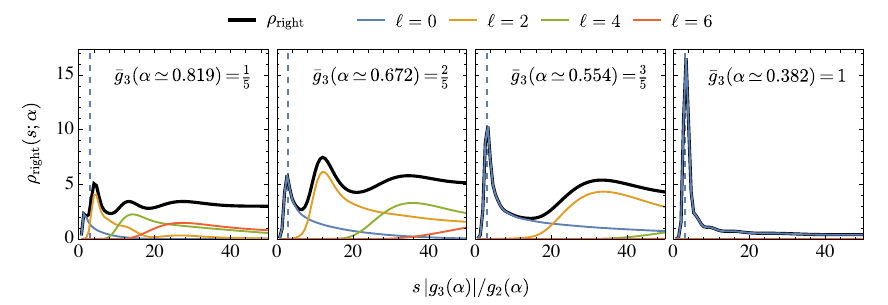}
	\caption{We plot the object $\rho_\text{right}(s;\alpha)$ defined in \eqref{eq:object_right} as a function of $\bar s \bar g_3 = s g_3/g_2$ for several values of $\bar g_3(\alpha)$. The black line depicts $\rho_\text{right}$ and the coloured lines depict its partial amplitude contributions with angular momenta $\ell =0,2,4,\ldots$. Four different plots correspond to four different values $\bar g_3=\tfrac15,\tfrac25,\tfrac35,1$. The vertical blue dashed line corresponds to the position of the Dirac delta describing the amplitude in region I according to equation \eqref{eq:amplitude_region_I_imaginary_part}.}
	\label{fig:ImT_row_pos}
\end{figure}

We plot the object \eqref{eq:object_right} in figure \ref{fig:ImT_row_pos} for various values of $\bar g_3(\alpha)$, the result is depicted by the solid black line. We can also write this object as a sum of partial amplitudes according to \eqref{eq:partial_amplitude_inverted}. We indicate the contribution of these partial amplitudes at a given angular momentum $\ell=0,2,4,\ldots$ by different colours. In particular, the blue colour denotes the contribution of the scalar partial amplitude. We can see from the plot that as we increase the value of $\bar g_3(\alpha)$, or equivalently as we decrease the value of $\alpha$, the object \eqref{eq:object_right} becomes a narrow spike, which consists mostly of the scalar partial amplitude. The position of this spike tends to $\mathfrak{s}=3/\tilde g_3^{(0)}$ as $\alpha \to 0$. This exactly reproduces the behaviour of \eqref{eq:beahviour_right}, thus further numerically validating the relation \eqref{eq:equality_right_I}.

\subsubsection{Left boundary}
\label{sec:left_boundary}
Let us now discuss the left boundary of figure \ref{fig:intro_bound}. We treat it exactly in the same way as the right boundary discussed in the previous subsection. Instead of $\alpha$, in order to describe the left boundary let use the parameter $0<\beta\leq1$, where $\bar g_3(\beta=1)=0$ and $\bar g_3(\beta=0)=-\infty$.
In order to obey the asymptotic behaviour \eqref{eq:intro_boundary_asymptocis} we have to require
\begin{equation}
	\label{eq:limit_left}
	\lim_{\beta \to 0} \frac{\bar g_3(\beta)}{\sqrt{\bar g_4(\beta)}} \approx -15.3
\end{equation}
The following fit describes the left boundary rather well
\begin{equation}
	\label{eq:left_boundary_fit}
	\begin{cases}
		\bar g_3(\beta) \simeq -2.32 \times\frac{1-\beta}{\sqrt\beta \, (1+0.51\beta )},\\
		\bar g_4(\beta) \simeq \dfrac{\bar g_3(\beta)^2}{15.3^2} +0.0123\, \beta.
	\end{cases}
\end{equation}

The amplitudes on the left boundary form a one-parameter family
\begin{equation}
	\label{eq:one-parameter_family_left}
	T_\text{left}(s,t,u;\beta).
\end{equation}
As in the previous section we expect that the amplitude
\begin{equation}
	\label{eq:leading_left}
	T^{(0)}_\text{left}(s,t,u) \equiv \lim_{\beta \to 0} \beta^{-1} T_\text{left}(s,t,u;\beta)
\end{equation}
obeys all the properties of the leading weakly coupled amplitude as defined in section \ref{eq:leading_weakly_coupled_amplitude}. This is motivated by the  fact that when we expand the observables $g_n(\beta)$ and take into account the asymptotic behaviour \eqref{eq:limit_left} we get
\begin{equation}
	\lim_{\beta \to 0} \frac{\bar g_3(\beta)}{\sqrt{\bar g_4(\beta)}} =
	\frac{\bar g_3^{(0)}}{\sqrt{\bar g_4^{(0)}}} =
	\frac{\tilde g_3^{(0)}}{\sqrt{\tilde g_4^{(0)}}} \approx -15.3
\end{equation}
This asymptotics gives precisely region III of the boundary of figure \ref{fig:LWC_intro} in section \ref{sec:leading_weakly_coupled_S-matrix_bootstrap}. This boundary is saturated by the weakly coupled amplitudes \eqref{eq:amplitudes_region_III}. Thus, we expect that
\begin{equation}
	\label{eq:equality_left_III}
	\boxed{
		T^{(0)}_\text{left}(s,t,u) = T^{(0)}_{III}(s,t,u)\,.
	}
\end{equation}
In what follows we will verify the relation \eqref{eq:equality_left_III} numerically.

Let us consider now the following object
\begin{equation}
	\label{eq:object_left}
	\rho_\text{left}(s;\beta)\equiv \frac{|\bar g_3(\beta)|\Im T_\text{left}(s,0,-s;\beta)}{s\sqrt{g_2(\beta)}}.
\end{equation}
We can take the $\beta \to 0$ limit. Using \eqref{eq:leading_left}, \eqref{eq:equality_left_III} and repeating the same steps as in the previous subsection we obtain 
\begin{equation}
	\label{eq:beahviour_left}
	\begin{aligned}
		\lim_{\beta\to 0}\rho_\text{left}(s;\beta)
		&= |g_3^{(0)}| \left(g_2^{(0)}\right)^{-2} \frac{\Im T_{III}^{(0)}(s,0,-s)}{s}\\
		&= C
		\sum_{J=2,4,\ldots}\frac{c_J}{a_J}\,\delta\big(|\tilde g_3^{(0)}|\mathfrak s-a_J\big)+\rho_\text{rest}(s),
	\end{aligned}
\end{equation}
where in the second equality we have used \eqref{eq:partial_amplitude_inverted} and \eqref{eq:amplitude_region_III_imaginary_part}. Here the coefficient $C$ is defined as
\begin{equation}
	C\equiv  \pi M^{-4}\left(\tilde g_3^{(0)}\right)^2 \left(g_2^{(0)}\right)^{-1} = \pi \left(\bar g_3^{(0)}\right)^2 \approx (-2.32)^2\pi.
\end{equation}
Here in the last equality in order to read the value of $\bar g_3^{(0)}$ we have used our fit \eqref{eq:left_boundary_fit} evaluated at $\beta\to 0$.

In summary, from equation \eqref{eq:beahviour_left} we see that the consequence of \eqref{eq:equality_left_III} is that in the $\beta\to 0$ limit the object \eqref{eq:object_left} is given by a sum of Dirac deltas and some additional contribution $\rho_\text{rest}(s)$.

\begin{figure}
	\centering
	\includegraphics[width=1\linewidth]{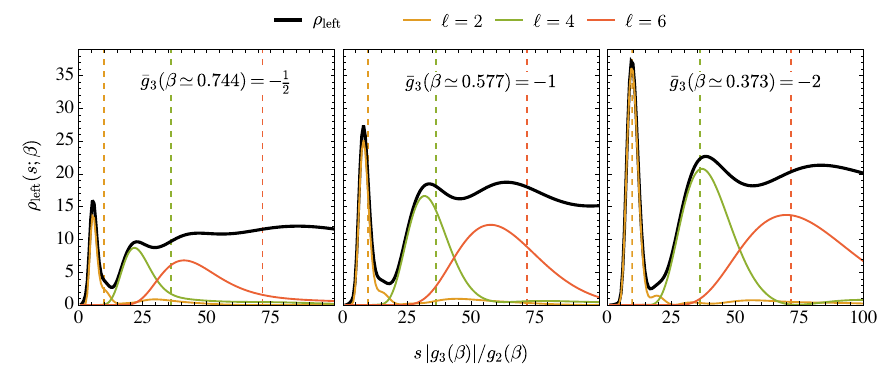}
	\caption{This is the analogue of figure \ref{fig:ImT_row_pos} for the amplitudes on the left boundary. We plot the object $\rho_\text{left}(s;\beta)$ defined in \eqref{eq:object_left} as a function of $\bar s \bar g_3 = s g_3/g_2$ for several values of $\bar g_3(\beta)$. The black line depicts $\rho_\text{left}$ and the coloured lines depict its partial amplitude contributions with angular momenta $\ell =0,2,4,\ldots$. Three different plots correspond to three different values $\bar g_3=-\tfrac12,-1,-2$. The vertical dashed lines corresponds to the position of the Dirac deltas describing the amplitude in region III according to equation \eqref{eq:amplitude_region_III_imaginary_part}.}
	\label{fig:ImT_row_neg}
\end{figure}

Figure~\ref{fig:ImT_row_neg} shows the object \eqref{eq:object_left} as a function of $\bar s \bar g_3$ for different points on the left boundary described by $\bar g_3(\beta)$. The black solid line depicts the object  \eqref{eq:object_left}  itself, whereas the coloured lines depict its partial amplitude contributions. Partial amplitudes with a given angular momentum contribute as localised peaks. The vertical dashed lines correspond to the supports of the Dirac deltas in equation \eqref{eq:beahviour_left}. As we decrease the value of $\beta$ the localised peaks center around the dashed lines in agreement with the prediction \eqref{eq:beahviour_left}. One can assign the effects of $\rho_\text{rest}(s)$ to the barely visible wiggles of the localised peaks.

\subsection{Regge trajectories on the left boundary}
\label{sec:summary_first_set_results}

Let us study further the amplitudes saturating the left boundary. The numerical data for these amplitudes are available in \cite{acanfora_2023_8422615}.

The amplitudes extracted from the left boundary contain zeros in the associated partial amplitudes. In appendix \ref{sec:resonances} we provide a pedagogical discussion of zeros and resonances. We show that under some assumptions zeros are in one to one correspondence with resonances.
In this appendix we also briefly review how resonances, and hence also zeros, organise themselves into Regge trajectories. In what follows we will construct Regge trajectories of zeros for the amplitudes on the left boundary discussed in the previous subsection.

Let us begin by discussing our notation.
We denote the positions of zeros by $s_{\text{zero},J}$. Zeros have an angular momentum label $J=0,2,4,\ldots$ which specifies in which partial amplitude they appear.  For the amplitudes saturating the left boundary zeros also depend on the position on the left boundary, namely
\begin{equation}
	s_{\text{zero},J}=s_{\text{zero},J}\left(\bar g_3\right).
\end{equation}
Also recall the definition of the barred Mandelstam variables $\bar s \equiv \sqrt{g_2} s$. Using this notation we also define the barred zero as
\begin{equation}
	\bar s_{\text{zero},J}\left(\bar g_3\right) \equiv \sqrt{g_2}\; s_{\text{zero},J} \left(\bar g_3\right).
\end{equation}
In practice we will deal only with real parts of zeros, namely $\Re[\bar s_{\text{zero},J}\left(\bar g_3\right)]$.

\begin{figure}
	\centering
	\includegraphics[width=0.87\linewidth,
	trim=0 1mm 0 0,
	clip]{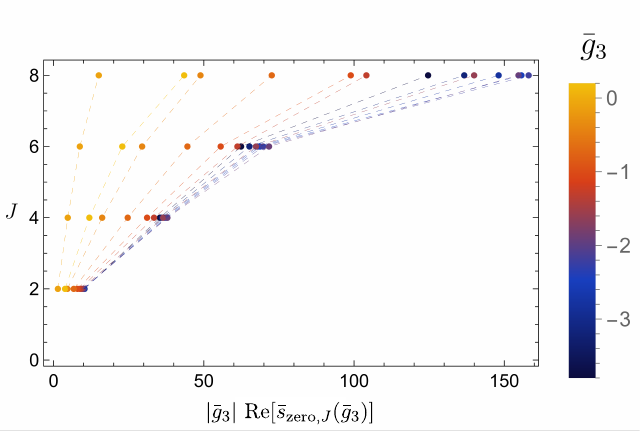}
	\caption{Leading Regge trajectories of the left amplitudes. Different colours correspond to different points on the left boundary of figure \ref{fig:intro_bound}.}
	\label{fig:leading_Regge_generic_problem}
	
	\vspace{10mm}
	
	\centering
	\includegraphics[width=0.87\linewidth,
	trim=0 1mm 0 0,
	clip]{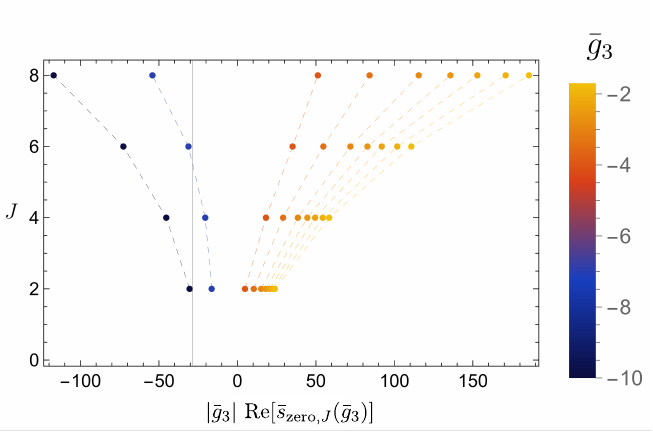}
	\caption{Subleading Regge trajectories of the left amplitudes. Different colours correspond to different points on the left boundary of figure \ref{fig:intro_bound}. }
	\label{fig:subleading_Regge_generic_problem}
\end{figure}

For a given angular momentum we usually find several zeros. We then organise the real parts of zeros into Regge trajectories. We plot the first two Regge trajectories, against the invariant energy $|\bar g_3|\Re\bar s$ of \eqref{eq:invariant_combination}, in figures \ref{fig:leading_Regge_generic_problem} and \ref{fig:subleading_Regge_generic_problem}. Let us now discuss them one at a time.

The first or the leading Regge trajectory is depicted in figure \ref{fig:leading_Regge_generic_problem}. Different colours correspond to different values of $\bar g_3$ on the boundary. We observe that as $|\bar g_3|$ increases the trajectories accumulate (converge to a single curve).

The second or the sub-leading Regge trajectory is depicted in figure~\ref{fig:subleading_Regge_generic_problem}\footnote{The ranges of $\bar g_3$ covered by figures~\ref{fig:leading_Regge_generic_problem} and~\ref{fig:subleading_Regge_generic_problem} differ only to keep the plots legible.}. Different colours correspond to different values of $\bar g_3$ on the boundary.  As we move along the boundary towards $\bar g_3\to-\infty$, we observe that the positions of the zeros move to negative values of $\Re(\bar s|\bar g_3|)$. Moreover, in the limit $\bar g_3 \to -\infty$ they all move to negative infinity and thus decouple. 
We conclude that, at fixed $|\bar g_3|\bar s$, in the limit $\bar g_3 \to -\infty$ on the boundary the amplitude has a single Regge trajectory.

\begin{figure}
	\centering
	\includegraphics[width=1\linewidth]{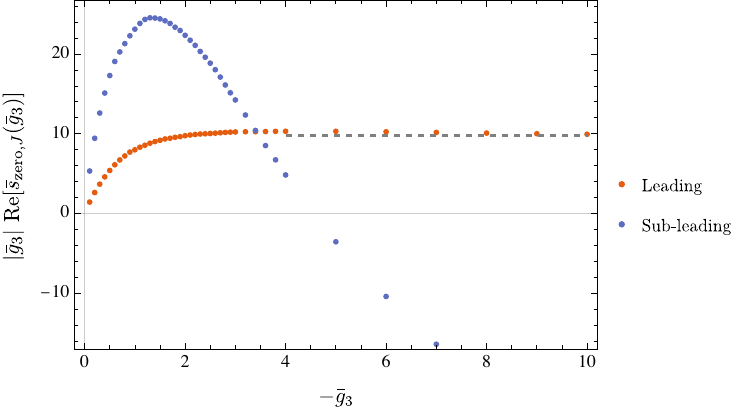}
	\caption{Real part of the zero position of the spin-2 resonance on the leading and subleading trajectories as we move toward weak coupling, $\bar g_3\to -\infty$.}
	\label{fig:m2_Leading_SubLeading_vs_g3}
\end{figure}

To emphasize the above point let us focus on the $J=2$ angular momentum and see how the first and second zero in the corresponding partial amplitude move when we move along the boundary. The result is depicted in figure \ref{fig:m2_Leading_SubLeading_vs_g3}. We see that the first zero converges to a finite position, while the second zero moves to infinity as $\bar g_3 \to -\infty$. Recall that $\bar g_3\sim \beta^{-1/2}$. Assuming linear behaviour of the blue curve at large values of $-\bar g_3$ from figure \ref{fig:m2_Leading_SubLeading_vs_g3} we conclude that
\begin{equation}
\label{eq:behaviour_zeros}
	\begin{aligned}
		\text{leading trajectory:}\qquad         &\Re \bar s_{\text{zero},J=2} \sim \beta^{+1/2},\\
		\text{sub-leading trajectory:}\qquad &\Re \bar s_{\text{zero},J=2} \sim \beta^{0}.
	\end{aligned}
\end{equation}
The same discussion holds for any other $J\geq4$. 

Recall now our expectation that the leading weakly coupled amplitude on the left boundary is the same as the leading weakly coupled amplitude in region III defined in section \ref{sec:leading_weakly_coupled_S-matrix_bootstrap}. We summarised this expectation in equation \eqref{eq:equality_left_III}. Let us now confirm this.

\begin{figure}
	\centering
	\includegraphics[width=0.8\linewidth]{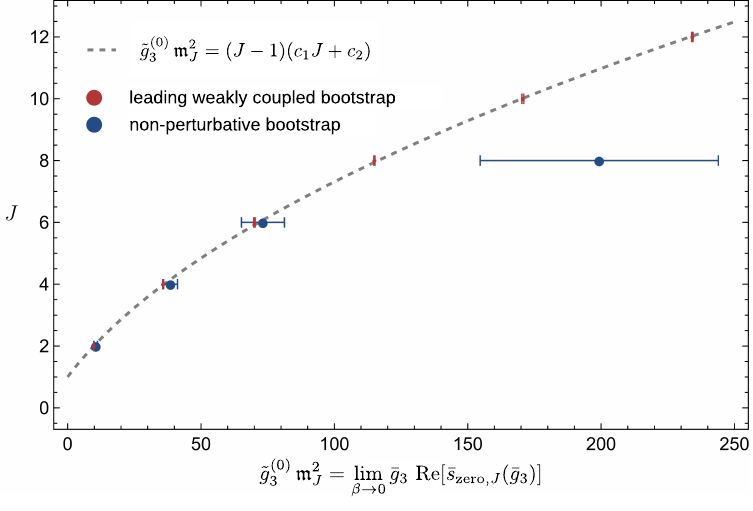}
	\caption{An overlap of two Regge trajectories. The Regge trajectory depicted by red dots describes the amplitude in region III of the leading weakly coupled $S$-matrix bootstrap problem. It was presented in figure \ref{fig:leading_weakly_coupled_regge_trajectory}. The Regge trajectory depicted by blue dots is the leading Regge trajectory of zeros describing the amplitude on the left boundary of figure \ref{fig:intro_bound} in the limit $\bar g_3 \to -\infty$. This trajectory was presented in figure \ref{fig:leading_Regge_generic_problem}. }
	\label{fig:Regge_together_intro}
\end{figure}

In appendix \ref{sec:resonances} we explain how zeros in a generic one-parameter family of amplitudes $T(s,t,u;\beta)$ discussed in section \ref{sec:one_parameter_family} become poles of the leading weakly coupled amplitude $T^{(0)}(s,t,u)\equiv\lim_{\beta \to 0} \beta^{-1}T(s,t,u;\beta)$ discussed in subsection \ref{eq:leading_weakly_coupled_amplitude}. Thus, if the relation \eqref{eq:equality_left_III} holds, we expect that the zeros from the leading Regge trajectory in the limit $\bar g_3 \to -\infty$, which corresponds to the $\beta\to 0$ limit, will be equal to the poles of the amplitude in region III given by equation \eqref{eq:amplitudes_region_III}. Taking into account that $g_2=g_2(\beta)$ and $g_3=g_3(\beta)$ on the left boundary, and using definitions of section \ref{sec:framework}, we can write the following equality
\begin{equation}
	\lim_{\beta \to 0}	\bar g_3 \Re[\bar s_{\text{zero},J}(\bar g_3)] = \tilde g_3^{(0)} \mathfrak{m}_J^2=-a_J\,,
\end{equation}
where $\mathfrak{m}_J$ are the positions of poles in the amplitude \eqref{eq:amplitudes_region_III}. This relation allows us to compare figures \ref{fig:leading_weakly_coupled_regge_trajectory} and \ref{fig:leading_Regge_generic_problem} directly. The result is given in figure \ref{fig:Regge_together_intro}. We observe a very good match.

It is natural to associate the resonances on the subleading trajectory with the contribution \(T_{\rm rest}(s,t,u)\) in \eqref{eq:amplitudes_region_III}, which is required to restore the \(s\leftrightarrow t\) crossing. At finite but small coupling $\beta$ we see clear evidence for these resonances, see again figure \ref{fig:subleading_Regge_generic_problem}. As \(\beta\) decreases, the real parts of the subleading zeros $\Re \bar s_{\text{zero},J}$ stay finite as shown in the second line of \eqref{eq:behaviour_zeros}. Their presence is important in the NPB for restoring crossing. These resonances move to infinity only in the invariant units $|\bar g_3|\bar s_{\text{zero},J=2}\sim\beta^{-{1/2}}$ as we can see from figure \ref{fig:m2_Leading_SubLeading_vs_g3}. This explains why the associated poles are not detectable from the spectrum extracted in the leading weakly coupled bootstrap which effectively works in the $|\bar g_3|\bar s_{\text{zero},J}$ units.

\section{Discussion}
\label{sec:discussion}

We have studied two bootstrap problems for a single massless shift-symmetric scalar: the non-perturbative problem, which imposes non-linear unitarity, and the leading weakly coupled problem, which imposes positivity of the imaginary part of the leading weakly coupled amplitude. We did not produce conceptually new bounds, instead we analysed bounds that already exist in the literature and studied amplitudes that saturate these bounds.

In the main part of the paper we remained agnostic about the particular numerical bootstrap method used for deriving the bounds. In practice however, the leading weakly coupled bootstrap was performed using the dual method of \cite{Caron-Huot:2020cmc}. The non-perturbative bootstrap was performed using the primal method of \cite{Paulos:2017fhb,Guerrieri:2020bto}. In the non-perturbative case we have used the numerical data  obtained by some of us in \cite{Acanfora:2023axz,acanfora_2023_8422615}. It would be interesting to reproduce this data by other available methods such as \cite{Guerrieri:2020kcs,Guerrieri:2021tak,He:2021eqn,He:2023lyy,Tourkine:2023xtu, deRham:2025vaq,Gumus:2026mhb, Rodina:2026eji}.\footnote{Some of these methods are only developed so far for theories with a mass gap and should first be generalized to massless particles.}

The leading weakly coupled bootstrap bound is given in figure \ref{fig:LWC_intro}. This bound was split into four regions: I, II, III and IV. We have carefully analysed each region, but most of our attention went into region III. In the future it would be interesting to investigate region IV in more detail. We know its physics around the derivative kink and around the top left kink (where an analytic bootstrap method is available), see appendix \ref{app:left_boundary}. Preliminary numerical investigations suggest that new states, beyond the leading Regge trajectory, might enter the extremal spectrum.

The appearance of a single Regge trajectory in amplitudes saturating leading weakly coupled bootstrap bounds is a common feature, see \cite{Albert:2023seb,Albert:2024yap,Berman:2024eid,Huang:2025icl}. However, an amplitude with finitely many trajectories is incompatible with crossing and polynomial boundedness \cite{Eckner:2024pqt,Eckner:2025kve}. This creates a puzzle in the leading weakly coupled case. In this work we shed light on this puzzle. Strongly coupled amplitudes usually have a zoo of trajectories \cite{Acanfora:2023axz,Correia:2025uvc,EliasMiro:2026utl}. In this paper we focused on a particular family of boundary amplitudes with multiple Regge trajectories. We follow this family from the region of strong coupling to the region of weak coupling. We observe that zeros of sub-leading Regge trajectories behave as $\bar s_\text{zero}\sim1$. In the invariant units $|\bar g_3|\bar s$, which are natural for the weakly coupled bootstrap, these zeros behave as $|\bar g_3|\bar s\sim\alpha^{-1/2}$ and, thus, completely decouple (move to infinity in the $s$-complex plane) in the $\alpha \to 0$ limit, see section \ref{sec:summary_first_set_results}. One could say that the leading weakly coupled amplitudes with a single Regge trajectory must be seen as limits of amplitudes with finite coupling.

In this paper we have focused on the leading weakly coupled $S$-matrix and on the non-perturbative $S$-matrix bootstrap. However, there exists another interesting direction in the literature, where one derives corrections to the leading weakly coupled bounds by taking into account loop effects computed in perturbation theory, see \cite{Bellazzini:2021oaj,Beadle:2024hqg,Peng:2025klv,Chang:2025cxc,Beadle:2025cdx}. In the language of section \ref{sec:framework} in these works one places bounds on the leading weakly coupled amplitude $T^{(0)}(s,t,u)$ in equation \eqref{eq:intro_amplitude_expansion} by assuming that $T^{(1)}(s,t,u)$ is fixed by a one-loop computation, that the value of the coupling $\alpha$ is taken small and fixed and that equation \eqref{eq:intro_amplitude_expansion} is truncated at $O(\alpha^3)$ order corresponding to two-loop effects. One should note, however, that truncations of this form generically lead to inconsistencies with non-linear unitarity, see appendix \ref{sec:unitarity_weakly_cpoupled_tail}. A way to resolve this tension was proposed in section 4 of \cite{Acanfora:2023axz}.

Massless particles generically come with infrared divergences. The scalars studied in this paper are protected from these IR divergences by the shift symmetry: their couplings are derivative, the amplitude vanishes in the soft limit, and the leading infrared effect is the universal logarithm of \eqref{eq:intro_universal_soft_expansion}. A similar statement holds for photons without light charged matter~\cite{Haring:2022sdp} and for massless pions \cite{Guerrieri:2020bto}. Gravity in $d=4$ is different: it brings genuine infrared divergences. Leading weakly coupled bootstrap for $d=4$ gravitons taking into account these IR divergences has been performed in \cite{Caron-Huot:2022ugt,Beadle:2025cdx,Chang:2025cxc}. Recently an infrared-safe definition of a weakly coupled amplitude was proposed in~\cite{Bellazzini:2025bay}. The non-perturbative bootstrap with gravity has so far been formulated only in higher dimensions~\cite{Guerrieri:2021ivu,Guerrieri:2022sod}, where infrared divergences are absent. Extending the non-perturbative bootstrap to four-dimensional gravitons remains a challenge, since there is no known infrared safe non-perturbative formulation of scattering.

In this paper we have observed that our $d=4$ non-perturbative boundary asymptotes to the leading weakly coupled boundary in certain limits, see section \ref{sec:comparing_the_bounds}. It would be interesting to understand if this behaviour extends to other dimensions. One could expect that our findings are special to $d=4$. Indeed, non-linear unitarity in $d$ dimensions reads as $2\Im T_\ell(s)\geq \rho_d(s)|T_\ell(s)|^2$, where the phase-space factor behaves as $\rho_d(s)\propto s^{(d-4)/2}$. In $d=4$, in accordance with equation \eqref{eq:partial_waves}, $\rho_{d=4}(s)=O(s^0)$. For a weakly coupled amplitude $T_\ell(s)\sim\alpha M^{4-d}$ with $\alpha\ll1$, the right-hand side of the unitarity relation is subleading in $\alpha$ at fixed nonzero $s$. However, for $d\neq4$ non-linear unitarity may become important around $s\sim M^2\alpha^{-2/(d-4)}$, where $\rho_d(s)\sim M^{d-4}\alpha^{-1}$. In $d<4$ this should not be an issue, since this potentially dangerous regime shrinks to the soft point $s=0$ as $\alpha\to0$, where the soft behaviour of the amplitudes compensates the growth of the phase-space factor. For $d>4$, however, the phase-space growth could prevent us from uniformly neglecting the right-hand side of the non-linear constraint at large values of $s$ as $\alpha\to0$.

A natural place to see whether the growth of $\rho_d(s)$ matters is $d=10$, where it would be interesting to know whether supergravity bounds obtained in \cite{Albert:2024yap} at $\alpha=0$ can be recovered as limits of boundaries constructed at finite coupling. This can be studied in the setup of~\cite{Guerrieri:2021ivu,Guerrieri:2022sod} and is currently under investigation by some of us~\cite{sugra10dalphaBeta}.

To the best of our knowledge, there are no examples of $d=3$ massless $S$-matrix bootstrap in the literature. In $d=3$ the natural target for the massless bootstrap would be scattering of branons on M2-branes of eleven-dimensional supergravity. It would be interesting to impose the low-energy EFT behaviour \cite{Beccaria:2025xry} and compare in detail the non-perturbative problem with the leading weakly coupled one.

The case of $d=2$ massless bootstrap has been discussed in great detail in the context of flux-tube $S$-matrices in \cite{Gaikwad:2023hof}. There, it is possible to show with greater numerical accuracy and analytic understanding the decoupling mechanism advocated in section~\ref{sec:summary_first_set_results}: extremal amplitudes in the weakly coupled regime contain a light axion particle, which can be described by a tree-level EFT, and a strongly coupled sector at the scale $\Lambda_{QCD}$ that explicitly restores crossing symmetry. 

The most interesting application in $d=4$ is perhaps the scattering of pions in the chiral limit, where $\alpha\equiv 2/N_c$. This situation has been studied independently at finite $N_c$ in \cite{Guerrieri:2020bto} and in the planar limit in \cite{Albert:2022oes,Fernandez:2022kzi,Li:2023qzs, Albert:2023seb}. In the planar limit, $\alpha\to 0$, there are two scale-independent regions parametrized respectively by the exchange of a scalar iso-singlet particle or an iso-vector spin-one particle (Skyrme model). It was observed in \cite{Guerrieri:2020bto} that two weakly coupled sectors appear asymptotically when studying the non-perturbative problem. Their spectrum contains respectively a whole iso-singlet or iso-vector Reggeon as in region III of figure \ref{fig:LWC_intro}.
It would be important to understand the origin of this mismatch: an isolated pole saturates the positivity bounds, whereas a full Regge trajectory saturates the nonperturbative bounds. We suspect that this mismatch is related to the logarithmic violations of the positivity bounds studied in \cite{Guerrieri:2020bto}, but we leave a detailed investigation to future work.

Finally, another missing link between the nonperturbative and leading-order weakly coupled bootstrap concerns the problem of coupling maximization. While the maximization of bound-state couplings is well established in the nonperturbative bootstrap \cite{Paulos:2017fhb,Guerrieri:2023qbg}, the same cannot be said of resonance couplings. As reviewed in appendix~\ref{sec:resonances}, resonance poles lie on the second Riemann sheet, making them difficult to access using the standard primal bootstrap approach. It would therefore be valuable to develop numerical strategies to address this problem. By contrast, in the leading-order weakly coupled bootstrap, the massless cut is absent and resonances become poles on the real axis (see appendix~\ref{sec:resonances}), allowing their couplings to be bounded. A particularly interesting application is the $f_2$ resonance: maximizing its residue yields a candidate amplitude for large-$N_c$ QCD \cite{Albert:2023seb}, and solving the same optimization problem nonperturbatively would locate this candidate within the broader space of nonperturbative amplitudes.

\section*{Acknowledgments}
We are grateful to Henriette Elvang, Gabriele Ferretti, Johan Henriksson, Alessandro Piazza, Francesco Riva, Marco Serone, Anna Tokareva, Roman Zwicky, for useful discussions.

AG and DK thank the Aspen Center for Physics for its hospitality during the workshop ``From First Principles to Future Colliders: Amplitudes, Bootstraps and Energy Correlators'', where part of this work was carried out. The Aspen Center for Physics is supported by National Science Foundation grant PHY-2210452.

Part of this work was carried out during the Bootstrap 2026 conference in London. We thank the host institutions for their hospitality.

SB is supported by a PhD studentship funded by the Royal Society through
grant URF/R1/241371. AG is supported by a Royal Society University Research Fellowship, URF/R1/241371. The research of KH is funded by the European Union (ERC, \raisebox{-2pt}{\includegraphics[height=0.9\baselineskip]{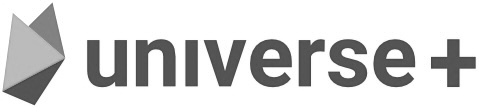}}, 101118787) and under the European Union’s Horizon 2020 research and innovation programme (grant agreement number 101115511). The work of DK is funded by the Swiss State Secretariat for Education, Research and Innovation (SERI) under contract number MB25.00001. The work of DK is also supported by the SNSF Ambizione grant PZ00P2\_193411.

During the preparation of this work, we used ChatGPT Pro and Claude Pro for scientific discussions, editorial assistance, and checks of equations. All AI-assisted content was critically reviewed and revised by the authors. The authors take full responsibility for the scientific content of this work.

\appendix

\section{Massive partial amplitudes and the massless limit}
\label{app:massless_limit}

In this appendix we show that the definition \eqref{eq:partial_waves} of the full partial amplitude, including the sign function $\varrho(s)$, is the massless limit of the standard definition for massive particles.

Let us consider the two-to-two scattering of a neutral scalar particle with mass $\mm$. We denote the interacting part of its scattering amplitude by $T(s,t,u)$, where $s+t+u=4\mm^2$, and we assume that it is hermitian analytic, $T(s,t,u)^* = T(s^*, t^*, u^*)$. The interacting part of the partial amplitude is defined exactly as in \eqref{eq:partial_amplitude_definition},
\begin{equation}
	\label{eq:partial_amplitude_massive}
	T_\ell(s) \equiv \frac{1}{32\pi} \int_{-1}^{+1} dx \,P_\ell(x)\, T(s,t(s,x),u(s,x)),
\end{equation}
where now
\begin{equation}
	\label{eq:tu_expressions_massive}
	t = -\frac{s-4\mm^2}{2}\,(1-x),\quad
	u = -\frac{s-4\mm^2}{2}\,(1+x),
\end{equation}
with $x\equiv \cos\theta$. Since the coefficients in \eqref{eq:tu_expressions_massive} are real, $T_\ell(s)$ is hermitian analytic, $\big( T_\ell(s)\big)^* =  T_\ell(s^*)$. It is analytic in the complex $s$-plane apart from the right-hand cut $s\geq4\mm^2$ and the left-hand cut $s\leq0$, which are now separated by the segment $0<s<4\mm^2$, where $T_\ell(s)$ is real.

The full partial amplitude is defined as
\begin{equation}
	\label{eq:partial_waves_massive}
	S_\ell(s) \equiv 1+i\,\rho(s)\, T_\ell(s),
	\qquad
	\rho(s)\equiv i\, \sqrt{\frac{4\mm^2}{s}-1},
\end{equation}
with the principal branch of the square root. The factor $\rho(s)$ is the two-particle phase space in $d=4$: on the upper edge of the right-hand cut it is positive, $\rho(s+i0)=\sqrt{1-4\mm^2/s}$ for $s>4\mm^2$, and unitarity reads $|S_\ell(s+i0)|\leq 1$ as in \eqref{eq:nonLinear_unitarity}. The branch cuts of $\rho(s)$ lie along $s\leq0$ and $s\geq4\mm^2$, on top of the cuts of $T_\ell(s)$, so that $S_\ell(s)$ has the same domain of analyticity as $T_\ell(s)$. Moreover, from the definition \eqref{eq:partial_waves_massive},
\begin{equation}
	\label{eq:rho_real_analyticity}
	\rho(s^*)=-\big(\rho(s)\big)^*.
\end{equation}
Combining \eqref{eq:rho_real_analyticity} with hermitian analyticity of $T_\ell(s)$, we immediately conclude that the full partial amplitude is hermitian analytic,
\begin{equation}
	\label{eq:S_real_analyticity_massive}
	\big(S_\ell(s)\big)^* = 1-i\big(\rho(s)\big)^*\big(T_\ell(s)\big)^* = 1+i\rho(s^*)\,T_\ell(s^*) = S_\ell(s^*).
\end{equation}
In particular, $S_\ell(s)$ is real on the segment $0<s<4\mm^2$, where $\rho(s)$ is purely imaginary. Hermitian analyticity and elastic unitarity are the only ingredients of the derivation of \eqref{eq:continuation} in appendix~\ref{sec:resonances}, which therefore applies verbatim to the massive case.

\paragraph{Massless limit.}
Let us now take $\mm\to0$ at fixed $s$ away from the real axis. The relations \eqref{eq:tu_expressions_massive} reduce to \eqref{eq:tu_expressions}, and \eqref{eq:partial_amplitude_massive} to \eqref{eq:partial_amplitude_definition}. The phase-space factor tends to
\begin{equation}
	\label{eq:rho_massless_limit}
	\lim_{\mm\to0}\rho(s\pm i0) = i\sqrt{-1\mp i0} = \pm1 ,
	\qquad \Im s\gtrless0 ,
\end{equation}
since $4\mm^2/s$ approaches zero from below (above) the real axis for $\Im s>0$ ($\Im s<0$). This is precisely the sign function $\varrho(s)$ of equation \eqref{eq:partial_waves} in the main text. We conclude that equation \eqref{eq:partial_waves_massive} reduces to equation \eqref{eq:partial_waves}. At the same time the two cuts of $\rho(s)$ and of $T_\ell(s)$ merge into the whole real axis, and the segment through which the two half-planes communicate shrinks to a point.

\paragraph{Alternative convention.}
Instead of $\rho(s)$ one could have used
\begin{equation}
	\label{eq:defintion_rho_alternatice}
	\rho'(s)\equiv \sqrt{1-\frac{4\mm^2}{s}},
\end{equation}
again with the principal branch of the square root; these are the definitions of \cite{Chen:2022nym} specialized to $d=4$. Since $\rho'(s)^2=\rho(s)^2$, the two factors coincide up to a sign: $\rho'(s)=\rho(s)$ for $\Im s>0$ and $\rho'(s)=-\rho(s)$ for $\Im s<0$, so that the two conventions agree on the physical region and in the whole upper half-plane. The factor $\rho'(s)$ is hermitian analytic, $\rho'(s^*)=\big(\rho'(s)\big)^*$, at the price of an unphysical cut along $0<s<4\mm^2$. As a consequence, the full partial amplitude $S'_\ell(s)\equiv1+i\rho'(s)T_\ell(s)$ is not hermitian analytic: one finds instead
\begin{equation}
	\big(S'_\ell(s)\big)^* = 2-S'_\ell(s^*).
\end{equation}

The two conventions describe the same amplitude and the same resonances. They are related by $S'_\ell(s)=S_\ell(s)$ for $\Im s>0$ and $S'_\ell(s)=2-S_\ell(s)$ for $\Im s<0$ on the first sheet. In the massless limit $\rho'(s)\to1$ in both half-planes, and using $\rho'(s)$ simply amounts to dropping the sign function in \eqref{eq:partial_waves}.

\section{Axioms for scattering of massless particles}
\label{sec:axioms}

In this appendix we introduce the main assumptions about the interacting part of the scattering amplitude and the associated partial amplitudes. (For a recent axiomatic discussion of scattering amplitudes see \cite{Hebbar:2026ktn}.) We will treat these assumptions as axioms. 
They are: crossing, analyticity, hermitian analyticity, unitarity and polynomial boundedness.
In the massive case they were recently reviewed in \cite{Correia:2020xtr}. Here we extend their discussion to the massless case. In addition, we will require that massless particles originate from a shift symmetric theory, as we discuss at the end of this appendix.

\paragraph{Crossing.}
For identical scalar particles, crossing states that the amplitude is invariant under any exchange of the Mandelstam variables,
\begin{equation}
	\label{eq:crossing_symmetry}
	T(s,t,u) = T(t,s,u) = T(u,t,s).
\end{equation}

\paragraph{Analyticity.}
We assume \emph{maximal analyticity}: the amplitude $T(s,t,u)$ is an analytic function of the Mandelstam variables everywhere except for the branch cuts corresponding to physical on-shell processes, located at real values of the Mandelstam invariants. The precise location of the cuts and their discontinuities will be derived from unitarity in appendix \ref{sec:analytic_structure}. Analyticity of this type is motivated by causality, and is expected to hold for the two-to-two scattering amplitude of the lightest particle in the spectrum. In the presence of a mass gap it can be partially derived within axiomatic quantum field theory, see \cite{Martin1969Scattering, Sommer:1970mr} for a review, while in general it remains an assumption.

\paragraph{Hermitian analyticity.}
We assume that the interacting part of the scattering amplitude obeys
\begin{equation}
	\label{eq:real_analyticity}
	\big(T(s,t,u)\big)^* = T(s^*,t^*,u^*).
\end{equation}
Following \cite{Eden:1966dnq} we refer to this property as hermitian analyticity and to the function $T(s,t,u)$ as hermitian analytic.\footnote{Another name used for this property is \emph{real analyticity}. We will refrain in this paper from using this name.}
In the presence of a mass gap, hermitian analyticity is derived by combining analyticity in the complex plane together with the fact that the amplitude is purely real on a segment of the real axis below the threshold. In the massless case such a segment is absent, and \eqref{eq:real_analyticity} is an independent assumption.

Since the relations \eqref{eq:tu_expressions} have real coefficients, the projection \eqref{eq:partial_amplitude_definition} preserves the property \eqref{eq:real_analyticity}: the interacting part of the partial amplitude is also hermitian analytic,
\begin{equation}
	\label{eq:real_analyticity_partial}
	\big(T_\ell(s)\big)^* = T_\ell(s^*).
\end{equation}
Since the sign function in \eqref{eq:partial_waves} obeys $\varrho(s^*)=-\varrho(s)$, it compensates the explicit factor of $i$, and the full partial amplitude is hermitian analytic as well,
\begin{equation}
	\label{eq:S_reflection}
	\big(S_\ell(s)\big)^* = S_\ell(s^*).
\end{equation}
In particular, the two edges of the cut are related by $S_\ell(s-i0)=\big(S_\ell(s+i0)\big)^*$ for $s\geq 0$. Had we omitted $\varrho(s)$, we would have found instead $\big(S_\ell(s)\big)^* = 2-S_\ell(s^*)$.

\paragraph{Unitarity.}
Unitarity is the statement that probability is conserved in the scattering process. For the two-to-two amplitude it is most conveniently formulated in terms of the partial amplitudes, since the two-particle states are labelled by the conserved quantum numbers: the centre-of-mass energy $\sqrt{s}$ and the angular momentum $\ell$. Unitarity requires
\begin{equation}
	\label{eq:nonLinear_unitarity}
	|S_\ell(s+i0)|\leq 1,
	\qquad s>0
	\quad\text{and}\quad
	\ell=0,2,4,\ldots\,.
\end{equation}
Using \eqref{eq:partial_waves}, this condition can be rewritten as
\begin{equation}
	\label{eq:non-linear_unitarity_v2}
	2\Im T_\ell(s+i0)\geq |T_\ell(s+i0)|^2.
\end{equation}
As we will see later, it is sometimes sufficient to impose the weaker condition of \emph{positivity} of the imaginary part,
\begin{equation}
	\label{eqdefinition_positivity}
	\Im T_\ell(s+i0) \geq 0,
	\qquad s>0
	\quad\text{and}\quad
	\ell=0,2,4,\ldots\,,
\end{equation}
which follows immediately from \eqref{eq:non-linear_unitarity_v2}.

\paragraph{Polynomial boundedness and the Froissart--Martin bound.}
We assume that the amplitude grows at most polynomially at high energies: there exists a finite large enough $n$ such that, at fixed $t\leq0$,
\begin{equation}
	\label{eq:polynomial_boundedness}
	\lim_{|s|\rightarrow \infty} s^{-n}\, T(s,t) = 0,
\end{equation}
where the limit is taken along any direction in the complex $s$-plane. Remarkably, in the presence of a mass gap one can show that by combining \eqref{eq:polynomial_boundedness} with the previous assumptions, the property \eqref{eq:polynomial_boundedness} holds already with $n=2$. This is the Froissart--Martin bound \cite{Froissart:1961ux,Jin:1964zza}. In this paper we assume that the value $n=2$ can be used in the massless case as well, see \cite{Haring:2022cyf} for a recent discussion. The value of $n$ determines the convergence properties of the dispersion relation in appendix~\ref{app:disp_relations}.

\paragraph{Shift symmetry.}
Scattering amplitudes of massless particles can suffer from infrared singularities. In this paper we restrict to a single neutral massless scalar protected from IR divergences by an exact shift symmetry. We assume that no other degrees of freedom are present at low energies and that the theory is described by a local Lagrangian density constructed from a real scalar field \(\phi(x)\), invariant under
\begin{equation}
	\phi(x)\longrightarrow \phi(x)+p,
\end{equation}
where \(p\) is a real constant.

The most general local low-energy Lagrangian compatible with this symmetry is a sum of Lorentz-invariant operators constructed only from derivatives of \(\phi\). Restricting the terms displayed explicitly to operators with four fields and at most eight derivatives, and choosing representatives modulo integrations by parts, equations of motion and field redefinitions, we write
\begin{multline}
	\label{eq:EFT_lagrangian}
	{\cal L}_{\rm IR}
	=
	-\frac{1}{2}(\partial_\mu\phi)(\partial^\mu\phi)
	+
	c_4\bigl((\partial_\mu\phi)(\partial^\mu\phi)\bigr)^2
	\\
	+
	c_6
	(\partial_\mu\partial_\nu\partial_\rho\phi)
	(\partial^\mu\phi)
	(\partial^\nu\phi)
	(\partial^\rho\phi)
	+
	c_8
	\bigl(
	(\partial_\mu\partial_\nu\phi)
	(\partial^\mu\partial^\nu\phi)
	\bigr)^2
	+\ldots .
\end{multline}
Here \(c_n\) are dimensionful real parameters whose values depend on the UV completion. The ellipsis contains all remaining shift-symmetric operators, including operators with more fields and more derivatives.
The terms displayed explicitly are the ones which contribute directly to the tree-level two-to-two amplitude through eight derivatives.

We now translate this Lagrangian description into a statement about the scattering amplitude. The most immediate consequence is that the amplitude vanishes quadratically at low energy: at fixed cosine of the scattering angle $x$, one has $T(s,t(s,x))=O(s^2)$ as $s\to0$. This is known as the soft theorem.\footnote{Instead of assuming shift symmetry we could have simply postulated it, and in recent works it was argued that soft theorems imply shift symmetry, see \cite{Cheung:2021yog}.} In appendix \ref{sec:universal_soft_expansion} we will derive a more refined consequence of the IR Lagrangian density \eqref{eq:EFT_lagrangian} called the universal soft expansion given in equation \eqref{eq:intro_universal_soft_expansion} in the main text.

Let us also comment on the operators cubic in $\phi$. Shift symmetry does allow them, for instance one could have had a term $(\partial_\mu\phi)(\partial^\mu\phi)\,\Box\phi$. Every such term, however, is proportional to the free equation of motion and can be removed by a field redefinition, its effect being absorbed into the coefficients of the displayed four-field operators. 
As a result, the amplitude for the process \eqref{eq:two-to-two_scattering} contains no pole associated with the exchange of $\phi$ itself.

\section{Asymptotic states and the analytic structure}
\label{sec:analytic_structure}

In this appendix we specify the asymptotic states of the theory, derive the optical theorem, and determine the location of the cuts postulated by the axiom of maximal analyticity.

In this paper we always assume that our theory contains a single massless particle, created by the field $\phi(x)$. In addition, the spectrum may contain stable massive particles $\psi(x)$. In what follows we will use the symbols $\phi$ and $\psi$ to denote either the fields or the particles that these fields create. 

A massive particle $\psi$ is generically unstable, since nothing prevents its decay into the massless particles, $\psi\to\phi^m$. It can be stable only if such processes are forbidden by a symmetry, continuous or discrete. For simplicity, we allow for at most one stable massive particle $\psi$, with mass $m_\psi$, protected by such a symmetry. This setup is more general than keeping the massless particle alone, while remaining simple enough.

The simplest realization requires no additional assumption at all: if $\psi$ is a fermion, its stability is automatic, since angular momentum conservation (equivalently, fermion parity $(-1)^F$, which is part of Lorentz invariance) forbids the decay of a half-integer-spin particle into any number of scalars.

The asymptotic states are built as multi-particle states of $\phi$ and $\psi$. Denoting them collectively by $X$, we have schematically
\begin{equation}
	\label{eq:asymptotic_states}
	X = \{
	\phi,\,\psi;\;
	\phi^2,\,\phi\psi,\,\psi^2;\;
	\phi^3,\,\phi^2\psi,\,\phi\psi^2,\,\psi^3;\;
	\ldots
	\},
\end{equation}
where the one-, two- and three-particle states are indicated explicitly, and the ellipsis stands for the states with more particles.

\paragraph{Optical theorem.}
The scattering operator $\mathbb{S}$ is unitary, $\mathbb{S}^\dagger \mathbb{S} = \mathbb{S} \mathbb{S}^\dagger = \mathbb{I}$, provided the states \eqref{eq:asymptotic_states} form a complete basis, which we assume. A standard consequence of unitarity is the optical theorem: for physical momenta $p$ and $q$,
\begin{multline}
	\label{eq:disc}
	\Im T_\text{phys}(s,t)
	=\\
	\frac{1}{2}\,\sum_X\int d\Phi_X\,
	(2\pi)^4\delta^{(4)}(p_1+p_2-P_X)\,
	T_{\phi\phi\to X}(p_1,p_2;q_X)\,
	T_{\phi\phi\to X}(p_3,p_4;q_X)^*,
\end{multline}
where $s\geq 0$ and $t\geq -s$. Here the sum runs over the asymptotic states \eqref{eq:asymptotic_states}. The symbol $q_X\equiv(q_1,\ldots,q_n)$ collectively denotes the momenta of the particles in the state $X$ and $P_X\equiv q_1+\ldots+q_n$ is its total momentum. Finally, $d\Phi_X$ is the Lorentz-invariant phase space measure, including the symmetry factors for identical particles. 

The physical amplitude is related to the amplitude of complex Mandelstam variables via equation \eqref{eq:physical_amplitude}. Let us write it here again for convenience
\begin{equation}
	T_\text{phys}(s,t)\equiv T(s+i0,t,-s-t-i0),\qquad s>0,\qquad t \in[-s,0].
\end{equation}
In what follows, using the optical theorem \eqref{eq:disc}, we will discuss the analytic structure of the amplitude $T(s,t,u)$ of complex Mandelstam variables.

\subsection{Generic amplitude}
The right-hand side of \eqref{eq:disc} determines where the amplitude has its cuts: a state $X$ contributes at a given value of $s$ only above its production threshold, given by the minimal value of the invariant mass $-P_X^2$. Let us go through the list \eqref{eq:asymptotic_states}.

The one-particle states do not contribute. The amplitude $\phi\phi\to\phi$ vanishes on shell: for three massless on-shell momenta all the invariants $p_i\cdot p_j$ vanish, while a momentum-independent cubic coupling is forbidden by the shift symmetry. The amplitude $\phi\phi\to\psi$ vanishes due to the symmetry which makes $\psi$ stable; for the same reason, the particles $\psi$ can only be produced in pairs. As a result, the amplitude has no poles.

The states built out of the massless particles only, $\phi^n$ with $n\geq2$, all have thresholds at $s=0$: the corresponding cuts start at the origin and lie on top of each other. This is the complicated feature of the massless case: in a gapped theory the $n$-particle thresholds are separated, whereas here they all collapse to $s=0$. Finally, the states containing a pair of $\psi$'s produce cuts starting at $s=4m_\psi^2$.

\begin{figure}
	\centering
	\includegraphics[width=1\linewidth]{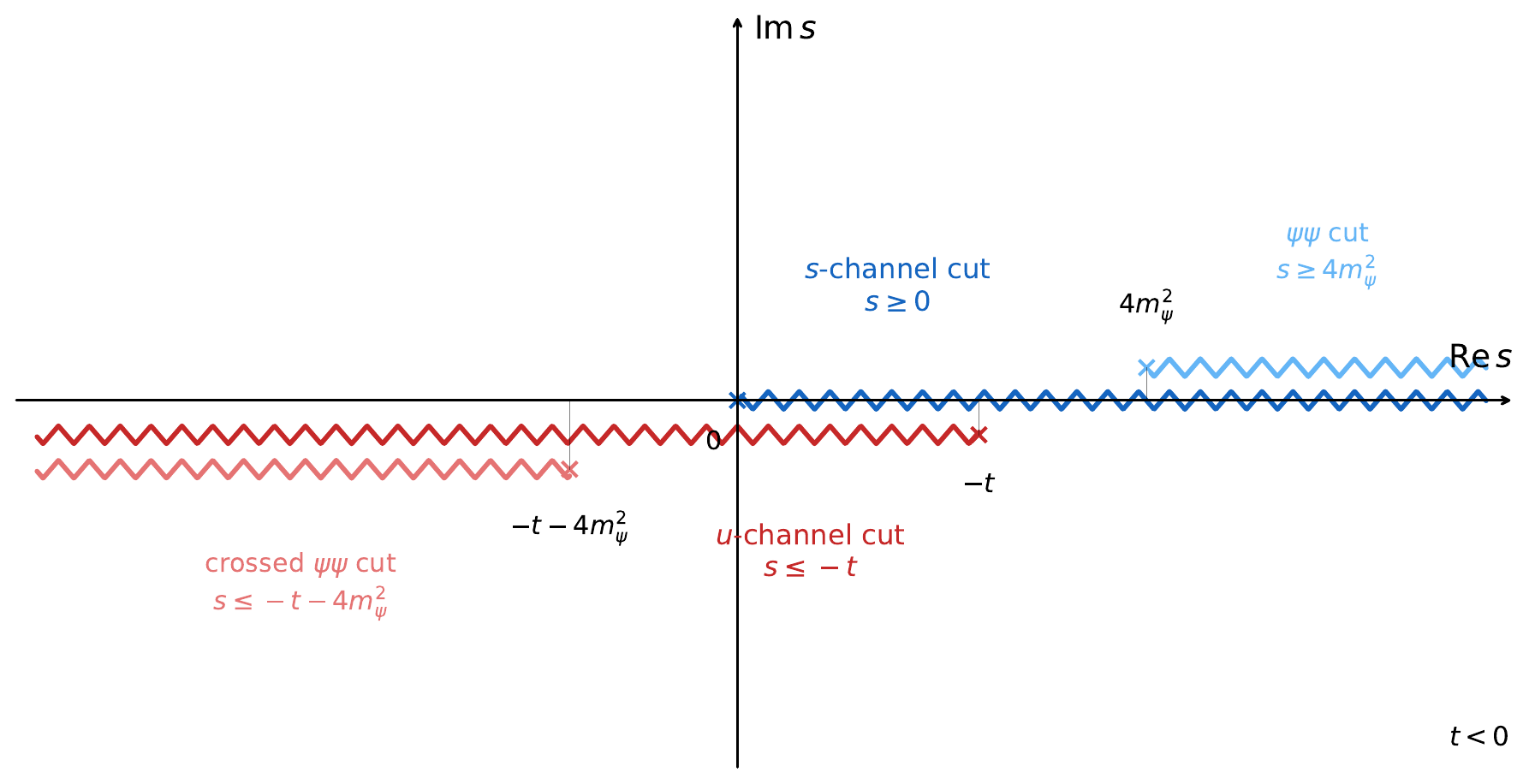}
	\caption{
		Schematic analytic structure of $T(s,t)$ in the complex $s$-plane at fixed $t<0$. The dark cuts begin at the massless thresholds, while the lighter cuts begin at the $\psi\psi$ thresholds. All cuts lie on the horizontal axis. They are displaced vertically for visual clarity.
	}
	\label{fig:analytic_structure}
\end{figure}

To summarize, the discontinuities of the amplitude in $s$ are located at $s\geq0$. Due to crossing \eqref{eq:crossing_symmetry}, analogous cuts appear in the $t$- and $u$-channels, at $t\geq0$ and $u\geq0$. Away from these cuts the amplitude is analytic, in accordance with the maximal analyticity axiom of appendix~\ref{sec:axioms}. We display this analytic structure in figure \ref{fig:analytic_structure}.

For the partial amplitudes \eqref{eq:partial_amplitude_definition} this implies a right-hand cut at $s\geq0$, inherited from the $s$-channel discontinuity, and a left-hand cut at $s\leq0$: for real negative $s$ the integration over $x$ in \eqref{eq:partial_amplitude_definition} runs along the $t$- and $u$-channel cuts, since then $t,u\in[0,-s]$, whereas for complex $s$ the variables $t$ and $u$ are complex and no cut is crossed. The physical sheet of $T_\ell(s)$ therefore consists of two disconnected half-planes.

\subsection{Leading weakly coupled amplitude}
\label{app:analytic_structure_leading_weakly_coupled_amplitudes}

Let us now discuss the analytic structure of the leading weakly coupled amplitude $T^{(0)}(s,t,u)$ defined in section \ref{eq:leading_weakly_coupled_amplitude} as the $\alpha\to 0$ limit of a one-parameter family $T(s,t,u;\alpha)$. 

For concreteness as above, we assume that at nonzero $\alpha$ the complete basis of asymptotic states is built from the massless scalar $\phi$ and a stable fermion $\psi$ of mass $m_\psi$. Again, including the fermion makes the discussion slightly more general than retaining the massless scalar alone. By maximal analyticity, the amplitude is analytic away from the cuts associated with the allowed on-shell intermediate states. Their discontinuities are determined by the optical theorem \eqref{eq:disc}. We will discuss the physical $s$-channel region; the crossed channels follow by crossing.

To use \eqref{eq:disc}, we must specify how the other scattering amplitudes depend on $\alpha$. Let $[\phi^m\psi^n]$ denote schematically an amplitude with a total of $m$ external massless scalars and $n$ external fermions, counting both incoming and outgoing particles. For example, $\phi\phi\to\phi\phi$ is denoted by $[\phi^4\psi^0]$, while $\phi\phi\to\psi\psi$ is denoted by $[\phi^2\psi^2]$. Fermion-parity conservation requires $n$ to be even.

We assume that each external scalar carries a factor $\alpha^{1/4}$, so that, at generic fixed kinematics,
\begin{equation}
	[\phi^m\psi^n]\sim\alpha^{m/4}.
\end{equation}
In particular,
\begin{equation}
	[\phi^4\psi^0]\sim\alpha,
	\qquad
	[\phi^2\psi^2]\sim\sqrt{\alpha}.
\end{equation}
This choice of the amplitude behaviour is compatible with equation \eqref{eq:intro_amplitude_expansion}. Consider an intermediate state $X=\phi^q\psi^{2k}$ in \eqref{eq:disc}. The production amplitude contains $q+2$ external scalars and therefore scales as $\alpha^{(q+2)/4}$. The product of amplitudes on the right-hand side of the optical theorem consequently scales as
\begin{equation}
	\alpha^{(q+2)/2}
	=
	\alpha^{1+q/2}.
\end{equation}
Thus, at the level of this power counting, states containing massless scalars are suppressed relative to order $\alpha$. In particular, the elastic intermediate state $\phi\phi$ contributes at order $\alpha^2$ and disappears from the leading discontinuity.

The purely fermionic states $\psi^{2k}$, with $k\geq1$, instead contribute at order $\alpha$. Notice that this includes all allowed even fermion multiplicities, not only the two-fermion state. We define their leading production amplitudes by
\begin{equation}
	\label{eq:fermionic_amplitude}
	T_{\phi\phi\to\psi^{2k}}(p_1,p_2;q_X)
	=
	\sqrt{\alpha}\,
	T^{(0)}_{\phi\phi\to\psi^{2k}}(p_1,p_2;q_X)
	+O(\alpha).
\end{equation}

To pass from this power counting to the integrated optical theorem, the weak-coupling limit must be interchangeable with the sum over states and the phase-space integrals. Whenever this interchange is valid, inserting the leading term of \eqref{eq:fermionic_amplitude} into \eqref{eq:disc} gives
\begin{multline}
	\label{eq:leading_fermionic_discontinuity}
	\Im T^{(0)}(s+i0,t,-s-t-i0)
	=
	\frac12\sum_{k=1}^{\infty}
	\int d\Phi_{\psi^{2k}}\,
	(2\pi)^4
	\delta^{(4)}(p_1+p_2-P_X)
	\\
	\times
	T^{(0)}_{\phi\phi\to\psi^{2k}}(p_1,p_2;q_X)\,
	T^{(0)}_{\phi\phi\to\psi^{2k}}(p_3,p_4;q_X)^* + \text{pole contributions},
\end{multline}
where $X=\psi^{2k}$, and the phase-space measure includes the spin sums and the symmetry factors for identical particles. In this equation we have also added a potential contribution of poles. These poles come from narrow resonances, which become stable in the $\alpha\to 0 $ limit. We will describe the mechanism for the appearance of these poles in appendix \ref{sec:motion_zeros_weak_coupling}.

\begin{figure}
	\centering
	\includegraphics[width=1\linewidth]{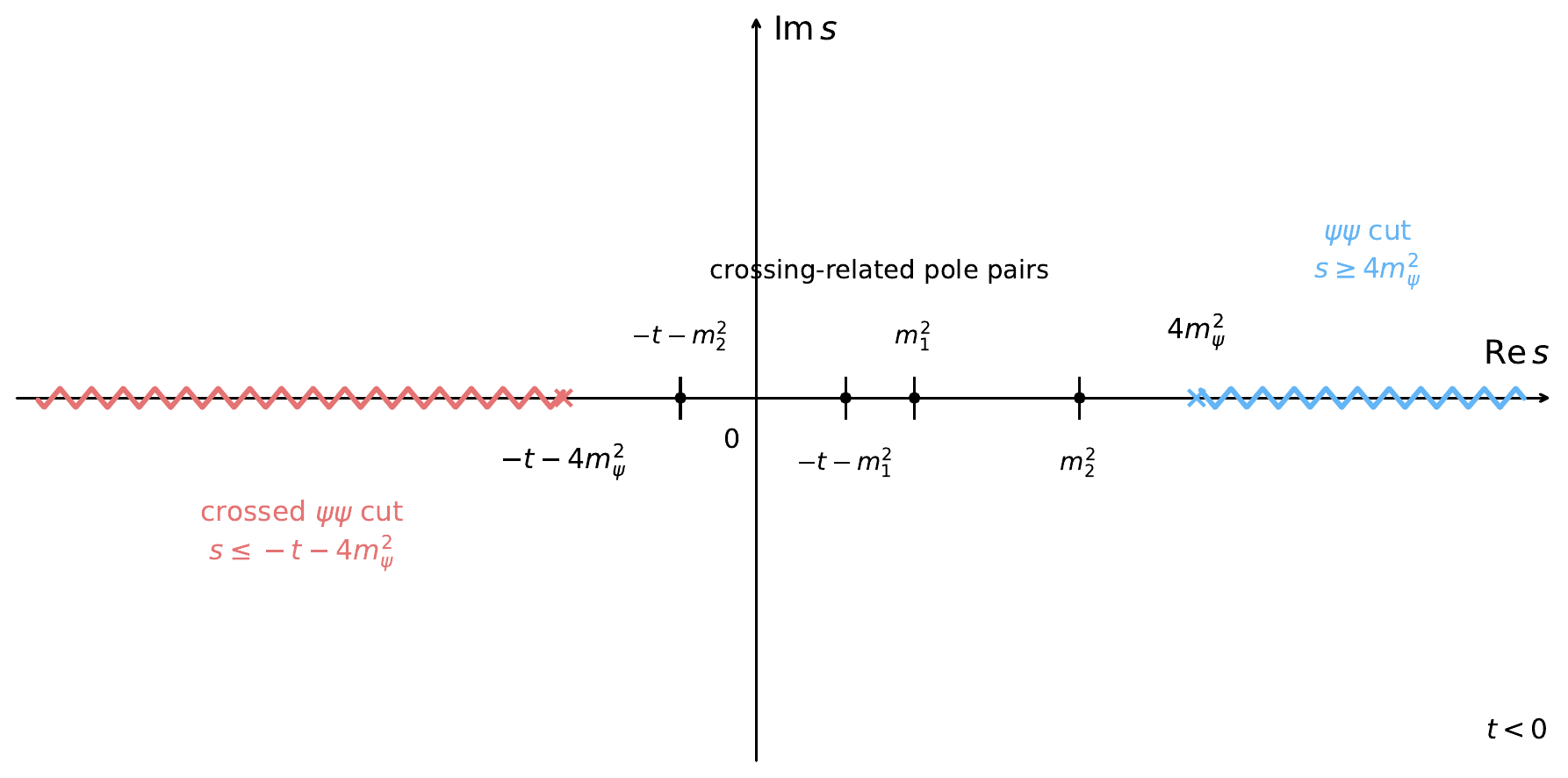}
	\caption{
		Schematic analytic structure of the leading amplitude $T^{(0)}(s,t)$ in the complex $s$-plane at fixed $t<0$. The two cuts are associated with the $\psi\psi$ thresholds. Between the cuts there are also poles and their crossing symmetric counterparts. We only display here two poles (together with their counterparts) with masses $m_1$ and $m_2$. The exact number of poles depends on the theory.
	}
	\label{fig:analytic_structure_leading}
\end{figure}

The resulting analytic structure of the leading amplitude $T^{(0)}(s,t,u)$ in the $s$-complex plane is depicted in figure \ref{fig:analytic_structure_leading}. On this picture we indicated only two poles with masses $m_1$ and $m_2$ together with their crossing symmetric counterparts. The exact number of poles depends on the theory.

The threshold of the state $\psi^{2k}$ is $s=(2k m_\psi)^2$. The lowest possible fermionic threshold is therefore $s=4m_\psi^2$. Under the same condition on the weak-coupling limit, we obtain, away from the pole contributions,
\begin{equation}
	\label{eq:below_fermionic_threshold}
	\Im T^{(0)}(s+i0,t,-s-t-i0)=0,
	\qquad
	0<s<4m_\psi^2,\qquad s\neq m_1^2,\;m_2^2,\ldots
\end{equation}

\paragraph{Definition of $M_\text{gap}$.}
Let us now focus on the formula \eqref{eq:below_fermionic_threshold}. Suppose we have a discrete number of poles with masses $m_i^2$, where $i=1,2,3,\ldots$. Let us now also set $t=0$, then all the crossing-symmetric poles will have positions $s=-m_1^2$, $s=-m_2^2$, etc. We can define the mass gap $M_\text{gap}$ at $t=0$ as the lowest mass among all the poles masses $m_i$ and the two-particle fermion cuts $2m_\psi$, namely
\begin{equation}
	\label{eq:mass_gap_definition}
	M_\text{gap} \equiv \min\{2m_\psi, m_1,m_2,\ldots\}.
\end{equation}

We have already assumed that $m_\psi>0$. Let us also assume that all pole masses are above zero, namely $m_i>0$. Then, from the definition \eqref{eq:mass_gap_definition} we immediately conclude $M_\text{gap}>0$.

\paragraph{Martin's pathologies}
For completeness, let us now provide an example of a leading amplitude, which does not obey the above assumption and has $M_\text{gap}=0$.

The example amplitude reads as
\begin{equation}
	\label{eq:tower_example}
	T^{(0)}(s,t,u)
	= \kappa_2\,
	\int_0^\infty d \mathfrak{m}^2\,e^{-1/\mathfrak{m}^2}
	\left[
	\frac{\mathfrak{s}^2}
	{\mathfrak{m}^4(\mathfrak{m}^2-\mathfrak{s})}
	+
	(\mathfrak{s}\to\mathfrak{t})
	+
	(\mathfrak{s}\to\mathfrak{u})
	\right],
\end{equation}
where $\mathfrak{m} \equiv m/M$ is a dimensionless mass parameter, $\kappa_2>0$ is some real coefficient and the Mandelstam variables $\mathfrak{s}$, $\mathfrak{t}$ and $\mathfrak{u}$ are define in \eqref{eq:mandelstam_tildd}. Here $M$ is some convenient universal mass scale (same as defined in the main text). The expression \eqref{eq:tower_example} may be viewed as a continuum limit of a dense tower of scalar exchanges whose masses accumulate at zero. The amplitude \eqref{eq:tower_example} obeys all the axioms for leading weakly coupled amplitudes summarised in section \ref{eq:leading_weakly_coupled_amplitude} including polynomial boundedness.

Expanding the expression \eqref{eq:tower_example} around the soft point and using
\begin{equation}
	\int_0^\infty d\mathfrak{m}^2\,
	\frac{e^{-1/\mathfrak{m}^2}}
	{(\mathfrak{m}^2)^{n+1}}
	=
	\Gamma(n)\,,
\end{equation}
we immediately obtain the following expression
\begin{equation}
	T^{(0)}(s,t,u)
	=\kappa_2\,
	\sum_{n=2}^\infty
	\Gamma(n)
	\bigl(\mathfrak{s}^n+\mathfrak{t}^n+\mathfrak{u}^n\bigr).
\end{equation}
Although every coefficient is finite, their factorial growth, $\Gamma(n)=(n-1)!$, implies that the soft series has zero radius of convergence \cite{Marino:2012zq}. This example therefore distinguishes the existence of a soft asymptotic expansion from analyticity in a finite neighborhood of the soft point.

Such subtle behaviour is related to pathologies à la Martin \cite{Martin:1966zz}. Here we assume that there are no such pathologies in our amplitudes. As a result we have $M_\text{gap}>0$.

\section{Dispersion relations}
\label{app:disp_relations}

In appendix \ref{sec:analytic_structure} we have discussed the analytic structure of the amplitude $T(s,t,u)$ for complex values of $s$ and fixed real $t\leq0$. In this appendix we will put in practice this analytic structure: we will derive dispersion relations that the amplitude $T(s,t,u)$  obeys.

\begin{figure}
	\centering
	\includegraphics[width=1\linewidth]{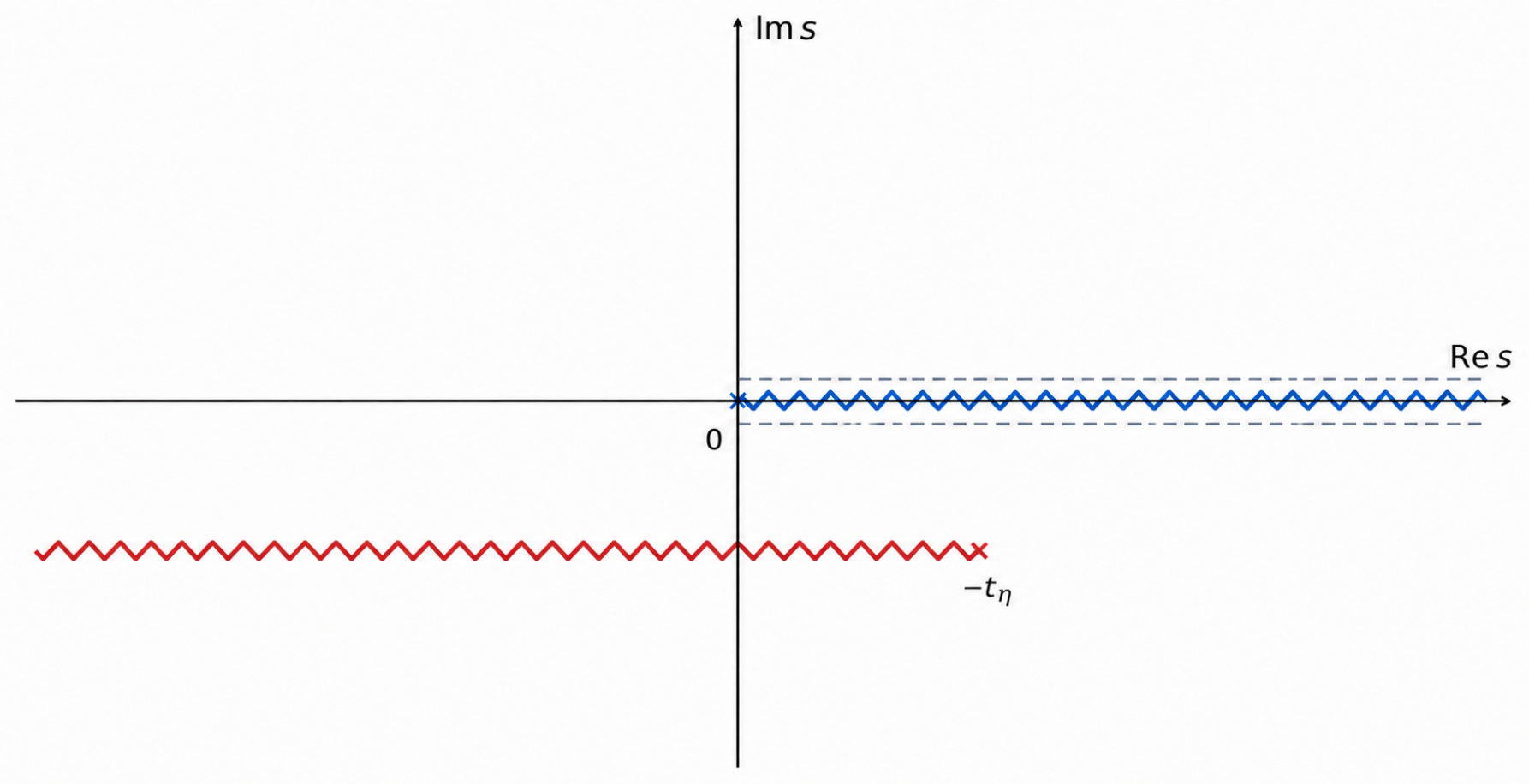}
	\caption{
		Assumed analytic structure of the $T(s,t_\eta)$ amplitude in the complex $s$-plane and fixed complex value of $t_\eta=t+i\eta$ with $t<0$ and $\eta>0$. The dashed lines indicate, where the discontinuity of the right cut is evaluated.
	}
	\label{fig:disp_relations_fig1}
	
	\vspace{2mm}
	
	\centering
	\includegraphics[width=0.57\linewidth]{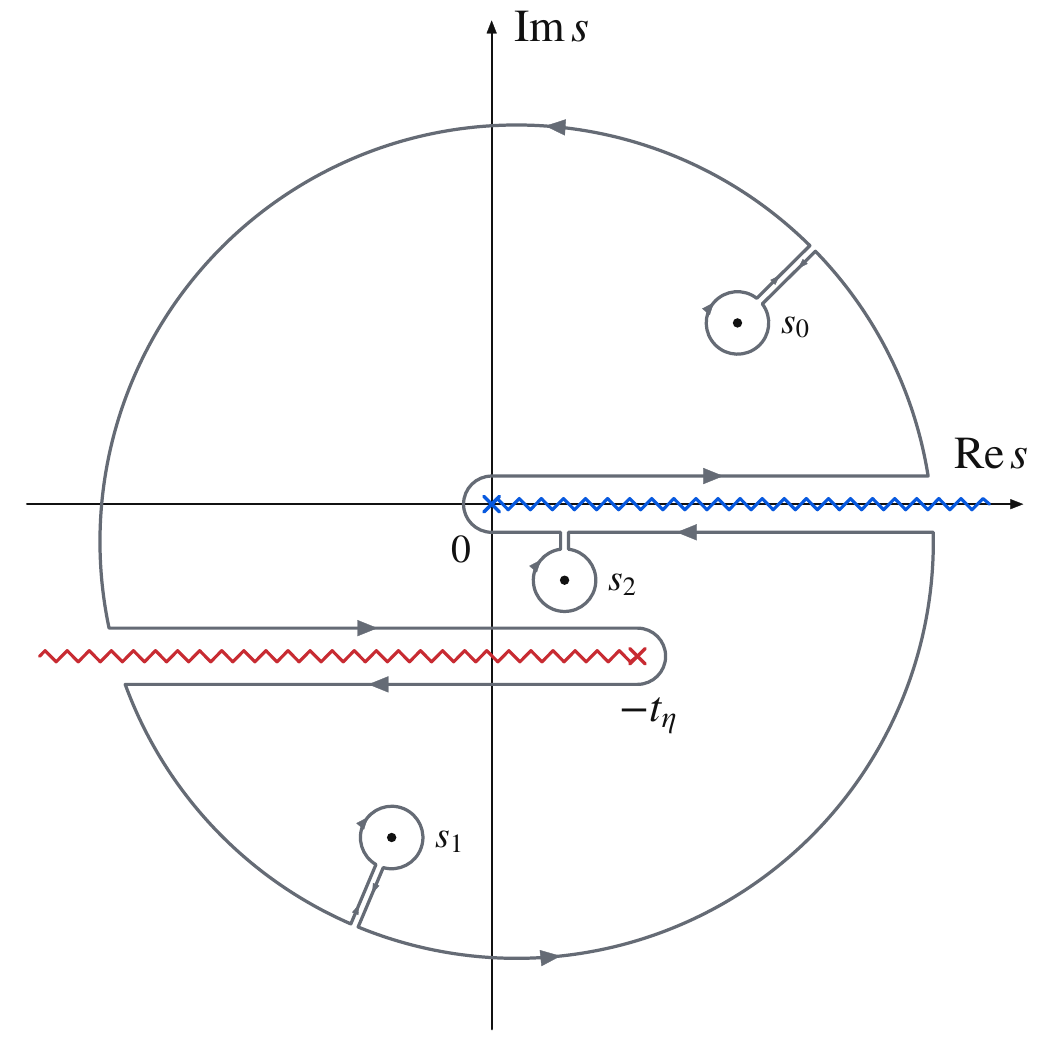}
	\caption{
		Integration contour for the twice-subtracted dispersion relation.
		The outer arc is traversed counterclockwise, while the small loops
		around the auxiliary poles $s_0,s_1,s_2$ are traversed clockwise.
		Each loop is connected to the main contour by two nearby segments
		traversed in opposite directions, whose contributions cancel
		in the limit of vanishing separation.
	}
	\label{fig:disp_relations_fig2}
\end{figure}

In what follows we will work with the following complex value of the $t$-Mandelstam variable
\begin{equation}
	t_\eta \equiv t+i\eta,\qquad t\leq0,\qquad \eta\in \mathbb{R}.
\end{equation}
We will keep the value of $t_\eta$ fixed. We will treat the $s$-variable as complex unless stated otherwise. In order to simplify the notation we will use the following short-hand notation
\begin{equation}
	\label{eq:notation_no_u}
	T(s,t_\eta) \equiv T(s,t_\eta,-s-t_\eta).
\end{equation}
The analytic structure of the above amplitude, as explained in appendix \ref{sec:analytic_structure}, is given by figure \ref{fig:disp_relations_fig1}. At fixed value of complex $t_\eta$ we define the discontinuity along the real $s$-axis as
\begin{equation}
	\operatorname{Disc}_sT(s,t_\eta)\equiv\frac{1}{2i}
	\Big(T(s+i0,\,t_\eta)-T(s-i0,\,t_\eta)\Big),\quad s\geq 0.
	\label{eq:disc_def}
\end{equation}
The two terms give the value of the amplitude slightly above and slightly below the right cut in figure \ref{fig:disp_relations_fig1}. Their positions are depicted by the dashed lines. 

The axioms of appendix \ref{sec:axioms} can be combined into a dispersion relation, which expresses the amplitude at complex values of $s$ in terms of its discontinuities along the cuts \cite{Roy:1971tc,Adams:2006sv}. The integration contour for this dispersion relation is depicted in figure \ref{fig:disp_relations_fig2}. Then the $k$-subtracted dispersion relation in the massless case can simply be obtained from the one derived in the massive case, see for example section 4 in \cite{Chen:2022nym}, and then simply take the massless limit. The result reads as
\begin{multline}
	\label{eq:dispersion_relation}
	\Res_{s'=s_0,\,s_1,\,\ldots,\,s_k}
	\left[\frac{T(s',t_\eta)}{(s'-s_0)(s'-s_1)\cdots(s'-s_k)}\right]
	=
	\int_{0}^{+\infty}\frac{ds'}{\pi}\; \operatorname{Disc}_{s'}T(s',t_\eta)\\
	\times
	\left[
	\frac{1}{(s'-s_0)(s'-s_1)\cdots(s'-s_k)}
	+
	\frac{(-1)^k}{(s'+s_0+t_\eta)(s'+s_1+t_\eta)\cdots(s'+s_k+t_\eta)}
	\right].
\end{multline}
The number of subtractions must satisfy $k\geq 2$ to ensure convergence, as required by the Froissart--Martin bound. Let us explain every entry of this formula.

The parameters $s_0,s_1,\ldots,s_k$ are $(k+1)$ arbitrary distinct auxiliary points in the $s$-complex plane. In the massless case they must be taken away from the cuts. The left-hand side denotes the sum of the residues at these $(k+1)$ points,
\begin{equation}
	\label{eq:residues_explicit}
	\Res_{s'=s_0,\,s_1,\,\ldots,\,s_k}
	\left[\frac{T(s',t_\eta)}{(s'-s_0)(s'-s_1)\cdots(s'-s_k)}\right]
	=
	\sum_{i=0}^{k}
	\frac{T(s_i,t_\eta)}{\prod_{j\neq i}(s_i-s_j)}.
\end{equation}

Let us now focus on the $k=2$ case, and bring \eqref{eq:dispersion_relation} to a simple form keeping $t_\eta$ generic. We choose the auxiliary points
\begin{equation}
	\label{eq:canonical_points}
	s_0=s,\qquad
	s_1 = u=-s-t_\eta,\qquad
	s_2 = -t_\eta/2.
\end{equation}
The points $s_0$ and $s_1$ are exchanged by the $s\leftrightarrow u$ crossing, while $s_2$ is its fixed point. For this configuration the dispersion relation \eqref{eq:dispersion_relation} simply becomes
\begin{equation}
	\label{eq:fixed_t_DR}
	T(s,t_\eta)
	=
	T(-t_\eta/2,\,t_\eta)
	+
	2\left(s+\tfrac{t_\eta}{2}\right)^{2}\int_{0}^{+\infty}\frac{ds'}{\pi}\,
	\frac{\operatorname{Disc}_{s'}T(s',t_\eta)}{\left(s'+\tfrac{t_\eta}{2}\right)(s'-s)(s'+s+t_\eta)}\,.
\end{equation}
We get such a simple expression because of the $s-u$ symmetry of the amplitude $T(s,t_\eta)=T(u,t_\eta)$ and the $s-u$ symmetric choice of subtraction points \eqref{eq:canonical_points}.

\paragraph{Taking the $\eta\to 0$ limit.}
Let us now discuss the $\eta\to 0$ limit. We can define the following two single discontinuities
\begin{equation}
	\label{eq:defintions_discs}
	\begin{aligned}
		d_+(s,t) &\equiv \lim_{\eta\to 0^+} \operatorname{Disc}_s T(s,t_\eta),\\
		d_-(s,t) &\equiv \lim_{\eta\to 0^-} \operatorname{Disc}_s T(s,t_\eta),
	\end{aligned}
	\qquad s\geq 0,\quad t\leq 0.
\end{equation}
Because of hermitian analyticity from equation \eqref{eq:defintions_discs} we conclude that
\begin{equation}
	\left(d_+(s,t)\right)^* = \lim_{\eta\to 0^+} \operatorname{Disc}_s T(s,t_\eta^*) =  \lim_{\eta\to 0^-} \operatorname{Disc}_s T(s,t_\eta) = d_-(s,t).
\end{equation}
Thus, we have
\begin{equation}
	\left(d_\pm (s,t)\right)^* = d_\mp(s,t).
\end{equation}
In the physical regime $-s\leq t \leq 0$ the two cuts never overlap (they only touch at most). Then both limits lead to the same result and coincide with the imaginary part of the amplitude above the cut, namely
\begin{equation}
	\label{eq:relation:dp_dm_imaginary_part}
	d_+(s,t) = d_-(s,t)= \operatorname{Im} T(s+i0,t),\qquad s\geq -t.
\end{equation}
This simple relation does not hold in the regime $0< s< -t$ where the two cuts overlap.

Taking the $\eta\to 0^+$ limit in the dispersion relation \eqref{eq:fixed_t_DR} we get the final expression
\begin{multline}
	\label{eq:dispersion_relation_practical}
	T(s,t)
	=
	T(-t/2-i0,\,t+i0)\\
	+
	2\left(s+\tfrac{t}{2}\right)^{2}\int_{0}^{+\infty}\frac{ds'}{\pi}\,
	\frac{d_+(s',t)}{\left(s'+\tfrac{t}{2}+i0\right)(s'-s)(s'+s+t)},\qquad t\leq 0.
\end{multline} 
This expression is valid for generic complex values of $s$. Notice that we have dropped $+i0$ in $ (s'+s+t+i0)$ for complex $s$ since this term cannot produce a pole.

\paragraph{Dispersion relations in the forward limit.}
Let us now discuss the dispersion relation \eqref{eq:dispersion_relation_practical} in the forward limit $t=0$. One simply has
\begin{equation}
	\label{eq:dispersion_1}
	T(s,0)
	=
	2s^{2}\int_{0}^{+\infty}\frac{ds'}{\pi}\,
	\frac{\Im T(s'+i0,0)}{s'(s'-s)(s'+s)}.
\end{equation} 
Here we used the fact that due to the soft theorem we have $T(0,0)=0$. We keep $s$ complex. We have also used the relation \eqref{eq:relation:dp_dm_imaginary_part}, which holds in the entire integration region $s'\in[0,+\infty)$ in the forward limit $t=0$.

Notice that in equation \eqref{eq:dispersion_1} we dropped $+i0$ in the $(s'+i0)$ term. This can be done because the integrand in \eqref{eq:dispersion_1} is completely regular at $s'=0$. In order to see this recall from section \ref{sec:observables} that
\begin{equation}
	\label{eq:soft_behaviour_im}
	\Im T(s+i0,t) = \frac{g_2^2}{240\pi}\times s^2(21s^2+s t + t^2)+O(s^5),\qquad 0\leq -t\leq s.
\end{equation}
Thus, we conclude that
\begin{equation}
	\label{eq:im_part_forward_behaviour}
	\Im T(s'+i0,0) = \frac{7g_2^2}{80\pi} \times {s'}^4 = O(s'{}^4). 
\end{equation}

We can also first evaluate the first derivative in $t$ of the expression \eqref{eq:dispersion_relation_practical} and only then take the forward limit $t=0$. We get then
\begin{multline}
	\label{eq:dispersion_2}
	\partial_t T(s,t)\Big|_{t=0}
	=\int_0^\infty \frac{ds'}{\pi}\,
	\Bigg[
	\left(\frac{1}{s'^2}-\frac{1}{(s'+s)^2}\right)
	\Im T(s'+i0,0)\\
	+\frac{2s^2}{s'(s'-s)(s'+s)}
	\partial_t\Im T(s'+i0,t)\Big|_{t=0}
	\Bigg],
\end{multline}
where $s$ is complex. Using \eqref{eq:soft_behaviour_im} we immediately see that $\partial_t\Im T(s'+i0,t)\Big|_{t=0} = O(s'{}^3)$. As a result the integrand is completely regular at $s'=0$.

\section{Derivation of the universal soft expansion}
\label{sec:universal_soft_expansion}

In appendix \ref{sec:axioms} we have summarised all the axioms that the two-to-two scattering of massless particles must satisfy. One of those axioms was the invariance under the shift symmetry. The shift symmetry imposes a strong constraint on the form of the low energy effective action describing the interaction of massless particles at low energies. We wrote this effective action in equation \eqref{eq:EFT_lagrangian}.

In this appendix we derive the consequences of this effective action for the two-to-two scattering of massless particles. More precisely we will derive the universal soft expansion \eqref{eq:intro_universal_soft_expansion}.
At tree level the effective action \eqref{eq:EFT_lagrangian} leads to the following two-to-two scattering amplitude 
\begin{equation}
	\label{eq:tree-level}
	T_{\rm tree}(s,t,u)
	=
	2c_4(s^2+t^2+u^2)
	+
	3c_6stu
	\\
	+
	\frac14 c_8(s^2+t^2+u^2)^2
	+
	\ldots.
\end{equation}
Here $\ldots$ denote the contribution of higher-derivative terms in \eqref{eq:EFT_lagrangian}.

In order to perform the one-loop computation, we must choose a regularization scheme. We use dimensional regularization and work in $d=4-2\epsilon$ dimensions, with $0<\epsilon\ll1$. We will perform the one-loop computation explicitly in subsection \ref{app:one-loop_derivation}. Let us first, however, quote the result. The tree level and the one-loop level amplitudes together read as
\begin{multline}
	\label{eq:one-loop}
	T_{\rm tree+1\text{-}loop}(s,t,u)
	=
	T_{\rm tree}(s,t,u)\\
	-
	\frac{c_4^2}{120\pi^2}
	h(\mu^2;s,t,u)
	+
	\frac{7c_4^2}{40\pi^2}
	\left[
	\frac{1}{\bar\epsilon}
	+
	\frac{449}{210}
	\right]
	(s^2+t^2+u^2)^2+
	\ldots,
\end{multline}
where we have defined
\begin{equation}
	\label{eq:function_f_mu}
	h(\mu^2;s,t,u)
	\equiv
	s^2(41s^2+t^2+u^2)\log\frac{-s}{\mu^2}
	+
	(s\leftrightarrow t)
	+
	(s\leftrightarrow u),
\end{equation}
together with
\begin{equation}
	\frac{1}{\bar\epsilon}
	\equiv
	\frac{1}{\epsilon}-\gamma_E+\log(4\pi).
\end{equation}

Let us now absorb the $1/{\bar\epsilon}$ pole in the coefficient $c_8$. We can do it by writing
\begin{equation}
	\label{eq:relation_c8}
	c_8 = 4G_4(\mu)- \frac{7c_4^2}{10\pi^2}
	\left[
	\frac{1}{\bar\epsilon}
	+
	\frac{449}{210}
	\right],
\end{equation}
where $G_4(\mu)$ is a coefficient which remains finite in the $\epsilon \to 0$ limit and which depends on the choice of the scale $\mu$. Plugging this into \eqref{eq:one-loop} we get the final expression
\begin{multline}
	\label{eq:one-loop_final}
	T_{\rm tree+1\text{-}loop}(s,t,u)
	=
	2c_4(s^2+t^2+u^2)
	+
	3c_6stu\\
	+
	G_4(\mu)(s^2+t^2+u^2)^2
	-
	\frac{c_4^2}{120\pi^2}
	h(\mu^2;s,t,u)+
	\ldots,
\end{multline}
By comparing equation \eqref{eq:intro_universal_soft_expansion} and \eqref{eq:one-loop_final} one has the following relations
\begin{equation}
	\label{eq:relations_c_g}
	g_2=2c_4,\qquad g_3=3c_6.
\end{equation}
These relations are (tree-level) exact and are independent of the regularization and renormalization scheme. The relation between $g_4$ and $c_8$ instead depends on the regularization and renormalization schemes, see \eqref{eq:relation_c8}.

The loop expansion respects the derivative expansion. In particular, loop corrections cannot modify the structures of order \(s^2\) and \(s^3\) in equation \eqref{eq:tree-level}. The first loop-generated nonanalytic term appears at order \(s^4\) and is proportional to \(c_4^2\). The first omitted terms begin at \(O(s^5)\); they include, for example, one-loop contributions proportional to \(c_4c_6\). Genuine two-loop contributions first enter at \(O(s^6)\). Therefore the terms displayed in \eqref{eq:one-loop} are complete through order \(s^4\): no higher-loop correction can modify them.

We also stress that for any regularization scheme we can always bring the result in the form \eqref{eq:intro_universal_soft_expansion}. What will change is the relation between $G_4(\mu)$ and $c_8$.

Given the $O(s^2)$ term in the universal soft expansion \eqref{eq:one-loop_final} we can derive the $O(s^4)$ and $O(s^4\log\left(-s/\mu^2)\right)$ terms in \eqref{eq:one-loop_final} by purely relying on the optical theorem and dispersion relations. This allows us to completely bypass loop computations. We will perform this derivation in subsection \ref{app:imaginary_part_USE} for completeness.

\subsection{One-loop derivation}
\label{app:one-loop_derivation}
Let us now perform explicitly the one-loop computation which leads to the advertised expression \eqref{eq:one-loop}. To that end we only need the interaction term in the effective action \eqref{eq:EFT_lagrangian} proportional to $c_4$. In other words in what follows we consider the following action
\begin{equation}
	\label{eq:action_app}
	A[\phi]
	= \int d^4x \left(
	-\frac{1}{2}(\partial_\mu\phi(x))(\partial^\mu\phi(x))
	+
	c_4\bigl((\partial_\mu\phi(x))(\partial^\mu\phi(x))\bigr)^2
	\right),
\end{equation}
where $\phi(x)$ is a real scalar field. 

The Fourier transform and its inverse of this field are given by
\begin{equation}
	\widetilde \phi(p) = \int d^4 x e^{-i x\cdot p} \phi(x),\qquad
	\phi(x) = \int \frac{d^4 p}{(2\pi)^4} e^{+i x\cdot p} \widetilde \phi(p).
\end{equation}
In this appendix we compute the scattering amplitude $T(s,t,u)$ describing the scattering process $\widetilde\phi(p_1)\widetilde\phi(p_2) \longrightarrow \widetilde\phi(p_3)\widetilde\phi(p_4) $ at one-loop level. As in the main text, our Mandelstam variables are defined as
\begin{equation}
	\label{eq:pion_mandelstam_def_app}
	s \equiv -(p_1+p_2)^2,
	\qquad
	t \equiv -(p_1-p_3)^2,
	\qquad
	u \equiv -(p_1-p_4)^2,
\end{equation}
All external momenta are on shell,
\begin{equation}
	p_i^2=0.
\end{equation}
Together with momentum conservation, this implies
\begin{equation}
	\label{eq:MV_conditions}
	s+t+u=0.
\end{equation}
We also define
\begin{equation}
	P\equiv p_1+p_2=p_3+p_4.
\end{equation}

\paragraph{Vertices in momentum space}
Let us start by plugging the inverse Fourier transform of the field
$\phi(x)$ into the action \eqref{eq:action_app}. After the standard
manipulations, we obtain
\begin{multline}
	\label{eq:action_momentum_space}
	A[\widetilde\phi] =
	-\frac{1}{2}
	\int\frac{d^4p}{(2\pi)^4}\,
	p^2\,
	\widetilde\phi(p)\widetilde\phi(-p)
	+
	c_4
	\int\frac{d^4p_1}{(2\pi)^4}\int\frac{d^4p_2}{(2\pi)^4}\int\frac{d^4p_3}{(2\pi)^4}\int\frac{d^4p_4}{(2\pi)^4}\\
	\times(2\pi)^4
	\delta^{(4)}(p_1+p_2+p_3+p_4)\times
	(p_1\cdot p_2)(p_3\cdot p_4)
	\widetilde\phi(p_1)\widetilde\phi(p_2)\widetilde\phi(p_3)\widetilde\phi(p_4).
\end{multline}
We define the $n$-point vertex with all the incoming momenta by
\begin{equation}
	\label{eq:vertex_app}
	(2\pi)^4\delta^{(4)}(k_1+\ldots+k_n)\times
	V_n(k_1,\ldots,k_n)\equiv
	\frac{\delta^n A[\widetilde\phi]}
	{\delta\widetilde\phi(k_1)
		\ldots
		\delta\widetilde\phi(k_n)} \bigg|_{\widetilde\phi=0}.
\end{equation}
From the action \eqref{eq:action_momentum_space} we can then obtain the following two-point vertex
\begin{equation}
	V_2(k_1,k_2) = - \frac{1}{2}\left(k_1^2+k_2^2\right),\quad k_1+k_2=0.
\end{equation}
Analogously we obtain the following four-point vertex
\begin{multline}
	\label{eq:vertex_all_in}
	V_4(k_1,k_2,k_3,k_4)
	=
	8c_4
	\Bigl[
	(k_1\cdot k_2)(k_3\cdot k_4)\\
	+
	(k_1\cdot k_3)(k_2\cdot k_4)
	+
	(k_1\cdot k_4)(k_2\cdot k_3)
	\Bigr],\quad
	k_1+k_2+k_3+k_4=0.
\end{multline}
The Feynman propagator $D_F(p)$ is defined in terms of the two-point vertex as
\begin{equation}
	\label{eq:propagator_app}
	D_F(p)\equiv \frac{i}{V_2(p,-p)+i0}=
	\frac{i}{-p^2+i0}=
	\frac{-i}{p^2-i0}.
\end{equation}

\paragraph{Scattering amplitude in perturbation theory}
We can now use perturbation theory to compute the scattering amplitude in terms of the above propagator and the four-point vertex. Using the standard techniques we will get
\begin{equation}
	T (s,t,u) =T_\text{tree} (s,t,u) + T_\text{one-loop} (s,t,u)+\text{higher loop corrections}. 
\end{equation}
The tree-level amplitude is simply given by the four-point vertex with two incoming and two outgoing momenta
\begin{equation}
	T_\text{tree} (s,t,u) = V_4(p_1,p_2,-p_3,-p_4) = 2c_4\left(s^2+t^2+u^2\right).
\end{equation}
In the second equality we have used the explicit expression \eqref{eq:vertex_all_in} together with the definition of the Mandelstam variables \eqref{eq:pion_mandelstam_def_app}.

The one-loop part is given by
\begin{equation}
	\label{eq:one-loop_amplitude}
	T_{\text{one-loop}}(s,t,u) = I(s,t,u)+  I(t,s,u) +  I(u,t,s),
\end{equation}
where the object $I(s,t,u)$ is given by
\begin{equation}
	\label{eq:object_I}
	iI(s,t,u)
	=
	\frac{1}{2}
	\int\frac{d^4q}{(2\pi)^4}\,
	\left(iV_4(p_1,p_2,-q,-Q)\right)
	D_F(q)D_F(Q)\,
	\left(iV_4(q,Q,-p_3,-p_4)\right),
\end{equation}
where we have defined
\begin{equation}
	Q\equiv p_1+p_2-q.
\end{equation}
Plugging here the explicit expression for the propagators and the vertices we obtain
\begin{equation}
	\label{eq:integral}
	I(s,t,u) = -32i c_4^2
	\int\frac{d^4q}{(2\pi)^4}\,\frac{g(p_1,p_2,p_3,p_4;q)}{(q^2-i0)(Q^2-i0)},
\end{equation}
where the function $g$ is defined by
\begin{equation}
	g(p_1,p_2,p_3,p_4;q) \equiv
	\left[
	\frac{s}{2}\left(s+Q^2\right)
	-2(p_1\cdot q)(p_2\cdot q)
	\right]
	\left[
	\frac{s}{2}\left(s+Q^2\right)
	-2(p_3\cdot q)(p_4\cdot q)
	\right].
\end{equation}

\paragraph{Dimensional regularization}
The integral \eqref{eq:integral} does not converge. In order to proceed we use dimensional regularisation (dim-reg), namely we replace our object $I(s,t,u)$ by 
\begin{equation}
	I(s,t,u)\qquad \longrightarrow \qquad I^\text{dim-reg}(s,t,u),
\end{equation}
where we have defined
\begin{equation}
	\label{eq:integral_dim_reg}
	I^\text{dim-reg}(s,t,u) = -32i c_4^2 \mu^{4-d}
	\int\frac{d^dq}{(2\pi)^d}\,\frac{g(p_1,p_2,p_3,p_4;q)}{(q^2-i0)(Q^2-i0)},
\end{equation}
where $\mu$ is a new scale required by dimensional analysis. The above integral can be evaluated explicitly. We get
\begin{equation}
	\begin{aligned}
		I^\text{dim-reg}(s,t,u) 
		={}&
		\frac{
			c_4^2s^2
			\left[
			(9d^2+6d-4)s^2+4(t^2+u^2)
			\right]
		}{
			2(d^2-1)(4\pi)^{d/2}
		}
		\\
		&\times
		\frac{
			\Gamma\left(2-\frac{d}{2}\right)
			\Gamma\left(\frac{d}{2}-1\right)^2
		}{
			\Gamma(d-2)
		}
		\mu^{4-d}
		(-s-i0)^{\frac{d}{2}-2}.
	\end{aligned}
	\label{eq:s_channel_dim_reg_exact}
\end{equation}

Let us now focus on the vicinity of $d=4$, namely we set
\begin{equation}
	d=4-2\epsilon
\end{equation}
and expand our expression above around $\epsilon =0$. We obtain
\begin{equation}
	\begin{aligned}
		I^\text{dim-reg}(s,t,u) 
		={}&
		\frac{c_4^2}{120\pi^2}
		s^2\left(41s^2+t^2+u^2\right)
		\left[
		\frac{1}{\bar\epsilon}
		+
		2
		-
		\log\left(\frac{-s-i0}{\mu^2}\right)
		\right]
		\\
		&+
		\frac{c_4^2}{\pi^2}
		\left[
		\frac{71}{1800}s^4
		+
		\frac{2}{225}s^2(t^2+u^2)
		\right]
		+
		O(\epsilon).
	\end{aligned}
	\label{eq:s_channel_dim_reg_expanded}
\end{equation}
Here we have defined 
\begin{equation}
	\frac{1}{\bar\epsilon}
	\equiv
	\frac{1}{\epsilon}-\gamma_E+\log(4\pi).
\end{equation}

\paragraph{One-loop scattering amplitude}
Let us now plug our result \eqref{eq:s_channel_dim_reg_expanded} into the expression \eqref{eq:one-loop_amplitude}. Using the constraint \eqref{eq:MV_conditions} we obtain the final expression
\begin{align}
	\begin{aligned}
		T_{\mathrm{one\text{-}loop}}^{\mathrm{dim\text{-}reg}}(s,t,u)
		={}&
		-\frac{c_4^2}{120\pi^2}
		\Bigg[
		s^2\left(41s^2+t^2+u^2\right)
		\log\left(\frac{-s-i0}{\mu^2}\right)
		\\
		&\qquad+
		t^2\left(41t^2+s^2+u^2\right)
		\log\left(\frac{-t-i0}{\mu^2}\right)
		\\
		&\qquad+
		u^2\left(41u^2+s^2+t^2\right)
		\log\left(\frac{-u-i0}{\mu^2}\right)
		\Bigg]
		\\
		&+
		\frac{7c_4^2}{40\pi^2}
		\left[
		\frac{1}{\bar\epsilon}
		+
		\frac{449}{210}
		\right]
		(s^2+t^2+u^2)^2
		+
		O(\epsilon).
	\end{aligned}
	\label{eq:one_loop_amplitude_final}
\end{align}
This is precisely the advertised result of equation \eqref{eq:one-loop}.

\subsection{Derivation using the optical theorem and dispersion relations}
\label{app:imaginary_part_USE}

In what follows we will derive implications of the following soft behaviour of the scattering amplitude
\begin{equation}
	\label{eq:leading_term}
	T(s,t,u) = g_2\left(s^2+t^2+u^2\right)+O(s^3).
\end{equation}
In subsection \ref{eq:Im_part_optical_theorem} we will use  the optical theorem given in equation \eqref{eq:disc} to derive the imaginary part of the universal soft expansion. In subsection \ref{app:DR_logs} we will use the forward dispersion relation given in equation \eqref{eq:dispersion_1} to derive its real part.

\subsubsection{Imaginary part}
\label{eq:Im_part_optical_theorem}

In this section we will work with the physical scattering amplitude. Let us recall our conventions \eqref{eq:physical_amplitude} here for convenience
\begin{equation}
	\label{eq:physical_amplitude_repeated}
	T_\text{phys}(s,t)\equiv T(s+i0,t,-s-t-i0),\qquad s>0,\qquad t \in[-s,0].
\end{equation}
In this convention the leading part of the universal soft expansion \eqref{eq:leading_term} reads
\begin{equation}
	\label{eq:USE_leading_term}
	T_\text{phys}(s,t) = 2\,g_2\left(s^2+st+t^2\right)+O(s^3).
\end{equation}

Taking the imaginary part of the universal soft expansion \eqref{eq:intro_universal_soft_expansion} for the physical amplitude \eqref{eq:physical_amplitude} we immediately conclude that
\begin{equation}
	\label{eq:USE_imaginary_part_app}
	\Im T_\text{phys}(s,t) = \frac{g_2^2}{240\pi}\times s^2(21s^2+st+t^2)+O(s^5).
\end{equation}
We have already stated this formula in equation \eqref{eq:USE_imaginary_part}. We state it here again for convenience. In this subsection we will derive this result.

The optical theorem relates the imaginary part of the scattering amplitude $\phi\phi\to\phi\phi$ to the processes $\phi\phi\to X$, where $X$ are various multi-particle states. For the present purposes we only need to focus on the states $X$, which are built out of massless particles $\phi$, since massive states do not contribute at zero energy (soft limit). In order to obtain the leading term in the imaginary part \eqref{eq:USE_imaginary_part_app}, which in the soft limit behaves as $O(s^4)$, we will only need to focus on the two-particle states $X=\phi^2$. Let us briefly explain why.

Consider a scattering process $\phi\phi\to X$, where $X=\phi^n$ at some energy $E\equiv \sqrt{s}$ and fixed scattering angles. In our shift-symmetric effective theory, each scalar field carries at least one derivative. The amplitude of the \(\phi\phi\to\phi^n\) process scales with energy at least as \(E^{n+2}\). The massless \(n\)-particle phase space in equation \eqref{eq:disc}, including the momentum-conserving delta function, scales as \(E^{2n-4}\) in four dimensions. Thus the contribution of \(X=\phi^n\) to the optical theorem is of order
\[
\left(E^{n+2}\right)^2 E^{2n-4}=E^{4n}=s^{2n}
\]
or higher. In particular, \(X=\phi^3\) and \(X=\phi^4\) can contribute only at order \(s^6\) or higher and \(s^8\) or higher, respectively. Hence \(X=\phi^2\) gives the entire coefficient of \(s^4\).

As a result of the above discussion we can rewrite the equation \eqref{eq:disc} as
\begin{multline}
	\label{eq:optical_theorem_leading}
	\Im T_\text{phys}(s,t)
	=\frac{1}{2}\cdot\frac{1}{2!}\int\!\frac{d^3\vec q_1}{(2\pi)^3\,2|\vec q_1|}\,
	\frac{d^3\vec q_2}{(2\pi)^3\,2|\vec q_2|}\,(2\pi)^4
	\delta^{(4)}(p_1+p_2-q_1-q_2)\\
	\times T(p_1,p_2;q_1,q_2)\,T^*(p_3,p_4;q_1,q_2)+\ldots.
\end{multline}
Here $\ldots$ denote contribution of all the other $X$. We integrate over the three-momenta $\vec q_1$ and $\vec q_2$. The Mandelstam variables are defined in terms of the four-momenta $p_i$ according to \eqref{eq:pion_mandelstam_def}, see also \eqref{eq:tu_expressions}. In what follows we will plug the leading term of the universal soft expansion \eqref{eq:USE_leading_term} into the right-hand side of \eqref{eq:optical_theorem_leading} and evaluate the integrals.

\paragraph{Center of mass frame}
To evaluate \eqref{eq:optical_theorem_leading}, we work in the centre-of-mass frame. For massless particles it reads as
\begin{equation}
	\label{eq:COM_frame_1}
	\begin{aligned}
		p_1 &= \frac{\sqrt{s}}{2}\times \{1,0,0,+1\},\\
		p_2 &= \frac{\sqrt{s}}{2}\times \{1,0,0,-1\},\\
		p_3 &= \frac{\sqrt{s}}{2}\times \{1,+\sin\theta,0,+\cos\theta\},\\
		p_4 &= \frac{\sqrt{s}}{2}\times \{1,-\sin\theta,0,-\cos\theta\}.
	\end{aligned}
\end{equation}
From here we get for example
\begin{equation}
	p_1+p_2 = p_3+p_4 = \{\sqrt{s},\, \vec 0\,\}.
\end{equation}

Let us now define the total four-momentum
\begin{equation}
	\label{eq:vector_q}
	q \equiv q_1+q_2.
\end{equation}
Because of the Dirac delta in \eqref{eq:optical_theorem_leading} we conclude that
\begin{equation}
	\vec q =0\qquad\Rightarrow\qquad \vec q_1 = -\vec q_2.
\end{equation}
Because of the same Dirac delta and the mass-shell condition $q_i^2=0$ we also have
\begin{equation}
	q_1^0=|\vec q_1|=\sqrt{s}/2=q_2^0=|\vec q_2|.
\end{equation}
Taking these into account we can write in the spherical coordinates
\begin{equation}
	\label{eq:COM_frame_2}
	q_1=\frac{\sqrt{s}}{2}(1,\sin\theta'\cos\phi',\sin\theta'\sin\phi',\cos\theta'),\qquad
	x'\equiv \cos\theta'.
\end{equation}

The first amplitude appearing in the right-hand side of \eqref{eq:optical_theorem_leading} is described by the following Mandelstam variables
\begin{equation}
	s' \equiv -(p_1+p_2)^2,\qquad
	t' \equiv -(p_1-q_1)^2,\qquad
	u'\equiv -(p_1-q_2)^2.
\end{equation}
Using the explicit expressions \eqref{eq:COM_frame_1} and \eqref{eq:COM_frame_2} we immediately conclude that
\begin{equation}
	\label{eq:Mandelstam_prime}
	s'=s,\qquad
	t'= - \frac{s}{2} \left(1-x'\right),\qquad
	u'= - \frac{s}{2} \left(1+x'\right).
\end{equation}

The second amplitude appearing in the right-hand side of \eqref{eq:optical_theorem_leading} is described by the following Mandelstam variables
\begin{equation}
	s'' \equiv -(p_3+p_4)^2,\qquad
	t'' \equiv -(p_3-q_1)^2,\qquad
	u''\equiv -(p_3-q_2)^2.
\end{equation}
In order to rewrite this expression in a simple form let us consider the scalar product
\begin{equation}
	\vec p_3 \cdot \vec q_1 = |\vec p_3\,| |\vec q_1\,| x'',\qquad x''\equiv \cos\theta''.
\end{equation}
Using the explicit expressions \eqref{eq:COM_frame_1} and \eqref{eq:COM_frame_2} we immediately conclude that
\begin{equation}
	x'' = \sin\theta\sin\theta'\cos\phi'+\cos\theta\cos\theta'.
\end{equation}
In terms of this we can write then
\begin{equation}
	\label{eq:Mandelstam_prime_prime}
	s''=s,\qquad
	t''= - \frac{s}{2} \left(1-x''\right),\qquad
	u''= - \frac{s}{2} \left(1+x''\right).
\end{equation}

Let us now use the Dirac delta in the right-hand side of \eqref{eq:optical_theorem_leading} to remove four integrations. We also switch to the spherical angles of the three-vector $\vec q_1$ defined in \eqref{eq:COM_frame_2}. We get then
\begin{equation}
	\int\!\frac{d^3\vec q_1}{(2\pi)^3\,2|\vec q_1|}\,
	\frac{d^3\vec q_2}{(2\pi)^3\,2|\vec q_2|}\,(2\pi)^4
	\delta^{(4)}(p_1+p_2-q_1-q_2) = \frac{1}{32\pi^2} \int_{-1}^{1}dx'\int_0^{2\pi}d\phi'.
\end{equation}
This relation is derived in detail in general dimensions in appendix A in \cite{Karateev:2019ymz}. Taking this into account we can bring equation \eqref{eq:optical_theorem_leading} in its final form
\begin{equation}
	\label{eq:optical_theorem_spherical}
	\boxed{
	\Im T_{\rm phys}(s,t)
	=\frac{1}{128\pi^2}
	\int_{-1}^{1}dx'\int_0^{2\pi}d\phi'\,
	T_{\rm phys}(s,t')\,T_{\rm phys}(s,t'')^*
	+\ldots .}
\end{equation}

\paragraph{Derivation 1}
Let us now plug \eqref{eq:USE_leading_term} in the right-hand side of \eqref{eq:optical_theorem_spherical}. We get
\begin{equation}
	\label{eq:derivation_1}
		\Im T_{\rm phys}(s,t)
		=\frac{g_2^2}{32\pi^2}
		\int_{-1}^{1}dx'\int_0^{2\pi}d\phi'\,
		\left(s^2+st'+t'{}^2\right)\left(s^2+st''+t''{}^2\right)
		+O(s^5).
\end{equation}
Plugging here the expression \eqref{eq:Mandelstam_prime} and \eqref{eq:Mandelstam_prime_prime}, and performing the straightforward integrals we get
\begin{equation}
	\label{eq:derivation_1_final}
	\Im T_{\rm phys}(s,t)
	=\frac{g_2^2}{960\pi} s^4(83+x^2)
	+O(s^5).
\end{equation}
This is precisely the expression \eqref{eq:USE_imaginary_part_app} once we take into account \eqref{eq:tu_expressions}.

\paragraph{Elastic unitarity}
The integrals in \eqref{eq:optical_theorem_spherical} can be straightforwardly performed using partial amplitudes. As in the main part of the text we can define
\begin{equation}
	\label{eq:partial_amplitude_definition_app}
	T_{\text{phys},\,\ell}(s) \equiv \frac{1}{32\pi} \int_{-1}^{+1} dx \,P_\ell(x)\, T_\text{phys}(s,t(s,x)),
\end{equation}
where $P_\ell(x)$ are the Legendre polynomials. The inverse of this relation gives
\begin{equation}
	\label{eq:partial_amplitude_inverted_app}
	T_{\text{phys}}(s,t(s,x)) = 	16\pi \sum_{\ell=0,2,4,\ldots}
	(2\ell+1) P_\ell(x)\,
	T_{\text{phys},\,\ell}(s).
\end{equation}

Let us now plug \eqref{eq:partial_amplitude_inverted_app} inside \eqref{eq:optical_theorem_spherical}. We get
\begin{multline}
	\label{eq:expression_interm}
	\Im T_{\rm phys}(s,t)
	=
	2 \sum_{\ell=0,2,\ldots}(2\ell+1)T_{\text{phys},\,\ell}(s)\\
	\sum_{\bar\ell=0,2,\ldots}(2\bar \ell+1)T_{\text{phys},\,\bar\ell}(s)^*
	\int_{-1}^{1}dx' P_\ell(x')\int_0^{2\pi}d\phi'\,  P_{\bar \ell}(x'') +\ldots. 
\end{multline}
One can check that
\begin{equation}
	\int_0^{2\pi}d\phi'\,  P_{\bar\ell}(x'') = 2\pi P_{\bar \ell}(x)P_{\bar\ell}(x').
\end{equation}
Orthogonality of the Legendre polynomials also gives
\begin{equation}
	\int_{-1}^{1}dx' P_\ell(x') P_{\bar\ell}(x')=\frac{2}{2\ell+1} \delta_{\ell,\bar\ell}.
\end{equation} 
Plugging these into \eqref{eq:expression_interm} we get
\begin{equation}
	\Im T_{\rm phys}(s,t) =8\pi\sum_{\ell=0,2,\ldots} (2\ell+1) P_\ell(x) \left|T_{\text{phys},\,\ell}(s)\right|^2+\ldots.
\end{equation}
Finally, using \eqref{eq:partial_amplitude_inverted_app} in the left-hand side we conclude that
\begin{equation}
	\label{eq:elastic_unitarity}
	2 \Im T_{\text{phys},\,\ell}(s) = \left|T_{\text{phys},\,\ell}(s)\right|^2+\ldots.
\end{equation}
This is simply the condition of elastic unitarity: whenever only the two-particle state contributes to the right-hand side of \eqref{eq:disc}, the inequality \eqref{eq:non-linear_unitarity_v2} is saturated. The ellipses hide non-elastic terms due to all other states $X$.

\paragraph{Derivation 2}
Let us now use the condition for elastic unitarity \eqref{eq:elastic_unitarity} to derive \eqref{eq:USE_imaginary_part_app}. 

We project the leading term in the universal soft expansion \eqref{eq:USE_leading_term} to partial amplitudes using \eqref{eq:partial_amplitude_definition_app}. We get then
\begin{equation}
	\begin{aligned}
		T_{\text{phys},\,0}(s) &= \frac{5g_2}{48\pi} s^2+O(s^3),\\
		T_{\text{phys},\,2}(s) &= \frac{g_2}{240\pi} s^2+O(s^3),\\
		T_{\text{phys},\,\ell\geq4}(s) &= 0+O(s^3),\\
	\end{aligned}
\end{equation} 
Plugging these into \eqref{eq:elastic_unitarity} we conclude that
\begin{equation}
	\begin{aligned}
		\Im T_{\text{phys},\,0}(s) &= \frac{25g_2^2}{4608\pi^2} s^4+O(s^5),\\
		\Im T_{\text{phys},\,2}(s) &= \frac{g_2^2}{115200\pi^2} s^4+O(s^5),\\
		\Im T_{\text{phys},\,\ell\geq4}(s) &= 0+O(s^5),\\
	\end{aligned}
\end{equation} 
Assembling these expressions into the full amplitude via \eqref{eq:partial_amplitude_inverted_app} we get precisely equation \eqref{eq:derivation_1_final} again.

\subsubsection{Real and imaginary parts in the forward limit}
\label{app:DR_logs}

In appendix \ref{app:sum-rules} we will discuss the sum-rules for the universal soft expansion coefficients $g_2$, $g_3$ and $g_4$. Let us here anticipate the result for the coefficient $g_2$, which simply follows from the assumed leading part in the universal soft expansion \eqref{eq:leading_term} and the dispersion relation \eqref{eq:dispersion_1}. One can write
\begin{equation}
	\label{eq:sum-rule_g2_repeated}
	g_2=
	\frac{1}{\pi}
	\int_0^{+\infty}
	\frac{ds'}{s'^3}\,
	\Im T_\text{phys}(s',0).
\end{equation}
Subtracting $2g_2 s^2$ from both sides of the dispersion relation \eqref{eq:dispersion_1} and using \eqref{eq:sum-rule_g2_repeated} in the right-hand side one gets the following relation
\begin{equation}
	\label{eq:dispersion_relation_improved}
	T(s,0,-s)-2g_2s^2
	=2s^4\int_0^\infty\frac{ds'}{\pi}\,
	\frac{\Im T_\text{phys}(s',0)}{s'^3(s'^2-s^2)}.
\end{equation}
In this dispersion relation we will keep $s$ complex.

In the previous subsection we obtained the imaginary part induced by the leading term in the universal soft expansion \eqref{eq:leading_term}. The result was given in equation \eqref{eq:derivation_1_final}. Let us write it here again in the forward limit $x=1$. One has
\begin{equation}
	\label{eq:imaginary_part}
	\Im T_{\rm phys}(s,0)
	=\frac{7g_2^2}{80\pi} s^4+O(s^5).
\end{equation}
Let us now define the following function
\begin{equation}
	\label{eq:rho_disp_relations}
	\rho(s') \equiv \Im T_\text{phys}(s',0) -  \frac{7g_2^2}{80\pi} {s'}^4.
\end{equation}
Because of equation \eqref{eq:imaginary_part} we conclude that
\begin{equation}
	\label{eq:behaviour}
	\rho(s'+i0) = O({s'}^5).
\end{equation}
Using \eqref{eq:rho_disp_relations} we can rewrite our dispersion relation \eqref{eq:dispersion_relation_improved} as
\begin{equation}
	\label{eq:dispersion_relation_improved_v2}
	T(s,0,-s)-2g_2s^2
	=2s^4\int_0^\infty\frac{ds'}{\pi}\,
	\frac{\rho(s')+ \frac{7g_2^2}{80\pi} {s'}^4}{s'^3(s'^2-s^2)}.
\end{equation}
The integral in this dispersion relation converges at large $s'$ values due to the assumed Froissart-Martin bound.

In what follows we would like to separate the two terms in the integral \eqref{eq:dispersion_relation_improved_v2}. However, the second terms will not give a finite integral by itself at large values of $s'$. We thus, perform the following splitting in the integration region 
\begin{equation}
	\label{eq:dispersion_relation_improved_v3}
	T(s,0,-s)-2g_2s^2
	=2s^4\left(
	\int_0^\epsilon\frac{ds'}{\pi}\,
	\frac{\rho(s')+ \frac{7g_2^2}{80\pi} {s'}^4}{s'^3(s'^2-s^2)}+
		\int_\epsilon^\infty\frac{ds'}{\pi}\,
	\frac{\rho(s')+ \frac{7g_2^2}{80\pi} {s'}^4}{s'^3(s'^2-s^2)}
	\right),
\end{equation}
where $\epsilon>0$. One of the integrals in this expression can be evaluated explicitly
\begin{equation}
	\int_0^\epsilon\frac{ds'}{\pi}\,
	\frac{\frac{7g_2^2}{80\pi} {s'}^4}{s'^3(s'^2-s^2)} = \frac{7g_2^2}{160\pi^2} \log\left(\frac{s^2-\epsilon^2}{s^2}\right),
\end{equation}
where $s$ is complex. We can choose $s$ to be purely imaginary by taking $s=i\sigma$, where $\sigma>0$. We can then rewrite the log above as
\begin{equation}
\begin{aligned}
	\log\left(\frac{s^2-\epsilon^2}{s^2}\right) &= \log\left(\frac{\sigma^2+\epsilon^2}{\sigma^2}\right) \\
	&= -\log\left(\frac{-i\sigma}{\epsilon}\right) -\log\left(\frac{+i\sigma}{\epsilon}\right) 
	+ \log\left(1+\sigma^2/\epsilon^2\right)\\
	&= -\log\left(-s \sqrt{g_2}\right) -\log\left(+s \sqrt{g_2}\right) + \log\left(g_2(\epsilon^2 -s^2)\right)
\end{aligned}
\end{equation}
Plugging this result into \eqref{eq:dispersion_relation_improved_v3} we conclude that
\begin{equation}
	\label{eq:result}
	\boxed{
	T(s,0,-s)-2g_2s^2 =  -\frac{7g_2^2}{80\pi^2} s^4 \left(\log\left(-s \sqrt{g_2}\right) + \log\left(+s \sqrt{g_2}\right) \right) + 2s^4 f_\epsilon(s),
}
\end{equation}
where we have defined
\begin{equation}
	\label{eq:definition_fepsilon}
	f_\epsilon(s) \equiv  \frac{7g_2^2}{160\pi^2} \log\left(g_2(\epsilon^2 -s^2)\right) +
	\int_0^\epsilon\frac{ds'}{\pi}\,
	\frac{\rho(s')}{s'^3(s'^2-s^2)}+\int_\epsilon^\infty\frac{ds'}{\pi}\,
	\frac{\rho(s')+ \frac{7g_2^2}{80\pi} {s'}^4}{s'^3(s'^2-s^2)}.
\end{equation}
Our result \eqref{eq:result} matches precisely the universal soft expansion \eqref{eq:intro_universal_soft_expansion} once we set $t=0$ if we can show that
\begin{equation}
	\label{eq:behaviour_fepsilon}
	f_\epsilon(s) = 2g_4 +O(s),
\end{equation}
where $g_4$ at this point is just some real constant.
We will do that in the reminder of this section. The expression \eqref{eq:result} is valid for any finite $\epsilon>0$. Or in other words it is independent of $\epsilon$. Indeed one can explicitly check that $\frac{\partial}{\partial \epsilon} f_\epsilon(s) =0$.

Let us take \(s\to0\) along a fixed nonreal ray, keeping \(\epsilon>0\) fixed. The first and third terms in \(\eqref{eq:definition_fepsilon}\) are analytic at \(s=0\), with corrections starting at \(O(s^2)\). The second term has a finite limit because \(\rho(s')/s'^5\) is bounded near \(s'=0\) due to \eqref{eq:behaviour}. Its difference from this limit is \(O(s)\). Combining the three terms, we obtain exactly \eqref{eq:behaviour_fepsilon}, where \(g_4\) reads as
\begin{equation}
	\label{eq:sum-rule_g4_another_version}
	2g_4 =  \frac{7g_2^2}{160\pi^2} \log\left(g_2\epsilon^2\right) +
	\int_0^\epsilon\frac{ds'}{\pi}\,
	\frac{\rho(s')}{s'^5}+\int_\epsilon^\infty\frac{ds'}{\pi}\,
	\frac{\rho(s')+ \frac{7g_2^2}{80\pi} {s'}^4}{s'^5}.
\end{equation}
As we can see from this expression, $g_4$ is a finite real number.

We can bring the expression \eqref{eq:sum-rule_g4_another_version} in a simpler form. For that consider the following identity
\begin{equation}
	\label{eq:identity}
	\log\left(g_2\epsilon^2\right) = -2\int_\epsilon^{+\infty} \frac{ds'}{s'\left(1+s'\sqrt{g_2}\right)}+2\log\left(1+\epsilon\sqrt{g_2}\right).
\end{equation}
Taking into account \eqref{eq:identity} and using \eqref{eq:rho_disp_relations} we conclude that the result \eqref{eq:sum-rule_g4_another_version} can be written as
\begin{multline}
	\label{eq:sum-rule_g4_another_version_v1}
	2g_4 = \int_\epsilon^\infty\frac{ds'}{\pi}\,\left(
	\frac{\Im T_\text{phys}(s',0)}{s'^5}- \frac{7g_2^2}{80\pi}\frac{1}{s'\left(1+s'\sqrt{g_2}\right)}\right)\\
	+\int_0^\epsilon\frac{ds'}{\pi}\,
	\frac{\rho(s')}{s'^5}+\frac{7g_2^2}{80\pi^2}\log\left(1+\epsilon\sqrt{g_2}\right).
\end{multline}
Let us now take the limit $\epsilon\to 0$ in this expression. This limit is well-defined in the first term above: because of \eqref{eq:imaginary_part} the whole integrand remains finite at $s'=0$. The second and third terms in \eqref{eq:sum-rule_g4_another_version_v1} simply vanish in this limit. Thus, we obtain that
\begin{equation}
	\label{eq:sum-rule_g4_another_version_v2}
	\boxed{
	g_4 = \frac{1}{2}\int_0^\infty\frac{ds'}{\pi}\,\left(
	\frac{\Im T_\text{phys}(s',0)}{s'^5}- \frac{7g_2^2}{80\pi}\frac{1}{s'\left(1+s'\sqrt{g_2}\right)}\right).
}
\end{equation}

\section{Sum-rules for the universal soft expansion coefficients}
\label{app:sum-rules}

In this appendix we derive the sum-rules for the universal soft expansion coefficients.

In subsection \ref{app:generic_sum-rules} we will work with generic amplitudes and derive the sum-rules for the coefficients $g_2$, $g_3$ and $g_4$ defined in sections \ref{sec:basics} and \ref{sec:observables}. For this purpose we will use the dispersion relations in the form \eqref{eq:dispersion_1} and \eqref{eq:dispersion_2}. These results have been already obtained in appendix F in \cite{Acanfora:2023axz}. We review them here for completeness and provide additional pedagogical details.

In subsection \ref{app:LWC_sum-rules} we will focus on the special case of leading weakly coupled amplitudes and derive the dispersion relations for the coefficients  $g_2^{(0)}$, $g_3^{(0)}$ and $g_4^{(0)}$ defined in section \ref{sec:one_parameter_family}. These sum-rules follow straightforwardly from the generic sum-rules for $g_2$, $g_3$ and $g_4$.

Below we will use the notation of appendix \ref{app:disp_relations}. In particular recall the definition given in equation \eqref{eq:notation_no_u}.

\subsection{Generic amplitude }
\label{app:generic_sum-rules}

\paragraph{Sum-rules for $g_2$.}
Let us now expand both sides of \eqref{eq:dispersion_1} around $s=0$ at order $O(s^2)$ keeping $s$ complex. Using the universal soft expansion \eqref{eq:intro_universal_soft_expansion} in the left-hand side of \eqref{eq:dispersion_1} we immediately obtain the following sum-rule
\begin{equation}
	\label{eq:sum-rule_g2}
	g_2=
	\frac{1}{\pi}
	\int_0^{+\infty}
	\frac{ds'}{s'^3}\,
	\Im T(s'+i0,0).
\end{equation}
We stress that due to \eqref{eq:im_part_forward_behaviour} the integrand in \eqref{eq:sum-rule_g2} remains completely regular at $s'=0$. 

The positivity condition \eqref{eqdefinition_positivity} together with the decomposition into partial amplitudes \eqref{eq:partial_amplitude_inverted} implies in the forward limit that
\begin{equation}
	\Im T(s'+i0,0) \geq 0,\qquad s'\geq 0.
\end{equation}
Using this fact we immediately  obtain from the sum-rule \eqref{eq:sum-rule_g2} the famous result that $g_2>0$.

For later purposes let us subtract $2g_2 s^2$ from both sides of the dispersion relation \eqref{eq:dispersion_1} and use the sum-rule \eqref{eq:sum-rule_g2} in the right-hand side. We get then
\begin{equation}
	\label{eq:g4_temp_1}
	T(s,0)-2g_2s^2
	=2s^4\int_0^\infty\frac{ds'}{\pi}\,
	\frac{\Im T(s'+i0,0)}{s'^3(s'^2-s^2)}.
\end{equation}

\paragraph{Sum-rules for $g_3$.}
Let us now expand both sides of \eqref{eq:dispersion_2} around $s=0$ at order $O(s^2)$ keeping $s$ complex. Using the universal soft expansion  \eqref{eq:intro_universal_soft_expansion} in the left-hand side of \eqref{eq:dispersion_2} together with the sum-rule \eqref{eq:sum-rule_g2} we get
\begin{equation}
	\label{eq:sum-rule_g3}
	g_3=
	\frac{1}{\pi}
	\int_0^{+\infty}
	ds'
	\left(
	\frac{3\,\Im T(s'+i0,0)}{s'^4}
	-
	\frac{2}{s'^3}\,
	\partial_t \Im T(s'+i0,t)\Big|_{t=0}
	\right),
\end{equation}
It is obvious from this sum-rule that the coefficient $g_3$ can be either positive or negative.

\paragraph{Sum-rules for $g_4$.}
In order to derive the sum-rule for the coefficient $g_4$ we need to expand the dispersion relation \eqref{eq:dispersion_1} to the order $O(s^4)$ . However, this must be done carefully, since the naive expansion of the right-hand side will lead to the logarithmic singularity at $s'=0$ since $\Im T(s'+i0,0) = O(s'{}^4)$, see \eqref{eq:soft_behaviour_im} and \eqref{eq:im_part_forward_behaviour}. We do this below in three steps.

The technical part below is very similar to the one of appendix \ref{app:DR_logs}.
We start with the dispersion relation given in equation \eqref{eq:g4_temp_1}.
We split the integral in the right-hand side of \eqref{eq:g4_temp_1} into two regions: $s'\in[0,\epsilon]$ and $s'\in[\epsilon,\infty)$. Here $\epsilon>0$ is some real parameter which we will take to zero in the end of the computation. One has
\begin{equation}
	\label{eq:g4_temp_2}
	T(s,0)-2g_2s^2
	=2s^4\int_0^\epsilon\frac{ds'}{\pi}\,
	\frac{\Im T(s'+i0,0)}{s'^3(s'^2-s^2)}+
	2s^4\int_\epsilon^\infty\frac{ds'}{\pi}\,
	\frac{\Im T(s'+i0,0)}{s'^3(s'^2-s^2)}.
\end{equation}
In order to proceed we keep $s$ purely imaginary, namely
\begin{equation}
	s = i\sigma,\qquad \sigma>0.
\end{equation}
We also assume that $0<\sigma<\epsilon$. 

Let us now simplify the right-hand side of \eqref{eq:g4_temp_2}.
The first term in the right-hand side of \eqref{eq:g4_temp_2} can be then evaluated explicitly by using \eqref{eq:im_part_forward_behaviour}. One has
\begin{equation}
	\label{eq:result_1}
	\begin{aligned}
		2s^4\int_0^\epsilon\frac{ds'}{\pi}\,
		\frac{\Im T(s'+i0,0)}{s'^3(s'^2-s^2)} &= 2\sigma^4\int_0^\epsilon\frac{ds'}{\pi}\,
		\frac{\Im T(s'+i0,0)}{s'^3(s'^2+\sigma^2)}\\
		& = \frac{7g_2^2}{40\pi}\sigma^4 \int_0^\epsilon\frac{ds'}{\pi}\,
		\frac{s'+O({s'}^2)}{s'^2+\sigma^2}\\
		& = \frac{7g_2^2}{80\pi^2}\sigma^4 \log\left(1+\epsilon^2/\sigma^2\right) +O(\sigma^4 \epsilon,\sigma^5).
	\end{aligned}
\end{equation}
The second term in the right-hand side of \eqref{eq:g4_temp_2} can be expanded around small $s=i\sigma$ since we no longer integrate over the divergent point $s'=0$. We have then
\begin{equation}
	\label{eq:result_2}
	2s^4\int_\epsilon^\infty\frac{ds'}{\pi}\,
	\frac{\Im T(s'+i0,0)}{s'^3(s'^2-s^2)} = 2\sigma^4\int_\epsilon^\infty\frac{ds'}{\pi}\,
	\frac{\Im T(s'+i0,0)}{s'^5}+O(\sigma^5).
\end{equation}

Finally, using the universal soft expansion  \eqref{eq:intro_universal_soft_expansion} we can write the left-hand side of \eqref{eq:g4_temp_2} as
\begin{equation}
	\label{eq:result_3}
		T(s,0)-2g_2s^2\Big|_{s=i\sigma}
		=4g_4\sigma^4
		-\frac{7g_2^2}{40\pi^2}\,\sigma^4\log(\sigma\sqrt{g_2})
		+O(\sigma^5).
\end{equation} 
In order to write this expression we have used a simple fact that
\begin{equation}
	\log\left(-i\sigma \sqrt{g_2}\right) + 	\log\left(+i\sigma \sqrt{g_2}\right) = 	2\log\left(\sigma \sqrt{g_2}\right).
\end{equation}

Plugging our results \eqref{eq:result_1}, \eqref{eq:result_2} and \eqref{eq:result_3} into \eqref{eq:g4_temp_2} and dividing by $4\sigma^4$ we finally obtain
\begin{equation}
	g_4 = \frac{7g_2^2}{320\pi^2} \log\left[g_2(\sigma^2 + \epsilon^2)\right]+\frac{1}{2}\int_\epsilon^\infty\frac{ds'}{\pi}\,
	\frac{\Im T(s'+i0,0)}{s'^5}+O(\epsilon,\sigma).
\end{equation}
We can remove the $O(\sigma)$ reminder by taking the $\sigma \to 0$ limit and keeping $\epsilon$ fixed. We get then 
\begin{equation}
	\label{eq:sum-rule_g4_v1}
	g_4 = \frac{7g_2^2}{160\pi^2} \log\left[\epsilon \sqrt{g_2}\right]+\frac{1}{2}\int_\epsilon^\infty\frac{ds'}{\pi}\,
	\frac{\Im T(s'+i0,0)}{s'^5} + O(\epsilon).
\end{equation}
This is the sum-rule for the coefficient $g_4$.

We can further rewrite the sum-rule \eqref{eq:sum-rule_g4_v1} by using the following relation
\begin{equation}
	\label{eq:log_representation}
	\log\left[\epsilon \sqrt{g_2}\right] = -\int_\epsilon^{+\infty} \frac{ds'}{s'\left(1+s'\sqrt{g_2}\right)}+O(\epsilon).
\end{equation}
Combining this expression with \eqref{eq:sum-rule_g4_v1} and taking the limit $\epsilon \to 0$ we finally get
\begin{equation}
	\label{eq:sum-rule_g4}
	g_4 = \frac{1}{2\pi} \int_0^{+\infty} ds'\left(\frac{\Im T(s'+i0,0)}{s'^5}
	-\frac{7g_2^2}{80\pi\,s'\left(1+s'\sqrt{g_2}\right)}
	\right).
\end{equation}
This is exactly the sum-rule we have already derived in equation \eqref{eq:sum-rule_g4_another_version_v2} following slightly different logic.

\subsection{Leading weakly coupled amplitude}
\label{app:LWC_sum-rules}

Let us now focus on the special case when we have a one parameter family of amplitudes $T(s,t,u;\alpha)$ and take the $\alpha\to 0$ limit. Recall the definition of the leading weakly coupled amplitude $T^{(0)}(s,t,u)$ given in equation \eqref{eq:intro_leading}. According to \eqref{eq:leading_amplitude_extra_condition} its imaginary part vanishes in the forward limit in the $0\leq s\leq M_\text{gap}^2$ window.

The universal weakly coupled coefficients are now functions of the coupling $\alpha$, namely $g_n=g_n(\alpha)$.
Recall from section \ref{sec:one_parameter_family} that they have the following behaviour
\begin{equation}
	g_2(\alpha) = g_2^{(0)} \alpha +O(\alpha^2),\qquad
    g_3(\alpha) = g_3^{(0)} \alpha +O(\alpha^2),\qquad
   g_4(\alpha) = g_4^{(0)} \alpha +O(\alpha^2\log\alpha).
\end{equation}
Let us now derive the dispersion relation for the leading weakly coupled coefficients $g_n^{(0)}$ appearing in these expansions.

Taking now the sum-rule \eqref{eq:sum-rule_g2} for $g_2(\alpha)$, dividing it by $\alpha$ and taking the $\alpha\to 0$ limit we get
\begin{equation}
	\label{eq:sum-rule_g2_LWCB}
	g_2^{(0)}=
	\frac{1}{\pi}
	\int_{M_\text{gap}^2}^{+\infty}
	\frac{ds'}{s'^3}\,
	\Im T^{(0)}(s'+i0,0).
\end{equation}
Now the integral starts at $M_\text{gap}^2$ since below this value the leading weakly coupled imaginary part vanishes. Analogously from \eqref{eq:sum-rule_g3} we obtain
\begin{equation}
	\label{eq:sum-rule_g3_WLWCB}
	g_3^{(0)}=
	\frac{1}{\pi}
	\int_{M_\text{gap}^2}^{+\infty}
	ds'
	\left(
	\frac{3\,\Im T^{(0)}(s'+i0,0)}{s'^4}
	-
	\frac{2}{s'^3}\,
	\partial_t \Im T^{(0)}(s'+i0,t)\Big|_{t=0}
	\right),
\end{equation}
Finally, equation \eqref{eq:sum-rule_g4} leads to
\begin{equation}
	\label{eq:sum-rule_g4_WLWCB}
	g_4^{(0)}=\frac1{2\pi}\int_{M_{\rm gap}^2}^{+\infty}\frac{ds'}{s'^5}\,\Im T^{(0)}(s'+i0,0).
\end{equation}
Notice that we have dropped the term proportional to $g_2(\alpha)^2$ in \eqref{eq:sum-rule_g4} since it is sub-leading in $\alpha$.

\paragraph{Dispersion relation}
In the leading weakly coupled regime the dispersion relation \eqref{eq:fixed_t_DR} simplifies particularly. Because of the presence of $M_\text{gap}$ there is no more subtlety with the overlapping cuts. Dividing \eqref{eq:fixed_t_DR} by $\alpha$ and taking the $\alpha\to 0$ limit we simply get
\begin{equation}
	\label{eq:DR_LWCB}
	T^{(0)}(s,t)
	=
	T^{(0)}(-t/2,\,t)
	+
	2\left(s+\tfrac{t}{2}\right)^{2}\int_{M_\text{gap}^2}^{+\infty}\frac{ds'}{\pi}\,
	\frac{\Im T^{(0)}(s'+i0,t)}{\left(s'+\tfrac{t}{2}\right)(s'-s)(s'+s+t)},
\end{equation}
where $t\in(-2M_\text{gap}^2,0]$ and $s$ is complex.

\paragraph{Example}
Consider the following example of the imaginary part of the leading weakly coupled amplitude
\begin{equation}
        \label{eq:imaginary_part_example}
        \Im T^{(0)}(s'+i0,t)=\pi\sum_{J=0,2,\ldots}\sum_{k\geq1}|\lambda_{J,k}|^2P_J\!\left(1+\frac{2t}{m_{J,k}^2}\right)\delta(s'-m_{J,k}^2),\qquad  s'\geq 0,
\end{equation}
where $|\lambda_{J,k}|^2\geq0$, $m_{J,k}>0$, and for each spin $J$ the label $k$ orders the states by mass, $m_{J,1}<m_{J,2}<\ldots$
Using the dispersion relation \eqref{eq:DR_LWCB} we obtain
\begin{multline}
        \label{eq:amplitude_example}
        T^{(0)}(s,t)=T^{(0)}\!\left(-\tfrac t2,t\right)\\
        +\sum_{J=0,2,\ldots}\sum_{k\geq1}|\lambda_{J,k}|^2P_J\!\left(1+\frac{2t}{m_{J,k}^2}\right)\left[\frac{1}{m_{J,k}^2-s}+\frac{1}{m_{J,k}^2+s+t}-\frac{2}{m_{J,k}^2+t/2}\right],
\end{multline}

Let us also use \eqref{eq:imaginary_part_example} in the sum-rules obtained above. We immediately get
\begin{equation}
        \label{eq:sum_rules_narrow}
        \begin{aligned}
                g_2^{(0)}&=\sum_{J=0,2,\ldots}\sum_{k\geq1}\frac{|\lambda_{J,k}|^2}{m_{J,k}^6},\\
                g_3^{(0)}&=\sum_{J=0,2,\ldots}\sum_{k\geq1}\frac{|\lambda_{J,k}|^2}{m_{J,k}^8}\,\big(3-2J(J+1)\big),\\
                g_4^{(0)}&=\frac12\sum_{J=0,2,\ldots}\sum_{k\geq1}\frac{|\lambda_{J,k}|^2}{m_{J,k}^{10}}.
        \end{aligned}
\end{equation}
It is convenient to define
\begin{equation}
        \label{eq:weights_tree}
        w_{J,k}\equiv\frac{|\lambda_{J,k}|^2}{g_2^{(0)}m_{J,k}^6}\geq0.
\end{equation}
From the first line in \eqref{eq:sum_rules_narrow} we conclude that
\begin{equation}
        \sum_{J=0,2,\ldots}\sum_{k\geq1} w_{J,k}=1.
\end{equation}
The parameter $w_{J,k}$ indicates the fraction of $g_2^{(0)}$ that each pole contributes with.

\section{Unitarity: weakly coupled regime of a one-parameter family}
\label{sec:unitarity_weakly_cpoupled_tail}

Let us now discuss the unitarity constraint \eqref{eq:non-linear_unitarity_v2} for the one parameter family of amplitudes in the presence of the series expansion \eqref{eq:intro_amplitude_expansion}.
Plugging \eqref{eq:intro_amplitude_expansion} into \eqref{eq:non-linear_unitarity_v2} we immediately obtain
\begin{equation}
	\label{eq:NLU_weakly_coupled_v2}
	2\, \Im T^{(0)}_\ell(s+i0)
	+  \alpha\left(2\, \Im T^{(1)}_\ell(s+i0)
	-\left|T^{(0)}_\ell(s+i0)\right|^2 \right)
	+ O(\alpha^2) \geq 0,\qquad s>0.
\end{equation}
Two consequences follow from this expression. 

First, for generic values of $s>0$ the leading term in the above equation dominates for $\alpha\ll 1$, so that
\begin{equation}
	\label{eq:positivity_tree_function}
	\Im T^{(0)}_\ell(s+i0) \geq 0,
	\qquad s>0\,.
\end{equation}
Thus, the non-linear unitarity condition \eqref{eq:non-linear_unitarity_v2} simply reduces to a linear constrain: positivity of the imaginary part of the leading partial amplitude. 
In the strict $\alpha\to 0$ limit, the condition \eqref{eq:positivity_tree_function} has to be understood in the sense of distributions. For instance, a tree-level pole at $s=m^2$ gives $\Im T^{(0)}_\ell(s+i0)= \pi r\, \delta(s-m^2)$, where $r$ is some real coefficient describing the residue of the associated pole. Then, the condition \eqref{eq:positivity_tree_function} simply states that the coefficient $r$ is non-negative, $r \geq 0$.

Second, for $s< M_\text{gap}^2$ the first term in \eqref{eq:NLU_weakly_coupled_v2} vanishes, recall equation \eqref{eq:leading_amplitude_extra_condition} and its derivation in appendix \ref{app:analytic_structure_leading_weakly_coupled_amplitudes}. Thus, in this regime we have to keep the second term in equation \eqref{eq:NLU_weakly_coupled_v2}. The unitarity constraint reads then
\begin{equation}
	\label{eq:one_loop_perturbative_unitarity}
	2\,\Im T^{(1)}_\ell(s+i0)
	\geq
	\left|T^{(0)}_\ell(s+i0)\right|^2,
	\qquad
	0<s<M_{\rm gap}^2.
\end{equation}
This is the familiar statement of perturbative unitarity at one loop. Contrary to \eqref{eq:positivity_tree_function} it is a non-linear constraint.

\section{Zeros, resonances and Regge trajectories}
\label{sec:resonances}

In this section we discuss zeros of partial amplitudes and their relation to resonances.

Let us first recall the situation in a gapped theory (see e.g. for a recent discussion \cite{Correia:2025ozf}). We assume that we work with the scattering amplitude of the lightest identical particles with a non-zero mass $\mm$; the definitions of the partial amplitudes in the massive case, of which \eqref{eq:partial_amplitude_definition} and \eqref{eq:partial_waves} are the massless limit, are recalled in appendix~\ref{app:massless_limit}. In this case the following condition holds
\begin{equation}
	\label{eq:elastic_unitarity_gapped}
	|S_\ell(s+i0)|=1,
\end{equation}
in the interval $4\mm^2<s<9\mm^2$, known as the elastic regime, where particle production is kinematically forbidden. In this window $S_\ell(s)$ admits a simple analytic continuation through the elastic cut onto the second sheet. Let us denote the partial amplitude on the second sheet by $S^{II}_\ell(s)$. The analytic continuation is unique and takes the standard form
\begin{equation}
	\label{eq:continuation}
	S^{II}_\ell(s) = \frac{1}{S_\ell(s)}.
\end{equation}
The result \eqref{eq:continuation} is very simple to prove. For completeness we provide the proof of this statement in subsection \ref{app:analytic_continuation_second_sheet}.

\subsection{Analytic continuation of partial amplitudes}
\label{app:analytic_continuation_second_sheet}

Consider the two-to-two scattering of the massive scalar with mass $\mm$. The associated partial amplitude is denoted by $S_\ell(s)$. In the $s$ complex plane it is a multi-valued function of $s$. We can imagine that it is defined on a Riemann surface. One can, however, focus only on one sheet of this Riemann surface. We denote the partial amplitude on this first sheet by $S_\ell^{I}(s)$. We introduce an artificial barrier on the real axis in the ray $s\geq 4\mm^2$. This barrier is called the branch cut, it forbids us to cross it and to move on the other sheet on the Riemann surface.

The partial amplitude on the first sheet is hermitian analytic, namely
\begin{equation}
	S_\ell^{I}(s)^* = S_\ell^{I}(s^*).
\end{equation}
Let us now choose some real value $s_0$ from the following interval
\begin{equation}
	\label{eq:elastic_interval}
	s_0 \in (4\mm^2, 9\mm^2).
\end{equation}
In this interval, the partial amplitude saturates unitarity, namely
\begin{equation}
	\label{eq:elastic_unitarity_gapped_app}
	|S^{I}_\ell(s_0+i0)|=1.
\end{equation}
Combining this fact with hermitian analyticity we conclude that
\begin{equation}
	\label{eq:elastic_unitarity_gapped_app_practical}
	|S^{I}_\ell(s_0+i0)|^2 = S^{I}_\ell(s_0+i0)\,S^{I}_\ell(s_0-i0)=1.
\end{equation}

Since the branch cut is an artificial construction, the partial amplitude $S_\ell(s)$ is completely continues along the cut on the Riemann surface. This continuity is established by the following condition
\begin{equation}
	\lim_{\epsilon\to 0^+} S^{II}_\ell(s_0-i\epsilon) = \lim_{\epsilon\to 0^+} S^{I}_\ell(s_0+i\epsilon).
\end{equation}
This means that the functions approaching the branch cut from two different sheets must have the same value at the cut. Plugging here \eqref{eq:elastic_unitarity_gapped_app_practical} we can rewrite this condition as
\begin{equation}
	S^{II}_\ell(s_0-i0) = \frac{1}{S^{I}_\ell(s_0-i0)}.
\end{equation}
This equation expresses the value of the partial amplitude on the second sheet in terms of the values of the partial amplitude on the first sheet at the same projected point $s_0-i0$. Analogous statement is obtained for the point $s+i0$. To summarize, we get
\begin{equation}
	\label{eq:relation}
	S^{II}_\ell(s_0\pm i0) = \frac{1}{S^{I}_\ell(s_0\pm i0)}.
\end{equation}

Let us now define the following function:
\begin{equation}
	\label{eq:definition_D}
	D(s)
	\equiv
	S^{I}_\ell(s)S^{II}_\ell(s)-1.
\end{equation}
We first consider $D(s)$ in a lower-half-plane neighbourhood of the
elastic interval. Since both $S^{I}_\ell(s)$ and $S^{II}_\ell(s)$ are
analytic there, $D(s)$ is analytic as well. Using~\eqref{eq:relation},
we find
\begin{equation}
	D(s_0-i0)
	=
	S^{I}_\ell(s_0-i0)S^{II}_\ell(s_0-i0)-1
	=
	0.
\end{equation}
Thus, $D(s)$ extends continuously to the elastic interval $s=s_0$ and has the real boundary value zero there, namely $D(s_0) = 0$. By the Schwarz reflection principle, $D(s)$ admits an analytic continuation across the elastic interval. The continued function vanishes on a real segment contained in its domain of analyticity. The identity theorem therefore implies
\begin{equation}
	D(s)=0
\end{equation}
throughout the connected domain in which $D(s)$ is defined. Plugging this result into the definition~\eqref{eq:definition_D}, we finally obtain
\begin{equation}
	\label{eq:analytic_continuation_final_result}
	\boxed{
		S^{II}_\ell(s)
		=
		\frac{1}{S^{I}_\ell(s)}.
	}
\end{equation}

The hermitian analyticity of the second-sheet partial amplitude follows immediately
from this result:
\begin{equation}
	\bigl[S_\ell^{II}(s)\bigr]^*
	=
	\frac{1}{\bigl[S_\ell^{I}(s)\bigr]^*}
	=
	\frac{1}{S_\ell^{I}(s^*)}
	=
	S_\ell^{II}(s^*).
\end{equation}

\subsection{Zeros and resonances}
The zero of the partial amplitude is defined by the condition
\begin{equation}
	\label{eq:zero}
	S_\ell\big(s_{\text{zero}}\big)=0.
\end{equation}
Here \(s_{\text{zero}}\) is a complex number. Since $S_\ell(s)$ is hermitian analytic, zeros come in complex-conjugate pairs: if $s_{\text{zero}}$ is a zero, so is $s^*_{\text{zero}}$. We label each pair by its member in the upper half-plane and decompose its position as
\begin{equation}
	\label{eq:zero_position}
	s_{\text{zero}}
	=
	s_{\text{re}}
	+
	i s_{\text{im}},
	\qquad
	s_{\text{im}}>0.
\end{equation}

The condition \eqref{eq:zero} is equivalent to $T_\ell(s_{\text{zero}})=i$, and its conjugate partner to
\begin{equation}
	\label{eq:conjugate_point}
	S_\ell\big(s^*_{\text{zero}}\big)=0,
	\qquad\text{i.e.}\qquad
	T_\ell\big(s^*_{\text{zero}}\big)=-i .
\end{equation}
The second-sheet amplitude \eqref{eq:continuation} therefore has
a pole at each of the two zeros. We denote the resonance pole
in the lower half-plane by $s_{\text{pole}}$. Since
$s_{\text{zero}}$ labels the zero in the upper half-plane,
equation \eqref{eq:continuation} 
together with hermitian analyticity implies
\begin{equation}
	\label{eq:poles_zeros}
	s_{\text{pole}}
	=
	s_{\text{zero}}^* .
\end{equation}
In terms of the decomposition \eqref{eq:zero_position} the pole position reads
\begin{equation}
	\label{eq:pole_decomposition_real_imaginary_parts}
	s_{\text{pole}}
	=
	s_{\text{re}}
	-
	i s_{\text{im}}.
\end{equation}
It is also standard to parametrize the position of the pole as
\begin{equation}
	\label{eq:definition_mass_width}
	s_{\text{pole}}
	=
	\left(m-\frac{i\Gamma}{2}\right)^2,
\end{equation}
where $m$ and $\Gamma$ are referred to as the mass and the width of the resonance.

\paragraph{The CDD factor}
The pair of zeros can be factored out from the partial amplitude. In the upper half-plane we write
\begin{equation}
	\label{eq:zero_factorization}
	S_\ell(s)
	=
	\frac{s-s_{\text{zero}}}{s-s^{*}_{\text{zero}}}\;
	\hat S_\ell(s),
	\qquad \Im s>0,
\end{equation}
where the new partial amplitude $\hat S_\ell(s)$ remains finite and non-vanishing at $s=s_\text{zero}$. In the lower half-plane the factorization follows by hermitian analyticity: the prefactor is replaced by its reflection $(s-s^{*}_{\text{zero}})/(s-s_{\text{zero}})$, which vanishes at $s^{*}_{\text{zero}}$, and $\hat S_\ell(s)$ is regular and non-vanishing there as well.
Evaluating the absolute value of \eqref{eq:zero_factorization} on the upper edge of the real axis, where the first factor has unit modulus, we immediately conclude that
\begin{equation}
	\label{eq:unitarity_after_factorization}
	|\hat S_\ell(s+i0)| = |S_\ell(s+i0)|.
\end{equation}
The factor in the right-hand side of \eqref{eq:zero_factorization} is called the Castillejo--Dalitz--Dyson (CDD) factor \cite{Castillejo:1955ed}. Let us define
\begin{equation}
	\label{eq:CDD_factor}
	F^{\rm CDD}_\ell(s) \equiv
	\frac{s-s_{\text{zero}}}{s-s^{*}_{\text{zero}}}
	=
	1-\frac{2i\, s_{\text{im}}}{s-s_{\text{re}}+i\, s_{\text{im}}},
	\qquad \Im s>0 .
\end{equation}

\paragraph{Narrow resonances}
It is useful to single out narrow resonances, which are characterized by the hierarchy
\begin{equation}
	\label{eq:hierarchy_narrow_resonance}
	0<s_{\text{im}}\ll s_{\text{re}}.
\end{equation}
This hierarchy means that the first-sheet zero lies slightly above the real axis. In the regime \eqref{eq:hierarchy_narrow_resonance}, we can invert \eqref{eq:definition_mass_width} and obtain
\begin{equation}
	\label{eq:narrow_criterion}
	m^2\simeq s_{\text{re}},
	\qquad
	\Gamma\simeq
	\frac{s_{\text{im}}}{\sqrt{s_{\text{re}}}}.
\end{equation}
Resonances which do not obey the hierarchy \eqref{eq:hierarchy_narrow_resonance} will be referred to as broad resonances. It is also useful to write the CDD factor for narrow resonances. Plugging \eqref{eq:narrow_criterion} into \eqref{eq:CDD_factor} we get
\begin{equation}
	\label{eq:CDD_factor_narrow}
	F^{\rm CDD}_\ell(s) \approx
	1-\frac{2i\, m\Gamma}{s-m^2+i\, m\Gamma}.
\end{equation}
This makes contact with the famous Breit--Wigner narrow resonance approximation. In our language it says that a partial amplitude containing a narrow zero, see \eqref{eq:zero_factorization}, is approximated in the vicinity of the resonance by the CDD factor \eqref{eq:CDD_factor_narrow}, up to a slowly varying background $\hat S_\ell(s)$. The interacting part of \eqref{eq:CDD_factor_narrow} is the standard Breit--Wigner partial amplitude $T^\text{BW}_\ell(s)$ defined as
\begin{equation}
	\label{eq:Breit_Wigner}
	T^\text{BW}_\ell(s) \equiv  \frac{2\, m\Gamma}{m^2-s-i\, m\Gamma}.
\end{equation}

\paragraph{Massless case}
For massless external particles ${\bf m}=0$ we do not have the luxury of having an elastic regime: particle production starts already at zero energy. As a result, the continuation \eqref{eq:continuation} to the second sheet and the relation \eqref{eq:poles_zeros} become approximate. The zeros of $S_\ell(s)$, however, remain well-defined, and so does the factorization \eqref{eq:zero_factorization}: it relies only on analyticity and, due to \eqref{eq:unitarity_after_factorization}, it preserves the unitarity condition \eqref{eq:nonLinear_unitarity} exactly. In the massless case we therefore adopt the first-sheet zeros, labelled by their upper-half-plane member, as the primary definition of resonances, and use \eqref{eq:poles_zeros} as an approximate relation which assigns them masses and widths.

\subsection{Regge trajectories}

In general, the partial amplitudes contain zeros for every value of the angular momentum $\ell$, and several zeros can be present at a given $\ell$. It is therefore useful to refine the notation: a generic zero will be denoted by $s_{\text{zero},\,\ell,\,n}$, where the subscript \(\ell\) indicates the angular momentum of the partial wave, while \(n=1,2,3,\ldots\) labels different zeros of the same partial wave. The same subscripts will be attached to the derived quantities, such as $s_{\text{pole},\,\ell,\,n}$, $m_{\ell,\,n}$ and $\Gamma_{\ell,\,n}$. We will now explain that the zeros with different values of $\ell$ organize themselves into families, called the Regge trajectories.

So far we have worked with the partial amplitudes \(S_\ell(s)\) defined at integer angular momenta \(\ell=0,2,4,\ldots\). One can, however, analytically continue them to complex angular momentum. We denote this continuation by
\begin{equation}
	\label{eq:analytic_continuation}
	S_\ell(s)
	\quad \underset{\text{analytic continuation}}{\longrightarrow} \quad
	S(s,J),
\end{equation}
where both \(J\) and \(s\) are complex variables. At integer angular momentum the continuation obeys
\begin{equation}
	\label{eq:condition_analytic_continuation}
	S\left(s,J=\ell\right)=S_\ell(s),
	\qquad
	\ell=0,2,4,\ldots .
\end{equation}
Thus \(S(s,J)\) agrees with the usual partial amplitude at integer \(J=\ell\), but it is also defined away from integer angular momenta.

In practice, this analytic continuation is constructed using the Froissart--Gribov formula \cite{Gribov:2003nw}, see also \cite{Correia:2020xtr, Acanfora:2023axz} for a recent discussion,
\begin{equation}
	\label{eq:Froissart-Gribov}
	S(s,J)
	\equiv
	1
	+
	\frac{i}{4\pi^2 s}
	\int_0^\infty dt\,
	Q_J\left(1+\frac{2t}{s}\right)
	\operatorname{Disc}_t T(s,t),
	\qquad \Re J >J_0(s),
\end{equation}
where $Q_J(x)$ is the Legendre function of the second kind, the discontinuity in $t$ is defined as in \eqref{eq:disc_def} at fixed $s+i\epsilon$. Since $Q_J(1+2t/s)\sim t^{-J-1}$ while $|T(s,t)|\lesssim |t|^{J_0(s)}$, with $J_0(s)$ the Regge exponent at momentum transfer $s$, assumed finite, the integral converges for $\Re J>J_0(s)$ and reproduces the partial amplitudes with even $\ell>J_0(s)$, which are fully determined by $\operatorname{Disc}_t T$. When two subtractions suffice, $J_0(s)<2$ (as for $s\leq 0$ by \eqref{eq:polynomial_boundedness}), this includes all even $\ell\geq 2$, while the $\ell=0$ amplitude receives in addition the subtraction constant. We assume that this persists for all $s>0$: $S(s,J)$ continues meromorphically in $J$ past $\Re J=J_0(s)$, its values at even $J\geq 2$ are the physical partial amplitudes, and $\ell=0$ is not part of the continuation. In Regge language, all even-spin resonances with $\ell\geq 2$ lie on Regge trajectories, while spin-zero resonances need not.

We can now define the Regge trajectories. Suppose that the amplitude \(T(s,t)\) is known, for instance as the output of the primal \(S\)-matrix bootstrap method of \cite{Paulos:2017fhb}. We can then compute \(S(s,J)\) from \eqref{eq:Froissart-Gribov} and study its zeros, namely the solutions of
\begin{equation}
	\label{eq:Regge_equation}
	S(s,J)=0.
\end{equation}
We denote connected families of solutions by
\begin{equation}
	\label{eq:solutions_Regge}
	J=J_i(s),
\end{equation}
where \(i=1,2,3,\ldots\) labels different families. These connected families are called the Regge trajectories.\footnote{By Regge trajectories one usually means families of resonance poles on the second sheet. For explicit unitary amplitudes with such second-sheet trajectories, see~\cite{deRham:2026lvc}. Here we follow instead the zeros of $S(s,J)$ on the first sheet. As discussed above, zeros and resonance poles are related via \eqref{eq:poles_zeros}, and we will therefore refer to the families of zeros as Regge trajectories as well.} At integer angular momentum \(J=\ell\), they pass through the zeros of the ordinary partial amplitudes,
\begin{equation}
	\ell=J_i\left(s_{\text{zero},\,\ell,\,n} \right),
\end{equation}
for the appropriate value of \(n\).

Thus the analytic continuation in \(J\) tells us how to group the discrete zeros \(s_{\text{zero},\,\ell,\,n}\): zeros which lie on the same connected branch \(J_i(s)\) are assigned to the same Regge trajectory. In practice, for the purposes of this work, it will be enough to follow these branches at real non-integer values of \(J\).

\subsection{Zeros in the weakly coupled regime}
\label{sec:motion_zeros_weak_coupling}

Let us follow a zero $s_{\rm zero}(\alpha)$ of
$S_\ell(s;\alpha)$ as $\alpha$ varies, leaving the labels
$\ell$ and $n$ implicit. Various zeros can have different behavior in the $\alpha\to 0 $ limit. Some can move to infinity, e.g. $s_{\rm zero}(\alpha)\sim 1/\alpha$ and will not play any role in the current discussion. Some zeros converge to a finite point, generically in the upper complex plane. In what follows we will investigate in detail such zeros. They can be written as
\begin{equation}
	\label{eq:zero_trajectory_expansion}
	s_{\rm zero}(\alpha)
	=
	s_{\rm zero}(0)
	+\alpha\,s_{\rm zero}'(0)
	+O(\alpha^2),
\end{equation}
where $s_{\rm zero}(0)$ denotes the finite limiting position of the zero. 
Furthermore, we will focus on the zeros which approach the positive real
axis, namely those for which
\begin{equation}
	\label{eq:zero_trajectory_real_endpoint}
	s_{\rm zero}(0)=m^2,
	\qquad m^2>0.
\end{equation}
For these zeros, the expansion becomes
\begin{equation}
	\label{eq:zero_family_aproachin_real_axis}
	s_{\rm zero}(\alpha)
	=
	m^2+\alpha\,s_{\rm zero}'(0)+O(\alpha^2).
\end{equation}
For latter purposes let us also introduce the following notation
\begin{equation}
	\label{eq:definition_residue}
	r \equiv 2\,\Im s_{\rm zero}'(0).
\end{equation}

\paragraph{Appearance of poles: part 1.}
The zero condition \eqref{eq:zero} is assumed to hold for every $\alpha>0$ along the trajectory $s_{\rm zero}(\alpha)$:
\begin{equation}
	S_\ell(s_{\rm zero}(\alpha);\alpha)=0.
\end{equation}
Using \eqref{eq:partial_waves}, we obtain
\begin{equation}
	T_\ell(s_{\rm zero}(\alpha);\alpha)=i.
\end{equation}
Thus the interacting partial amplitude remains of order one at the zero, even as $\alpha\to0$. Naively using the expression \eqref{eq:intro_leading} along this trajectory would give
\begin{equation}
	T_\ell^{(0)}(s_{\rm zero}(0))
	\stackrel{\text{naively}}{=}
	\lim_{\alpha\to0^+}
	\frac{T_\ell(s_{\rm zero}(\alpha);\alpha)}{\alpha}
	=
	\lim_{\alpha\to0^+}\frac{i}{\alpha} = \infty.
\end{equation}
As we can see something special is happening with the leading part of the scattering amplitude. In fact it develops a pole. We will derive this carefully in the next paragraph.

Also notice, in the above equation the first equality is not justified: the leading partial amplitude is defined by a limit at fixed $s$, whereas here the evaluation point moves with $\alpha$. The weak-coupling expansion therefore cannot be used uniformly near the moving zero; a perturbative description of this region requires a resummation. We will not perform this resummation explicitly. In the next paragraph we will use the CDD factorization \eqref{eq:zero_factorization}, which encodes the zero exactly and allows us to study its contribution without expanding near it.

\paragraph{Appearance of poles: part 2.}
Recall the zero factorization \eqref{eq:zero_factorization}. For the one-parameter family of amplitudes, it reads
\begin{equation}
	\label{eq:zero_factorization_family}
	S_\ell(s;\alpha)
	=
	F^{\rm CDD}_\ell(s;\alpha)\,
	\hat S_\ell(s;\alpha),
\end{equation}
where
\begin{equation}
	\label{eq:CDD_factor_familu}
	F^{\rm CDD}_\ell(s;\alpha)
	\equiv
	\frac{s-s_{\rm zero}(\alpha)}
	{s-s_{\rm zero}(\alpha)^*}.
\end{equation}

We focus on the zero trajectories approaching the positive real axis, as specified in \eqref{eq:zero_family_aproachin_real_axis}. All expansions below are taken at fixed $s$ in the upper half-plane. Analogously to \eqref{eq:partial_waves}, we write
\begin{equation}
	\label{eq:expansion_1}
	\hat S_\ell(s;\alpha)
	=
	1+i\hat T_\ell(s;\alpha)
	=
	1+i\alpha\hat T_\ell^{(0)}(s)+O(\alpha^2),
\end{equation}
where
\begin{equation}
	\hat T_\ell^{(0)}(s)
	\equiv
	\lim_{\alpha\to0}
	\alpha^{-1}\hat T_\ell(s;\alpha).
\end{equation}
Recall also that
\begin{equation}
	\label{eq:expansion_2}
	S_\ell(s;\alpha)
	=
	1+i\alpha T_\ell^{(0)}(s)+O(\alpha^2).
\end{equation}
Expanding the CDD factor around $\alpha=0$, we obtain
\begin{equation}
	\label{eq:expansion_3}
	F^{\rm CDD}_\ell(s;\alpha)
	=
	1-\frac{2i\alpha\,s_{\rm im}'(0)}{s-m^2}
	+O(\alpha^2).
\end{equation}

Substituting \eqref{eq:expansion_1}, \eqref{eq:expansion_2} and \eqref{eq:expansion_3} into \eqref{eq:zero_factorization_family}, the constant terms cancel. Dividing by $\alpha$, taking the limit $\alpha\to0$ and using the notation \eqref{eq:definition_residue}, we find
\begin{equation}
	\label{eq:appearance_pole}
	T_\ell^{(0)}(s)
	=
	-\frac{r}{s-m^2}
	+\hat T_\ell^{(0)}(s).
\end{equation}
The remaining leading amplitude $\hat T_\ell^{(0)}(s)$ is regular at $s=m^2$ by construction. For non-zero $r$, equation~\eqref{eq:appearance_pole} therefore exhibits a simple pole in the leading partial amplitude, with mass $m$ and the pole residue $r$. Both parameters are determined by the zero trajectory through \eqref{eq:zero_trajectory_real_endpoint} and \eqref{eq:definition_residue}.

Near the pole the leading absorptive part is therefore
\begin{equation}
	\begin{aligned}
		\Im T_\ell^{(0)}(s+i0) &=
		-\Im\frac{r}{s-m^2+i0}+\Im\hat T_\ell^{(0)}(s+i0)\\
		&=
		\pi r\,\delta(s-m^2)+\Im\hat T_\ell^{(0)}(s+i0),
		\qquad s\sim m^2,
	\end{aligned}
\end{equation}
where $\Im \hat T^{(0)}_\ell$ now denotes the remainder free of poles, and only contains a multiparticle threshold contribution of fermions $\psi$. This expression describes one particular zero. In general, each partial amplitude may contain several zeros, labelled by $n$. Extracting all of them leads to
\begin{equation}
	\Im T_\ell^{(0)}(s+i0)
	=
	\sum_n \pi r_{\ell,n}\,
	\delta(s-m_{\ell,n}^2)
	+\Im\hat T_\ell^{(0)}(s+i0),
	\qquad s>0\,.
\end{equation}

At small but nonzero $\alpha$, the associated narrow resonances describe unstable particles which can decay into massless scalars. As $\alpha\to0$, their widths vanish. In the particle interpretation of this limit, these resonances become stable particles, whose exchange is represented by the real-axis poles of the leading amplitude in \eqref{eq:appearance_pole}. The asymptotic particle spectrum of the limiting theory is therefore enlarged: its asymptotic Hilbert space must include the stable one-particle states associated with these resonances.

\section{The left boundary in LWCB}
\label{app:left_boundary}

In this section, we analyze further what happens from the derivative left kink to the upper left kink. In subsection~\ref{app:kink_from_spectrum}, we give an independent and indirect measure of the kink position, using the extremal spectrum along region III; the direct and the indirect measures are compatible (see figure~\ref{fig:kink_estimation}), giving stronger evidence that the mechanism responsible for this kink, outlined in section~\ref{sec:amplitudes_boundary_weakly_coupled}, is the correct one. In subsection~\ref{app:corner}, we discuss how the amplitude departs on the left from the upper kink; we give a prediction of the spectrum saturating the amplitude using analytic bootstrap methods. 

\subsection{The derivative left kink in LWCB}
\label{app:kink_from_spectrum}

\begin{figure}[h]
	\centering
	\includegraphics[width=0.48\textwidth]{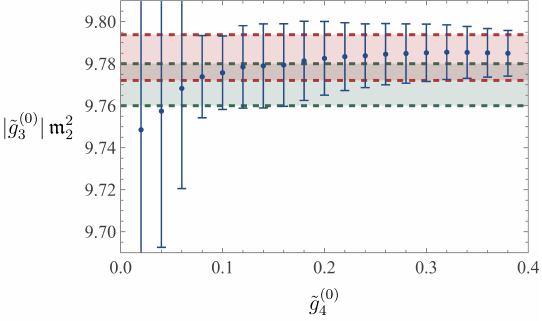}
	\hfill
	\includegraphics[width=0.48\textwidth]{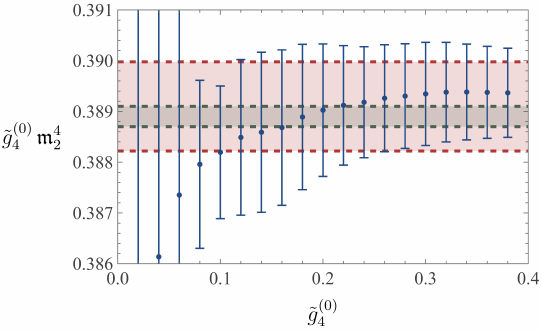}
	\caption{Rescaled mass of the spin-2 resonance as a function of $\tilde g_4^{(0)}$ along the left boundary of figure~\ref{fig:LWC_intro}, with $\mgap=1$. The vertical axes are $|\tilde g_3^{(0)}|\mathfrak m_2^2$ and $\tilde g_4^{(0)}\mathfrak m_2^4$, both constant in region III. The errors come from fluctuations in $N_{\rm max}$. The red band is a constant fit to the blue data and gives \eqref{eq:kinkpos_fit_result}. The green band is the direct extraction from the boundary in figure~\ref{fig:kink} and gives \eqref{eq:derivative_kink}.}
	\label{fig:kink_estimation}
\end{figure}

In region III the combinations $a_J=|\tilde g_3^{(0)}|\mathfrak m_J^2$ and $\tilde g_4^{(0)}\mathfrak m_J^4$ are constant along the boundary, see section~\ref{sec:amplitudes_boundary_weakly_coupled}. At the derivative kink the spin-2 resonance reaches the gap, \eqref{eq:saturation_mass_gap}. Together these give an independent determination of the position of the derivative kink. Figure~\ref{fig:kink_estimation} shows the two combinations for $J=2$ along the boundary. With $\mgap=1$, their plateau values in region III give\footnote{The error bars are obtained as follows. For each value of $\tilde g_4^{(0)}$ we extract the position of the lightest spin-2 resonance at every $N_{\max}\geq 8$. We take the mean over $N_{\max}$ as the central value and the standard deviation over $N_{\max}$ as the raw error. To reduce point-to-point fluctuations of the raw error, at each $\tilde g_4^{(0)}$ we replace it with the geometric mean of the raw errors at the current value and at the previous $8$ values of $\tilde g_4^{(0)}$ (a trailing window of $9$ points, with fewer at the beginning of the range). The plateau value, shown as a red band, comes from a constant fit to all the points weighted by the smoothed error bars, and its uncertainty is the error on the fit parameter.}
\begin{equation}
	\text{derivative kink from figure~\ref{fig:kink_estimation}:}\qquad
	\left(\tilde g_3^{(0)},\tilde g_4^{(0)}\right)^{\rm kink} = (-9.78 \pm 0.01,\,0.389 \pm 0.001),
	\label{eq:kinkpos_fit_result}
\end{equation}
which agrees within errors with the direct determination \eqref{eq:derivative_kink}.

\subsection{The boundary near the top left kink in LWCB}
\label{app:corner}

In this appendix we compute how the boundary of figure~\ref{fig:LWC_intro} leaves the top left gap kink $(\tilde g_3^{(0)},\tilde g_4^{(0)})=(-|v|,\tfrac12)$, with $|v|$ given in \eqref{eq:value_v}, into region IV. We compute the slope $d\tilde g_3^{(0)}/d\tilde g_4^{(0)}$ and the rate $d\mathfrak m_J^2/d\tilde g_4^{(0)}$ at which each resonance leaves the gap. Both follow from first-order perturbation theory around the amplitude at this kink, using only crossing symmetry and positivity, and both come out in closed form. Throughout this appendix we set $\mgap=1$.

\paragraph{The amplitude at the top left kink.}
We work in units of $M$ and normalise $T^{(0)}(s,t,u)$ so that $\mathfrak g_2^{(0)}=1$; then $\tilde g_n^{(0)}=\mathfrak g_n^{(0)}$, see \eqref{eq:definition_tilded_observables}, are the coefficients of its low-energy expansion \eqref{eq:intro_universal_soft_expansion} in these units. The amplitude at the top left kink is \eqref{eq:amplitudes_region_II} at $\tilde g_3^{(0)}=-|v|$, the infinite spin tower without its spin-0 part. With $\sigma_2\equiv\mathfrak s^2+\mathfrak t^2+\mathfrak u^2$ and $\sigma_3\equiv\mathfrak s\mathfrak t\mathfrak u$, we write it as
\begin{equation}
	\label{eq:corner_amp}
	T_{\rm c}(s,t,u)\equiv T_{II}^{(0)}(s,t,u)\bigg|_{\tilde g_3^{(0)}=-|v|}=\frac{\sigma_2-|v|\,\sigma_3}{(1-\mathfrak s)(1-\mathfrak t)(1-\mathfrak u)}\,. 
\end{equation}
All its resonances sit at the gap. 
The residue of the s-channel pole $T_{\rm c}(s,t,u)\sim R(x_c)/(1-\mathfrak s)$, where the cosine of the scattering angle is $x_c=1+2\mathfrak t$, and
\begin{equation}
	\label{eq:corner_residue}
	R(x_c)=\sum_{\text{even }J}|\tilde\lambda_J|^2P_J(x_c)=\frac{4\,(Lx_c^2-9L+6)}{(4L-3)(x_c^2-9)}\,,\qquad L\equiv\ln 2\,,
\end{equation}
whose Legendre coefficients (defined in \eqref{eq:app_weight}) are the residues: $|\tilde\lambda_0|^2=0$ and, for even $J\geq2$, $|\tilde\lambda_J|^2=\frac{4(2J+1)}{3}\,Q_J(3)/\big(\tfrac12-\tfrac23L\big)$, with $Q_J$ the Legendre function of the second kind. At the kink there is thus a single state of each even spin $J\geq2$, at the gap, and we label it by its spin, $\tilde\lambda_J\equiv\tilde\lambda_{J,1}$.

\paragraph{First-order deformation.}
Let $\delta\equiv\tfrac12-\tilde g_4^{(0)}$ and follow the boundary into region IV, $T^{(0)}(s,t,u)=T_{\rm c}(s,t,u)+\delta\,T_1(s,t,u)+O(\delta^2)$. The spectrum moves as
\begin{equation}
	\label{eq:corner_spectrum_deform}
	\mathfrak m_J^2=1+\delta\,\gamma_J + O(\delta^2)\,,\qquad |\tilde\lambda_J|^2\to|\tilde\lambda_J|^2\,(1+\delta\,q_J) + O(\delta^2)\,,
\end{equation}
where $\gamma_J$ and $q_J$ are the first-order changes of the mass and of the residue of each pole. The gap assumption imposes $\gamma_J\geq0$, so that no pole appears below it. We assume that no resonance appears away from the gap at this order.\footnote{This is also motivated by the numerics which favor a single trajectory. If it is not satisfied the slope obtained below would be a lower bound. Note that a second resonance of spin $J$ appearing at the gap with a residue of order $\delta$ is contained in our assumptions.} Expanding $\frac{|\tilde\lambda_J|^2P_J(1+2\mathfrak t/\mathfrak m_J^2)}{(\mathfrak m_J^2-\mathfrak s)}$ to leading order in $\delta$, we get for $T_1$ close to $\mathfrak s=1$ 
\begin{equation}
	\label{eq:T1_poles}
	\begin{split}
		T_1(s,t,u)&\underset{\mathfrak s\sim 1}{\sim}-\frac{\gamma(x_c)}{(1-\mathfrak s)^2}+\frac{dR(x_c)-(x_c-1)\,\gamma'(x_c)}{1-\mathfrak s}\,,\\
		\gamma(x_c)&\equiv\sum_J|\tilde\lambda_J|^2\gamma_J\,P_J(x_c)\,,\qquad dR(x_c)\equiv\sum_J|\tilde\lambda_J|^2q_J\,P_J(x_c)\,:
	\end{split}
\end{equation}
the mass shifts produce a double pole, the residue shifts a simple one. To write the most general form of the first order amplitude $T_1(s,t,u)$, we use that it is a meromorphic function, that it is crossing symmetric, its only poles are at $\mathfrak s,\mathfrak t,\mathfrak u=1$ and are at most double, and $T_1(s,t,u)=o(\mathfrak s^2)$ at fixed $\mathfrak t$ by the twice-subtracted dispersion relation. Hence
\begin{equation}
	\label{eq:T1_rational}
	T_1(s,t,u)=\frac{N}{(1-\mathfrak s)^2(1-\mathfrak t)^2(1-\mathfrak u)^2}\,,\qquad N=n_0+n_2\,\sigma_2+n_3\,\sigma_3+n_{22}\,\sigma_2^2+n_{23}\,\sigma_2\sigma_3\,,
\end{equation}
and $N$ is the most general symmetric polynomial of the allowed degree, up to a constant, which does not concern us here ($\sigma_3^2$ differs from a combination of the monomials in $N$ by a constant in $T_1(s,t,u)$, and is thus not included). Crossing symmetry thus reduces the infinitely many unknowns $\gamma_J$, $q_J$ to the five coefficients of $N$.

We denote by $d\mathfrak g_2^{(0)}$, $d\mathfrak g_3^{(0)}$, $d\mathfrak g_4^{(0)}$ the change of the low-energy coefficients.
Four linear conditions fix four of the five coefficients: $d\mathfrak g_2^{(0)}=0$ (normalisation), $d\mathfrak g_4^{(0)}=-1$ (definition of $\delta$), $(\gamma)_{\ell=0}=0$ (there is no spin-0 resonance at the top left kink whose mass could move) and $(dR)_{\ell=0}=0$ (the amplitudes are scalarless), where $(f)_{\ell}\equiv\tfrac{2\ell+1}{2}\int_{-1}^{1}dx_c\,P_\ell(x_c)f(x_c)$ denotes the projection to fixed spin. One parameter remains, which we take to be the mass shift of the spin-2 resonance, $\gamma_2$. Along this family
\begin{equation}
	\label{eq:corner_family}
	\begin{split}
		\frac{d\tilde g_3^{(0)}}{d\delta}&=-S+\frac{12\,(13L-9)^2}{(4L-3)(144L^2-221L+84)}\,\gamma_2\approx-11.265+21.457\,\gamma_2\,,\\
		\gamma_J&=1+\big(\gamma_J^{\rm c}-1\big)(1-\gamma_2)\,,
	\end{split}
\end{equation}
where $S$ and $\gamma_J^{\rm c}$ are given in \eqref{eq:corner_slope_exact} and \eqref{eq:corner_masses}. The end point $\gamma_2=1$ is the uniform rescaling of $T_{\rm c}(s,t,u)$, $\gamma_J=1$ for all $J$, which runs along the scale-invariant parabola $\tilde g_3^{(0)}=-|v|\sqrt{2\tilde g_4^{(0)}}$, see also section~\ref{sec:rescaling_symmetry}. Since the coefficient in front of $\gamma_2$ is positive and $\gamma_2\geq0$, the boundary, which minimises $\tilde g_3^{(0)}$, sits at $\gamma_2=0$: the spin-2 resonance stays at the gap, as observed in figure~\ref{fig:m2m4vsg4weak}.

\begin{figure}
	\centering
\includegraphics[width=0.67\textwidth]{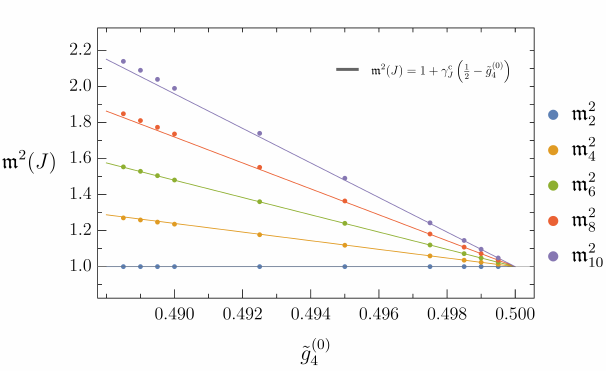}
	\caption{Masses of the bound states close to the top left kink, at $N_{\rm max}=14$, with $\mgap=1$. Lines: the first-order result \eqref{eq:corner_masses}, $\mathfrak m_J^2=1+\gamma_J^{\rm c}\,\delta$ with $\delta=\tfrac12-\tilde g_4^{(0)}$.}
	\label{fig:corner_masses}
\end{figure}

\paragraph{Results for the boundary.}
At $\gamma_2=0$ everything is fixed. The slope of the boundary at the top left kink is
\begin{equation}
	\label{eq:corner_slope_exact}
	\frac{d\tilde g_3^{(0)}}{d\tilde g_4^{(0)}}\Big|_{\tilde g_4^{(0)}\to\frac12^-}=S=\frac{6\,(288L^3-248L^2-79L+78)}{(4L-3)(144L^2-221L+84)}\approx+11.265\,,
\end{equation}
and the mass-shift function is
\begin{equation}
	\label{eq:corner_sigma}
	\begin{split}
		\gamma(x_c)&=b_0+b_1\Big[\frac1{3-x_c}+\frac1{3+x_c}\Big]+b_2\Big[\frac1{(3-x_c)^2}+\frac1{(3+x_c)^2}\Big]\,,\\
		b_1&=\frac{-4\,(36L-25)}{144L^2-221L+84}\,,\qquad b_2=\frac{-16\,(13L-9)}{144L^2-221L+84}\,,
	\end{split}
\end{equation}
where $b_0$ is fixed by $(\gamma)_{\ell=0}=0$ and does not enter below. Projecting on Legendre polynomials, with $\int_{-1}^{1}dz\,P_J(z)/(3-z)=2Q_J(3)$ and $\int_{-1}^{1}dz\,P_J(z)/(3-z)^2=-2Q_J'(3)$, and dividing by $|\tilde\lambda_J|^2$, 
\begin{equation}
	\label{eq:corner_masses}
	\frac{d\mathfrak m_J^2}{d\tilde g_4^{(0)}}\Big|_{\tilde g_4^{(0)}\to\frac12^-}=-\gamma_J^{\rm c}\,,\qquad
	\gamma_J^{\rm c}=\frac{3-4L}{4}\Big[b_1-b_2\,\frac{Q_J'(3)}{Q_J(3)}\Big]\,.
\end{equation} 
Since $Q_J'(3)/Q_J(3)\simeq-(J+1)/\sqrt8$ at large $J$, the Regge trajectory is asymptotically linear close to the top left kink, $\gamma_J^{\rm c}\approx11.98\,(J-2)$. The numerics agree, close to $\tilde g_4^{(0)}=1/2$, the extracted spectrum matches \eqref{eq:corner_masses}, see figure~\ref{fig:corner_masses}.

Similarly, the residue shifts follow from the simple pole of \eqref{eq:T1_rational}. The function $dR(x_c)$ has poles of order up to three at $x_c=\pm3$, $dR(x_c)=c_0+\sum_{k=1}^{3}c_k\big[(3-x_c)^{-k}+(3+x_c)^{-k}\big]$ with $c_1=\frac{-4\,(432L^2-650L+243)}{(4L-3)(144L^2-221L+84)}$, $c_2=-2b_2$, $c_3=4b_2$, and projecting as above
\begin{equation}
	\label{eq:corner_residues}
	q_J=\frac{3-4L}{4}\Big[c_1-c_2\,\frac{Q_J'(3)}{Q_J(3)}+\frac{c_3}{2}\,\frac{Q_J''(3)}{Q_J(3)}\Big]\,,
\end{equation}
and grows like $8.5\,J^2$ at large $J$. The spin-2 residue decreases, $q_2\approx-1.55$; its linear extrapolation to the derivative kink gives $|\tilde\lambda_2|^2\approx0.80$, against $0.78$ in the numerics.

Two effects compete along region IV, as the sum rules \eqref{eq:sum_rules_narrow} show. The masses of the $J\geq4$ resonances decrease towards the gap, which makes $\tilde g_3^{(0)}$ more negative; and crossing forces their residues to move into the spin-2 resonance, whose $|\tilde\lambda_2|^2$ grows from $0.78$ at the derivative kink to $0.96$ at $\tilde g_4^{(0)}=1/2$, which makes $\tilde g_3^{(0)}$ less negative, since the spin-2 resonance at the gap contributes less to $\tilde g_3^{(0)}$ per unit of $g_2^{(0)}$ than any heavier one. The first effect wins near the derivative kink, the second near the top left kink, and they balance at $\tilde g_4^{(0)}\approx 0.47$.

\section{Numerical extraction of the spectra}
\label{app:numerical_extraction_of_the_Spectra}

In this appendix we explain how the extremal spectra of sections~\ref{sec:amplitudes_boundary_weakly_coupled} and~\ref{sec:summary_first_set_results} are extracted. We start with the non-perturbative problem in appendix~\ref{app:numerical_extraction_of_the_spectra_in_the_general_problem}, and then turn to the leading weakly coupled problem in appendix~\ref{app:numerical_extraction_of_the_spectra_in_the_weakly_coupled_problem}. Appendix~\ref{app:kink_from_spectrum} follows the spectrum across the derivative kink, and appendix~\ref{app:spurious_poles} explains the origin of the unphysical states found in the leading weakly coupled numerics.

\subsection{Extraction in NPB}
\label{app:numerical_extraction_of_the_spectra_in_the_general_problem}

The spectra of subsection~\ref{sec:summary_first_set_results} are extracted from the amplitudes of \cite{Acanfora:2023axz}, which we take from the accompanying dataset \cite{acanfora_2023_8422615}. These amplitudes are obtained with the primal ansatz of \cite{Acanfora:2023axz}, truncated at $n_{\rm max}=26$. We do not re-run the optimization.

For each point of the boundary of figure~\ref{fig:intro_bound} the solver returns one optimal set of coefficients, and we extract the spectrum from it. Two errors affect the result: the truncation of the ansatz at finite $n_{\rm max}$, and the accuracy of the solver at fixed $n_{\rm max}$. Only $n_{\rm max}=26$ is available to us, so we do not estimate the truncation error for the spectra\footnote{This is unlike the asymptotic slopes \eqref{eq:intro_boundary_asymptocis}, where the truncation error is estimated from the $n_{\rm max}\to\infty$ extrapolation of $\min\bar g_4$ in \cite{Acanfora:2023axz}.}.

Each element of the ansatz is analytic in the cut $s$-plane. The truncated amplitude is therefore analytic there, and its continuation away from the real axis is unambiguous. The same holds for the partial amplitudes obtained from it through the projection \eqref{eq:partial_amplitude_definition}. We evaluate these numerically at complex $s$ and even integer $\ell$.\footnote{The angular momentum is kept integer throughout. We do not construct the continuation $S(s,J)$ of \eqref{eq:Froissart-Gribov}. The trajectories of figures~\ref{fig:leading_Regge_generic_problem} and~\ref{fig:subleading_Regge_generic_problem} consist of zeros at $\ell=2,4,6,8$, and the curves drawn through them are interpolations.}

We solve \eqref{eq:zero} with a Newton method without restricting the search to either half-plane,\footnote{The convention of appendix~\ref{sec:resonances} labels each conjugate pair of zeros by its member with $s_{\rm im}>0$. We do not impose this in the search. The imaginary parts are the slowest quantity to converge, see below, and at $n_{\rm max}=26$ some of the zeros we find still lie in the lower half-plane, where \eqref{eq:zero_position} excludes them. We keep them. Their real parts are converged, and these are the only quantity we use. The sign of $s_{\rm im}$ is itself a measure of the residual truncation error.} and we accept a solution when
\begin{equation}
	\label{eq:app_tolerance}
	\left|S_\ell(s_{\rm zero})\right|<10^{-6}.
\end{equation}
Two separate operations are then needed. The first tracks a given zero along the boundary. The second assigns zeros of different $\ell$ to a common family. We describe them in turn.

At fixed $\ell$, we locate the zeros by continuation along the boundary. At the point of minimal $\bar g_4$ the resonances are known from \cite{Acanfora:2023axz}, and we use them as the initial guess for the Newton iteration there. We then move along the boundary in small steps, using the zero found at one point as the initial guess at the next. The extremal amplitude depends continuously on the position along the boundary, and so does each of its zeros. This identifies a given resonance unambiguously as $\bar g_3$ varies.

The assignment into families is read off the spectrum itself. At each point of the boundary the zeros arrange themselves along well-separated curves in the plane of $J$ against the invariant energy $|\bar g_3|\Re\bar s$ of \eqref{eq:invariant_combination}, with $\Re\bar s$ increasing with $J$. This structure is already visible in the spectra of \cite{Acanfora:2023axz}, and we group the zeros accordingly. The interpolating lines of figures~\ref{fig:leading_Regge_generic_problem} and~\ref{fig:subleading_Regge_generic_problem} are drawn through the zeros grouped in this way.

All the families other than the leading one recede as $\bar g_3\to-\infty$, in the sense described in subsection~\ref{sec:summary_first_set_results}. The family displayed in figure~\ref{fig:subleading_Regge_generic_problem}, which we call the subleading trajectory, is simply the best resolved and the easiest to follow, and we take it as representative. We do not claim the search is exhaustive, and the conclusions do not need it to be. What the conclusions of that subsection require is that the leading family converges in the invariant energy $|\bar g_3|\Re\bar s$ and that every other family leaves the window.

The real and imaginary parts of the zeros converge at different rates. The real parts are stable at fixed $\bar g_3$ and, as functions of $|\bar g_3|\Re\bar s$, approach a limiting curve as $\bar g_3\to-\infty$. This is the content of figure~\ref{fig:leading_Regge_generic_problem}. The imaginary parts converge much more slowly and are not converged at $n_{\rm max}=26$. Along part of the boundary, zeros that we expect in the upper half-plane are still found below the real axis, with $s_{\rm im}<0$, in contradiction with \eqref{eq:zero_position}.
We therefore quote no widths, and every statement of subsection~\ref{sec:summary_first_set_results} involves $\Re\bar s$ alone.

\begin{figure}[t]
	\centering
	\includegraphics[width=0.75\linewidth]{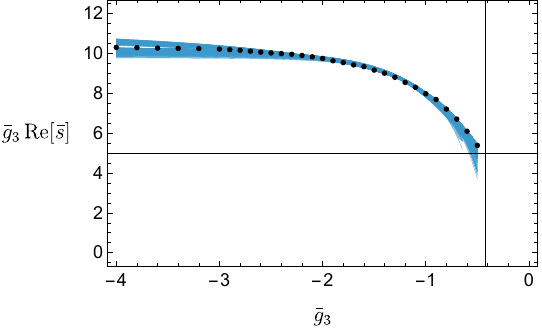}
	\caption{Extraction of the asymptotic position of the spin-2 zero on the leading trajectory. The dots show $|\bar g_3|\Re\bar s_{{\rm zero},2}$ along the left boundary of figure~\ref{fig:intro_bound}. The blue curves are the individual fits \eqref{eq:app_fit_forms} over the various fitting intervals. They approach the asymptote from different sides, and the spread of their asymptotic constants as $\bar g_3\to-\infty$ is the error quoted in \eqref{eq:app_ensemble} and in the first entry of table~\ref{tab:generic_masses}.}
	\label{fig:plot_fit_nonpert_resonance_mass}
\end{figure}

It remains to extract the asymptotic positions of the zeros. On the leading trajectory, the combination $|\bar g_3|\Re\bar s_{{\rm zero},J}$ reaches a plateau as $\bar g_3\to-\infty$, see figure~\ref{fig:m2_Leading_SubLeading_vs_g3}. This plateau value is the quantity to compare with the pole positions $a_J$ of the leading weakly coupled problem, defined in \eqref{eq:defintion_aJ}. We fit the plateau with three functional forms,
\begin{equation}
	\label{eq:app_fit_forms}
	f_1=a+\frac{b}{|\bar g_3|}+\frac{c}{|\bar g_3|^{2}},
	\qquad
	f_2=a\left(1-e^{-b|\bar g_3|}\right),
	\qquad
	f_3=a\tanh\left(b|\bar g_3|\right),
\end{equation}
and for each form we vary the fitting interval inside the asymptotic region. We denote by $a_i$, $i=1,\ldots,N$, the values of the constant $a$ obtained across the resulting ensemble of fits. The three forms in \eqref{eq:app_fit_forms} are not models of the amplitude at small $|\bar g_3|$, but three ways of approaching an asymptote, and they reach it from different sides. The spread of the ensemble is therefore an estimate of the systematic uncertainty of the extrapolation, and we quote
\begin{equation}
	\label{eq:app_ensemble}
	\lim_{\bar g_3\to-\infty}|\bar g_3|\,\Re\bar s_{{\rm zero},J}
	=
	\frac{1}{N}\sum_{i=1}^{N}a_i
	\;\pm\;
	\left[\frac{1}{N}\sum_{i=1}^{N}
	\left(a_i-\frac{1}{N}\sum_{j}a_j\right)^{2}\right]^{1/2}.
\end{equation}
Figure~\ref{fig:plot_fit_nonpert_resonance_mass} displays the ensemble for the spin-2 resonance.
Table~\ref{tab:generic_masses} collects the results together with the pole positions $a_J$ of region III, given by the fit \eqref{eq:traj_EFT_fit}. The two agree within one and a half standard deviations for $J\leq6$. The spin-8 entry carries the largest error and lies about two standard deviations above the region III curve. The agreement is therefore established on the resolved part of the trajectory, $J\leq6$. Figure~\ref{fig:Regge_together_intro} displays this comparison.

\begin{table}[t]
	\centering
	\begin{tabular}{c|c|c}
		$J$ & $\lim_{\bar g_3\to-\infty}|\bar g_3|\,\Re\bar s_{{\rm zero},J}$ & $a_J=|\tilde g_3^{(0)}|\,\mathfrak m_J^2$ \\
		\hline
		$2$ & $10.6\pm0.6$ & $9.76$\\
		$4$ & $38.6\pm2.6$ & $36.2$\\
		$6$ & $73.2\pm8.1$ & $71.8$\\
		$8$ & $199\pm45$ & $117$\\
	\end{tabular}
	\caption{Positions of the zeros on the leading Regge trajectory of the non-perturbative problem, extrapolated to $\bar g_3\to-\infty$ through \eqref{eq:app_fit_forms} and \eqref{eq:app_ensemble} (middle column). They are compared with the pole positions $a_J$ of region III, defined in \eqref{eq:defintion_aJ} and given by the fit \eqref{eq:traj_EFT_fit} (right column). Both columns are rescaling invariant, see \eqref{eq:invariant_combination}. The errors are those of the extrapolation in $\bar g_3$ and do not include the truncation at $n_{\rm max}=26$.}
	\label{tab:generic_masses}
\end{table}

\subsection{Extraction in LWCB}
\label{app:numerical_extraction_of_the_spectra_in_the_weakly_coupled_problem}

We solve the leading weakly coupled problem in its dual formulation \cite{Caron-Huot:2020cmc,Albert:2022oes}. One looks for a vector $\vec\alpha^{\rm dual}$ of coefficients of the sum rules\footnote{Not to be confused with the coupling $\alpha$ of section~\ref{sec:one_parameter_family}. The notation follows \cite{Caron-Huot:2020cmc,Albert:2022oes}.} such that
\begin{equation}
	\label{eq:app_dual_condition}
	\vec\alpha^{\rm dual}\cdot\vec v_{\rm HE}(\mathfrak m^2,J)\geq0
	\qquad\text{for every}\qquad
	\mathfrak m^2\geq\mgap^2,
	\quad J=0,2,4,\ldots,
\end{equation}
where $\vec v_{\rm HE}(\mathfrak m^2,J)$ collects the contributions of a state of mass $\mathfrak m=m/M$ and spin $J$ to the sum rules, in the notation of \cite{Caron-Huot:2020cmc,Albert:2022oes}. The extremal spectrum is read off the optimal $\vec\alpha^{\rm dual}$: the states present in the amplitude saturating the bound are those for which \eqref{eq:app_dual_condition} is saturated. We solve \eqref{eq:app_dual_condition} with \texttt{SDPB} \cite{Simmons-Duffin:2015qma,Landry:2019qug} and extract the saturating states with the accompanying \texttt{spectrum} tool. We refer to those references for the method and list our choice of parameters at the end of this subsection. Throughout we set $\mgap=1$.

The residues are normalised by the sum rule for $g_2^{(0)}$ in \eqref{eq:sum_rules_narrow}. In units of $M$, and with $|\tilde\lambda_{J,k}|^2\equiv|\lambda_{J,k}|^2/(g_2^{(0)}M^6)$, the weights \eqref{eq:weights_tree} read
\begin{equation}
	\label{eq:app_weight}
	\sum_{J=0,2,...} \sum_{k \geq 1} w_{J,k}=1,
	\qquad
	w_{J,k}=\frac{|\tilde\lambda_{J,k}|^{2}}{\mathfrak m_{J,k}^{6}}.
\end{equation}
The weight $w_J$ is the fraction of $g_2^{(0)}$ carried by the corresponding state, and it is the quantity we use to filter the spectrum numerically.

In region I the extremal solution is a single spin-0 state, and the amplitude is \eqref{eq:amplitudes_region_I}. In regions III and IV the output of the extraction is richer. In the plane of $J$ against $\mathfrak m^2$ it splits into two parts. Below a curve the functional is strictly positive and no state appears. On and above it the saturating states are dense. Not all of them survive the $n_{\rm max}\to\infty$ limit. They fall into the three classes of table~\ref{tab:app_signal_classes}, which differ in how stable their position is under changes of $n_{\rm max}$, in their weight \eqref{eq:app_weight}, and in their relation to the truncation. As explained below, the stability and the truncation are what identify the unphysical states. In practice we use the weight as a numerical proxy for them.

\begin{table}[t]
	\centering
	\begin{tabular}{l|c|c|l}
		& position in $N_{\rm max}$ & weight $w_{J,k}$ & location\\
		\hline
		leading trajectory & stable & $~10^{-1}$ & lower edge of the populated region\\
		spurious & unstable & $\lesssim 10^{-3}$ & above the leading trajectory\\
		gap & stable & $\lesssim 10^{-3}$ & at the gap, $\mathfrak m=\mgap$\\
	\end{tabular}
	\caption{The three classes of saturating states found in regions III and IV, and the signatures that distinguish them. Only the first class survives the $N_{\rm max}\to\infty$ limit. The weights in the first row are those of the states we are able to resolve; see the text.}
	\label{tab:app_signal_classes}
\end{table}

Spurious states of this kind are a known feature of the extremal spectra of dual problems \cite{Albert:2022oes,Albert:2023jtd}. They appear and disappear as $N_{\rm max}$ is varied, and both their positions and their weights move with it. This instability is what identifies them. In practice, however, we do not apply the instability criterion state by state. We use instead the fact that spurious states never carry a weight larger than about $5\times10^{-3}$, while the states we can resolve on the leading trajectory carry $10^{-2}$ or more. We therefore filter the spectrum by weight alone: at fixed $N_{\rm max}$ we discard every state with
\begin{equation}
	\label{eq:app_cutoff}
	w_{J,k}<10^{-2}.
\end{equation}
The cut \eqref{eq:app_cutoff} is a numerical proxy for the criteria above. It does not separate physical states from unphysical ones. It separates resolved states from unresolved ones. States on the leading trajectory with a weight below $10^{-2}$ are certainly present, and nothing distinguishes them a priori from those we keep. They are discarded together with the spurious states, from which we cannot separate them. Lowering the cut would recover part of them, at the price of also admitting spurious states, and we prefer a clean sample to a complete one. The price is the highest spin up to which the trajectory is resolved.

The gap states need a separate argument, because their positions are stable and, in practice, only the cut \eqref{eq:app_cutoff} removes them. We exclude them for the following reasons. They sit at the gap and, unlike the states on the leading trajectory, they do not move with $\tilde g_3^{(0)}$. The rescaling symmetry \eqref{eq:rescaling} requires the masses to scale with $\tilde g_3^{(0)}$ along region III, so these states cannot belong to the rescaling-invariant spectrum. To confirm that they carry no physical information, we solve the problem again with a spin-dependent gap, following \cite{Haring:2023zwu}. We impose $J\leq2\mathfrak m^2/\mgap^2$, which removes them from the ansatz altogether. Neither the bound nor the spectrum significantly change: the boundaries with and without the spin-dependent gap agree within the error of the $N_{\rm max}\to\infty$ extrapolation, and the leading trajectory is the same. We therefore discard the gap states.

Appendix~\ref{app:spurious_poles} shows how spurious states and gap states arise from the truncation in crossing and in spin. If these states at $N_\text{max} \to\infty$ and are a genuine feature of the dual boundary is an open question; as discussed in section~\ref{sec:discussion} some new states might enter in the solution in region IV. 

What is left at each $N_{\rm max}$ is a set of states on the leading trajectory. Their positions are stable. They are essentially converged already at $N_{\rm max}=6$ and fluctuate only slightly above it. The same state is found at the same place at every $N_{\rm max}$ at which it appears, which lets us identify it across the scan and average over it. Their weights are less stable. They tend to settle as $N_{\rm max}$ grows, but at high spin ($J\geq6$) a state is not detected at every $N_{\rm max}$.\footnote{This is an artefact of the spectrum extraction rather than a property of the functional. We ran \texttt{spectrum} of \texttt{SDPB} with \texttt{threshold = 1e-10}, which turns out to be too aggressive and discards genuine zeros together with spurious ones. Our operative prescription is as follows. For each state we consider all the values of $N_{\rm max}$ at which the pole positions have converged, and we average over those at which the state is detected.}

In region III the spectrum is, in addition, invariant under the rescaling of section~\ref{sec:rescaling_symmetry}. The pole positions $a_J$ of \eqref{eq:defintion_aJ} should therefore be the same at every point of region III. We then average both over the scan in $N_{\rm max}$ and over the values of $\tilde g_4^{(0)}$. The errors in figures~\ref{fig:leading_weakly_coupled_regge_trajectory} and~\ref{fig:Regge_together_intro} therefore include both the fluctuations in $N_{\rm max}$ and those along the boundary.

In region IV the $J=2$ pole is fixed at the gap, \eqref{eq:saturation_mass_gap}, and the rescaling symmetry no longer holds. The spectrum genuinely depends on the point of the boundary, so no average over $\tilde g_4^{(0)}$ is possible. There we extract the spectrum at the largest available $N_{\rm max}$ and complete it with states missing there but present at the next largest $N_{\rm max}$, continuing down to $N_{\rm max}=8$. The masses in figures~\ref{fig:leading_Regge_EFT_problem}, \ref{fig:m2m4vsg4weak} and~\ref{fig:corner_masses} are obtained in this way, and we do not assign them an error.

\paragraph{Numerical parameters}
The bounds in figures~\ref{fig:LWC_intro}, \ref{fig:CH_bounds_zoomed}, \ref{fig:kink} and~\ref{fig:LWC_comparison_intro} were computed at $N_{\rm max}=10$. We checked numerical convergence by repeating the computation of some points up to $N_{\rm max}=14$. The resonance spectra were extracted at every $N_{\rm max}$ from $6$ to $14$. The spectra in region III, shown in figures~\ref{fig:leading_weakly_coupled_regge_trajectory}, \ref{fig:Regge_together_intro} and~\ref{fig:kink_estimation}, were obtained by averaging over the whole scan and over the position along the boundary, and the spread of the ensemble gives the quoted error. The spectra in region IV, shown in figures~\ref{fig:leading_Regge_EFT_problem}, \ref{fig:m2m4vsg4weak} and~\ref{fig:corner_masses}, were obtained from the largest available $N_{\rm max}$ completed downwards to $N_{\rm max}=8$, and carry no error.

We used \texttt{SDPB} \cite{Simmons-Duffin:2015qma,Landry:2019qug} to solve the leading weakly coupled optimization problem and the accompanying \texttt{spectrum} tool to extract the extremal spectrum.
For the bootstrap problem we used \texttt{PRECISION = "2048"}, \texttt{dualityGapThreshold = "1e-100"}, \texttt{initialMatrixScalePrimal = 1}, \texttt{primalErrorThreshold = "1e-100"} and \texttt{infeasible\allowbreak Centering\allowbreak Parameter = 0.7}. For the spectrum extraction we used \texttt{threshold = "1e-10"}. The run with the spin-dependent gap described above used the same parameters.

\section{Emergence of spurious poles in LWCB}
\label{app:spurious_poles}

In this section we solve analytically the minimisation of $\tilde g_3^{(0)}$ with the first null constraints. We show that the null constraint of highest degree in the spin can always be satisfied by a state at the gap with $J\to\infty$ and vanishing weight. With a cutoff on the spin, this state becomes an spurious resonance at the gap, above the leading trajectory of the physical spectrum. Throughout, $\mgap=1$, and we work in units of $M$ with the normalisation \eqref{eq:app_weight}.

A resonance of mass $\mathfrak m$ and even spin $J$ contributes to the twice-subtracted, $s$--$u$ symmetric dispersion relation, up to a function of $\mathfrak t$ alone, as $|\tilde\lambda_{J,k}|^2F_J(\mathfrak s,\mathfrak t)$, with
\begin{equation}
	F_J(\mathfrak s,\mathfrak t)=\frac{1}{\mathfrak m^4}\,P_J\!\left(1+\frac{2\mathfrak t}{\mathfrak m^2}\right)\left[\frac{\mathfrak s^2}{\mathfrak m^2-\mathfrak s}+\frac{\mathfrak u^2}{\mathfrak m^2-\mathfrak u}\right],
	\qquad \mathfrak u=-\mathfrak s-\mathfrak t .
\end{equation}
Crossing symmetry under $s\leftrightarrow t$ requires the sum of $|\tilde\lambda_{J,k}|^2\big[F_J(\mathfrak s,\mathfrak t)-F_J(\mathfrak t,\mathfrak s)\big]$ over the spectrum to vanish order by order in the low-energy expansion. At order $n$ we keep the coefficient of $\mathfrak s^{n-1}\mathfrak t$. We use the shorthand $\mathcal J^2\equiv J(J+1)$ and the expansion
\begin{equation}
	P_J(1+2\mathfrak t)=1+\mathcal J^2\,\mathfrak t+\tfrac14\mathcal J^2(\mathcal J^2-2)\,\mathfrak t^2+\tfrac1{36}\mathcal J^2(\mathcal J^2-2)(\mathcal J^2-6)\,\mathfrak t^3+O(\mathfrak t^4).
\end{equation}
Up to an irrelevant normalisation, the first two orders then give
\begin{equation}
	\label{eq:n4n5}
	n_4(\mathcal J^2)=2\mathcal J^2\left(\mathcal J^2-8\right),
	\qquad
	n_5(\mathcal J^2)=-\frac{1}{36}\,\mathcal J^2\left(2\mathcal J^4-43\mathcal J^2+150\right).
\end{equation}
In terms of the weights \eqref{eq:app_weight}, the normalisation, the objective \eqref{eq:sum_rules_narrow} and the null constraints read
\small{
\begin{equation}
\begin{split}
	\label{eq:problem_weights}
	&\sum_{J=0,2,\ldots}\sum_{k\geq1} w_{J,k}=1,
	\qquad
	\tilde g_3^{(0)}=\sum_{J=0,2,\ldots}\sum_{k\geq1} w_{J,k}\,\frac{3-2\mathcal J^2}{\mathfrak m_{J,k}^2},
	\\
	&N_4\equiv\sum_{J=0,2,\ldots}\sum_{k\geq1} w_{J,k}\,\frac{n_4(\mathcal J^2)}{\mathfrak m_{J,k}^4}=0,
	\qquad
	N_5\equiv\sum_{J=0,2,\ldots}\sum_{k\geq1} w_{J,k}\,\frac{n_5(\mathcal J^2)}{\mathfrak m_{J,k}^6}=0 ,
    \end{split}
\end{equation}
}
where the sums run over all the states of the spectrum. The values we need are $n_4=-24,\,480$ and $n_5=6,\,-50$ for $J=2,4$, while at large spin
\begin{equation}
	\label{eq:large_J}
	3-2\mathcal J^2\simeq-2\mathcal J^2,
	\qquad
	n_4\simeq2\mathcal J^4,
	\qquad
	n_5\simeq-\frac{\mathcal J^6}{18}.
\end{equation}
Two general remarks simplify the problem. First, at fixed masses and spins the problem is linear in the weights, so its optimum contains at most as many states as there are equality constraints. Second, under the rescaling $\mathfrak m_{J,k}\to\lambda\,\mathfrak m_{J,k}$ the constraints are invariant while $\tilde g_3^{(0)}\to\tilde g_3^{(0)}/\lambda^2$, in agreement with \eqref{eq:rescaling_tilded_variables}. Since the minimum of $\tilde g_3^{(0)}$ is negative, the lightest state sits at the gap, $\mathfrak m=1$.

\paragraph{One null constraint.}
The constraint $N_4=0$ requires a state with $n_4<0$. This can only be $J=2$, balanced by a state with $J\geq4$. We place the spin-2 state at the gap and a spin-4 state at $\mathfrak m_{4,1}^2\equiv x$. The two linear constraints fix the weights,
\begin{equation}
	w_{2,1}=\frac{20}{20+x^2},
	\qquad
	w_{4,1}=\frac{x^2}{20+x^2},
\end{equation}
and the objective becomes
\begin{equation}
	\tilde g_3^{(0)}(x)=-\frac{180+37x}{20+x^2}.
\end{equation}
Its minimum is at the root of $37x^2+360x-740=0$, that is
\small{
\begin{equation}
	\label{eq:N4_solution}
	x_*=\frac{2\sqrt{14945}-180}{37}\simeq1.7432,
	\qquad
	\tilde g_{3}^{\,[N_4]}\equiv\min\tilde g_3^{(0)}\Big|_{N_4}=-\frac{37}{2x_*}=-\frac{90+\sqrt{14945}}{20}\simeq-10.6125,
\end{equation}}
with $w_{2,1}\simeq0.868$ and $w_{4,1}\simeq0.132$, in agreement with the numerical minimisation. The spin-4 state does not sit at the gap. Its gain in $\tilde g_3^{(0)}$ grows like $\mathcal J^2/\mathfrak m^2$, while its cost in $N_4$ grows like $\mathcal J^4/\mathfrak m^4$, so the optimum is at finite $\mathcal J^2/\mathfrak m^2$. Repeating the computation with a heavier spin gives $\tilde g_3^{(0)}\simeq-10.33$ for $J=6$, $-10.26$ for $J=8$ and $-10.18$ for $J\to\infty$ at fixed $\mathcal J^2/\mathfrak m^2$. Therefore \eqref{eq:N4_solution} is the optimum over all spins.

\paragraph{Two null constraints.}
The configuration \eqref{eq:N4_solution} violates $N_5$ by
\begin{equation}
	\label{eq:residual}
	R\equiv N_5\Big|_{x_*}=w_{2,1}\left(6-\frac{5}{2x_*}\right)=\frac{10\,(12x_*-5)}{x_*\left(20+x_*^2\right)}\simeq3.96 .
\end{equation}
Since $n_5<0$ at large spin, a state of high spin can compensate this residual with a positive weight. We therefore add a state of spin $J_\star$, mass $\mathfrak m_\star$ and weight $w_\star$, and write $\mathcal J_\star^2\equiv J_\star(J_\star+1)$. The two null constraints,
\begin{equation}
	-24\,w_{2,1}+\frac{480}{x^2}\,w_{4,1}+\frac{n_4(\mathcal J_\star^2)}{\mathfrak m_\star^4}\,w_\star=0,
	\qquad
	6\,w_{2,1}-\frac{50}{x^3}\,w_{4,1}+\frac{n_5(\mathcal J_\star^2)}{\mathfrak m_\star^6}\,w_\star=0,
\end{equation}
fix the weights of the spin-2 and spin-4 states in terms of $w_\star$,
\begin{equation}
	\label{eq:w_three_states}
	w_{2,1}=\frac{w_\star}{12x-5}\left[-\frac{2x\,n_5(\mathcal J_\star^2)}{\mathfrak m_\star^6}-\frac{5\,n_4(\mathcal J_\star^2)}{24\,\mathfrak m_\star^4}\right],
	\qquad
	w_{4,1}=\frac{w_\star\,x^3}{10\,(12x-5)}\left[-\frac{n_5(\mathcal J_\star^2)}{\mathfrak m_\star^6}-\frac{n_4(\mathcal J_\star^2)}{4\,\mathfrak m_\star^4}\right].
\end{equation}
The normalisation $w_{2,1}+w_{4,1}+w_\star=1$ fixes $w_\star$, and the objective is exactly
\begin{equation}
	\label{eq:g3_exact}
	\tilde g_3^{(0)}=\frac{-9\,w_{2,1}-\dfrac{37}{x}\,w_{4,1}+\dfrac{3-2\mathcal J_\star^2}{\mathfrak m_\star^2}\,w_\star}{w_{2,1}+w_{4,1}+w_\star},
\end{equation}
where $w_\star$ cancels between numerator and denominator once \eqref{eq:w_three_states} is inserted. We now take the limit of large spin. By \eqref{eq:large_J}, $|n_5|\sim J_\star^6$ grows faster than $n_4\sim J_\star^4$ and $3-2\mathcal J_\star^2\sim J_\star^2$, so only the terms with $n_5$ survive in \eqref{eq:w_three_states}. The weights of the spin-2 and spin-4 states then satisfy $w_{2,1}:w_{4,1}=20:x^2$, as with $N_4$ alone, and \eqref{eq:g3_exact} reduces to the objective $-(180+37x)/(20+x^2)$ of the problem without $N_5$. The new state drops out of the normalisation, of $\tilde g_3^{(0)}$ and of $N_4$. Its only role is to cancel the residual \eqref{eq:residual}, which fixes its weight and its residue:
\begin{equation}
	\label{eq:spurious_weight}
	w_\star=\frac{R\,\mathfrak m_\star^6}{|n_5(\mathcal J_\star^2)|}\simeq\frac{18R\,\mathfrak m_\star^6}{J_\star^6},
	\qquad
	|\tilde\lambda_{J_\star}|^2=w_\star\,\mathfrak m_\star^6\simeq\frac{18R\,\mathfrak m_\star^{12}}{J_\star^6}.
\end{equation}

At finite spin the decoupling is not exact. The leading correction comes from the term with $n_4$ in \eqref{eq:w_three_states}, which is suppressed by $n_4\,\mathfrak m_\star^2/|n_5|\simeq36\,\mathfrak m_\star^2/\mathcal J_\star^2$. Expanding \eqref{eq:g3_exact} to this order at $x=x_*$, where the dependence on $x$ is stationary, we find
\begin{equation}
	\label{eq:g3_asymptotic}
	\tilde g_3^{(0)}(J_\star,\mathfrak m_\star)\simeq\tilde g_3^{\,[N_4]}+9.6\,\frac{\mathfrak m_\star^2}{\mathcal J_\star^2}.
\end{equation}
This reproduces the numerical minimisation of \cite{Caron-Huot:2020cmc}.

Two inequalities give the bound. Adding a constraint can only raise the minimum, so $\tilde g_3^{\,[N_4,N_5]}\geq\tilde g_3^{\,[N_4]}$, where $\tilde g_3^{\,[N_4,N_5]}$ denotes the minimum with both null constraints. Conversely, \eqref{eq:g3_asymptotic} provides admissible spectra arbitrarily close to $\tilde g_3^{\,[N_4]}$. Hence
\begin{equation}
	\label{eq:N5_useless}
	\tilde g_3^{\,[N_4,N_5]}=\tilde g_3^{\,[N_4]}:
\end{equation}
the constraint $N_5$ does not improve the bound.

No spectrum attains the minimum. It is approached by a state at the lowest allowed mass, because the correction \eqref{eq:g3_asymptotic} grows like $\mathfrak m_\star^2$, and at the highest allowed spin, because the correction decreases like $1/\mathcal J_\star^2$. With a spin cutoff $J\leq J_{\max}$ the limit cannot be reached. The state then stays at $J_\star=J_{\max}$ and $\mathfrak m_\star=\mgap$, with a residue suppressed as $J_{\max}^{-6}$. This is one of the gap states found in the numerics, see table~\ref{tab:app_signal_classes}.

\paragraph{More null constraints.}
The mechanism behind \eqref{eq:N5_useless} does not depend on the details of the spectrum. A state at the gap with spin $J$ and weight $w$ contributes to the normalisation, to the objective and to the null constraints as
\begin{equation}
	\sum_{J=0,2,\ldots}\sum_{k\geq1} w_{J,k}\supset w,
	\qquad
	\tilde g_3^{(0)}\supset w\,\mathcal J^2,
	\qquad
	N_p\supset w\,\mathcal J^{2d_p},
\end{equation}
up to coefficients of order one, where the degree $d_p$ of $n_p$ in $\mathcal J^2$ grows with $p$. With $w\sim\mathcal J^{-2d_p}$, such a state shifts $N_p$ by a finite amount, while its effect on the normalisation, on $\tilde g_3^{(0)}$ and on the null constraints of lower degree vanishes as $J\to\infty$. States of large spin at the gap are therefore directions along which the null constraints can be adjusted at no cost in the objective. Without a truncation in spin, these directions can make a null constraint ineffective, as shown above for $N_5$. With a spin cutoff they are only partially available, and the minimisation uses them up to the edge of the allowed region, that is at the gap and at spins up to $J_{\max}$. In the numerical minimisation with several null constraints we indeed observe a tower of states at the gap, together with resonances that fill the region between this tower and the physical leading trajectory. Their position is set by the truncation rather than by the physics: they are the unphysical poles of the truncated problem.

\bibliographystyle{JHEP}
\bibliography{refs}

\end{document}